\documentclass[a4paper,11pt]{article}
\usepackage{jheppub} 
\usepackage{mathtools,bm,booktabs,array,tikz}
\usetikzlibrary{arrows.meta}
\allowdisplaybreaks
\makeatletter\gdef\@fpheader{}\makeatother

\title{Defect entropy of derivative-coupled free-scalar interfaces II: Double, multiple, and \texorpdfstring{$\mathcal{PT}$}{PT}-symmetric interfaces}

\author[a,b]{Feiyu Deng,}
\author[a,b]{Zhe Feng,}
\author[a,b]{and Jie-qiang Wu}
\affiliation[a]{Institute of Theoretical Physics, Chinese Academy of Sciences, Beijing 100190, China}
\affiliation[b]{School of Physical Sciences, University of Chinese Academy of Sciences, Beijing 100049, China}

\emailAdd{dengfy@itp.ac.cn}
\emailAdd{fengzhe@itp.ac.cn}
\emailAdd{jieqiangwu@itp.ac.cn}

\abstract{We extend the derivative-coupled free-scalar interface on a finite Dirichlet interval to configurations of two and more interfaces, with real couplings and with complex-conjugate $\mathcal{PT}$-symmetric couplings. Between two real interfaces the field has a static zero mode whose inertia depends on the couplings and the segment lengths, so the finite part of the thermal partition function depends on how the zero sector is treated. Discarding the zero mode gives a positive-spectrum finite term that is not additive in the two interfaces, whereas retaining it with a common infrared volume regulator gives a defect entropy that is additive for arbitrary segment lengths. The Euclidean Dirichlet-to-Neumann reduction reproduces both results, which correspond to the static and adiabatic zero-frequency limits; these limits do not commute. For equal-length chains of any number of real interfaces, the defect entropy is the sum of the single-interface values. For two interfaces with conjugate couplings and equal segment lengths, a single discriminant separates unbroken, broken, exceptional-point, and singular regimes, and the defect entropy is real in the unbroken phase. Spatial-lattice, closed-channel path-integral, boundary-state, and modular calculations agree in the unbroken, broken, and critical regimes.}

\begin{document}
\maketitle
\flushbottom

\section{Introduction}\label{sec:Intro}

Conformal boundaries and codimension-one interfaces in two-dimensional critical theories leave universal, scale-invariant imprints on the thermal partition function, exemplified by the Affleck--Ludwig boundary entropy~\cite{Affleck:1991tk}. Beyond pure boundaries, conformal defects carry reflection, transmission, and defect-operator data~\cite{Petkova:2000ip,Quella:2006de,Billo:2016cpy}; through the folding trick, an interface becomes a boundary condition of the doubled theory whose finite-interval spectrum is linked by open--closed duality to a closed-channel boundary-state overlap~\cite{Cardy:2004hm,Bachas:2001vj}. Free-boson theories provide an analytically controlled laboratory in which gluing conditions, topological defects, interface entanglement, and short-distance fusion can be computed explicitly~\cite{Fuchs:2007tx,Bachas:2007td,Sakai:2008tt,Capizzi:2022uni}, complementing field-theoretic and holographic studies of defect free energies and boundary entropy functions~\cite{Nishioka:2021uef,Casini:2023kyj,Baig:2022cnb,Afxonidis:2024gne}. In the companion paper (Part~I)~\cite{Deng:2026part1}, we studied a single first-order derivative interface~\cite{Bowcock:2003dr,Bachas:2001vj} for a massless free scalar on a finite Dirichlet interval and extracted the relative defect entropy $S_{\mathrm{defect}}(C)=\frac{1}{2}\log(1+C^2)$ consistently from the continuum spectrum, a Hamiltonian spatial lattice, a time-sliced Euclidean determinant, and closed-channel boundary states.

Extending this derivative-coupled scalar from a single junction to double- and multi-interface geometries introduces two structural phenomena absent from the single-interface problem. First, any interior segment bounded on both ends by first-order derivative interfaces supports a constant zero-frequency configuration. Because the scalar field is noncompact, integration over this static flat direction causes both the interacting and decoupled thermal traces to diverge, so extracting a finite high-temperature constant requires specifying how the zero sector is treated. Moreover, in phase space this flat direction pairs symplectically with a dynamical linear-slope mode whose canonical free-particle inertia depends on the couplings and all segment lengths. Comparing a positive-frequency spectral reduction, a volume-regulated canonical trace, and a Euclidean Dirichlet-to-Neumann (DtN) Matsubara reduction therefore tests how infrared zero-mode prescriptions govern additivity across separated interfaces, and clarifies the singular short-distance boundary $d\to 0$ in relation to conformal interface fusion~\cite{Bachas:2007td,Konechny:2015qla,Kim:2025tvu}.

Second, non-Hermitian quantum systems invariant under combined parity and time reversal ($\mathcal{PT}$) can exhibit real spectra separated from complex-conjugate broken phases by non-diagonalizable exceptional points~\cite{Bender:1998ke,Heiss:2012dx,Ashida:2020dkc}. Within our derivative-coupled scalar family, however, a single interface with complex couplings $(g,g^*)$ ($\operatorname{Im} g\neq 0$) cannot realize genuinely non-Hermitian $\mathcal{PT}$-symmetric dynamics: real fields are overconstrained to vanish identically, while complex fields reduce by a unitary phase rotation to two Hermitian copies with real coupling $|g|$ (appendix~\ref{sec:SingleInterface}). A parity-symmetric double-interface configuration with conjugate couplings $(C,C^*)$ is therefore the minimal setting in which genuine non-Hermitian $\mathcal{PT}$-symmetric physics, pseudo-Hermitian phase transitions, and higher-order exceptional points emerge.

In this paper, we analyze three models built from the same first-order derivative interface action with outer Dirichlet boundary conditions: a general real double-interface geometry on three segments of arbitrary lengths $(L_L,d,L_R)$, an equal-length chain of $\mathcal{N}$ real interfaces on $\mathcal{N}+1$ segments, and a parity-symmetric non-Hermitian $\mathcal{PT}$-symmetric double interface with conjugate couplings $(C,C^*)$. Our main findings fall into three parts.
\begin{enumerate}
    \item For two real interfaces separating segments of arbitrary lengths $(L_L,d,L_R)$, the zero-frequency phase space forms a decoupled canonical free particle with inertia $M_0=A_C$, where
    \begin{equation}
        M_0 = A_C := d+C_1^2L_L+C_2^2L_R\,, \qquad H_{\mathrm{UV}} := (1+C_1^2)(1+C_2^2)\,.
    \end{equation}
    Factoring the common analytic zero before forming the positive-root spectral zeta functions~\cite{Elizalde:1994gf,Kirsten:2003py,Dunne:2007rt} gives a nonadditive finite term $\Delta s_2^{(+)}$ (section~\ref{sec:TwoDerivativeInterfaces}), whereas retaining the canonical zero mode with a common infrared volume regulator $\mathcal{V}_0$ cancels the recoil deficit and restores exact additivity for arbitrary segment lengths; in the Euclidean DtN reduction~\cite{Burghelea:1992,Barvinsky:2005ms}, static evaluation and the adiabatic zero-frequency limit fail to commute, reproducing respectively the additive entropy and $\Delta s_2^{(+)}$ (section~\ref{sec:EuclideanDtNZeroSector}).

    \item On equal-length chains of $\mathcal{N}$ real interfaces with nonvanishing couplings ($C_a\neq 0$) and a common infrared volume regulator $\mathcal{V}_0$, a polynomial recursion together with parity-dependent zero-sector Pfaffians and free-particle inertias cancels all collective phase factors and proves exact additivity (section~\ref{sec:MultiInterfaceExtension}),
    \begin{equation}
        S_{\mathrm{defect}}^{(\mathcal{N})}=\frac{1}{2}\sum_{a=1}^{\mathcal{N}}\log\!\left(1+C_a^2\right)=\sum_{a=1}^{\mathcal{N}}S_{\mathrm{defect}}(C_a)\,,
    \end{equation}
    with continuity across a vanishing internal coupling verified explicitly for $\mathcal{N}=3$ ($C_2\to 0$) by zero--soft mode recombination.

    \item Continuing the parity-symmetric double interface ($L_L=L_R=L$) to conjugate couplings $(C,C^*)$ yields an exact entire secular function for any aspect ratio $d/L>0$ (section~\ref{sec:OpenChannelSpectrumLattice}). On the equal-length solvable locus $d=L$, a single discriminant organizes the coupling plane into unbroken real-spectrum, broken complex-conjugate, critical exceptional-point, and singular regimes, with full consistency across the continuum algebraic spectrum, an exact $\mathcal{PT}$-symmetric spatial lattice, closed-channel path integrals, folded three-boson boundary states, and a modified Jacobi modular identity (sections~\ref{sec:OpenChannelSpectrumLattice} and~\ref{sec:ClosedChannelFormulations}).
\end{enumerate}

Sections~\ref{sec:TwoDerivativeInterfaces}--\ref{sec:MultiInterfaceExtension} develop the real double-interface canonical zero sector, its Euclidean DtN boundary reduction, and the equal-length $\mathcal{N}$-interface additivity proof. Sections~\ref{sec:OpenChannelSpectrumLattice} and~\ref{sec:ClosedChannelFormulations} analyze the non-Hermitian $\mathcal{PT}$-symmetric double-interface model in the continuum, on a spatial lattice, and in the closed channel. Section~\ref{sec:Discussion} summarizes our conclusions and outlook, while technical derivations, lattice validations, biorthogonal completeness, and the single-interface $(g,g^*)$ proof appear in appendices~\ref{app:TwoInterfaceDerivation}--\ref{sec:SingleInterface}.

\section{General double-interface spectrum and zero sector}
\label{sec:TwoDerivativeInterfaces}

We begin with two real derivative interfaces separating three segments of arbitrary lengths $L_L,d,L_R$. In this section we formulate the variational problem and symplectic structure once in centered coordinates, identify the exact zero-frequency canonical sector and its free-particle inertia, evaluate the reduced positive-frequency determinant $\operatorname{Det}_{\mathrm{red}}$ and its high-temperature constant $\Delta s_2^{(+)}$, and examine the large-separation and short-distance limits. Detailed derivations and lattice checks are collected in appendix~\ref{app:TwoInterfaceDerivation}.

\subsection{Three-segment model, symplectic structure, and canonical zero sector}

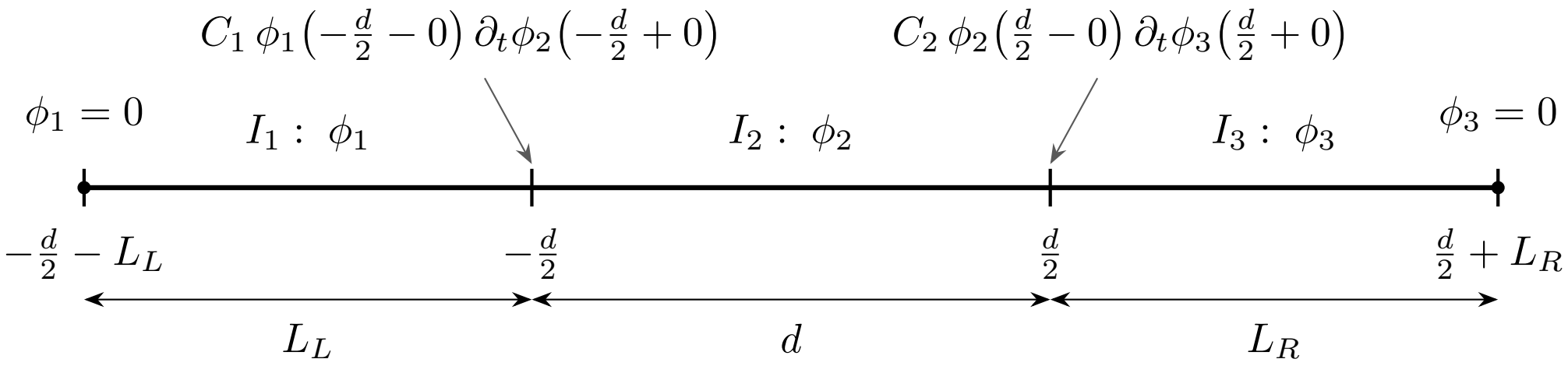
\begin{figure}[t]
    \centering
    \begin{tikzpicture}[>=Stealth, font=\small]
        \draw[very thick] (-6.0,0) -- (6.0,0);
        \foreach \x in {-6.0,-2.2,2.2,6.0} {
            \draw[thick] (\x,-0.16) -- (\x,0.16);
        }
        \fill (-6.0,0) circle (1.6pt);
        \fill (6.0,0) circle (1.6pt);
        \node[below=6pt] at (-6.0,0) {$-\frac{d}{2}-L_L$};
        \node[below=6pt] at (-2.2,0) {$-\frac{d}{2}$};
        \node[below=6pt] at (2.2,0) {$\frac{d}{2}$};
        \node[below=6pt] at (6.0,0) {$\frac{d}{2}+L_R$};
        \node[above=5pt] at (-4.1,0) {$I_1:\;\phi_1$};
        \node[above=5pt] at (0,0) {$I_2:\;\phi_2$};
        \node[above=5pt] at (4.1,0) {$I_3:\;\phi_3$};
        \node[above=6pt] at (-6.0,0.12) {$\phi_1=0$};
        \node[above=6pt] at (6.0,0.12) {$\phi_3=0$};
        \node[anchor=south] at (-2.8,0.95) {$C_1\,\phi_1\!\left(-\frac{d}{2}-0\right)\partial_t\phi_2\!\left(-\frac{d}{2}+0\right)$};
        \node[anchor=south] at (2.8,0.95) {$C_2\,\phi_2\!\left(\frac{d}{2}-0\right)\partial_t\phi_3\!\left(\frac{d}{2}+0\right)$};
        \draw[->, thin, gray!70!black] (-2.6,0.93) -- (-2.2,0.20);
        \draw[->, thin, gray!70!black] (2.6,0.93) -- (2.2,0.20);
        \draw[<->, thin] (-6.0,-0.95) -- (-2.2,-0.95) node[midway, below=2pt] {$L_L$};
        \draw[<->, thin] (-2.2,-0.95) -- (2.2,-0.95) node[midway, below=2pt] {$d$};
        \draw[<->, thin] (2.2,-0.95) -- (6.0,-0.95) node[midway, below=2pt] {$L_R$};
    \end{tikzpicture}
    \caption{Centered three-segment geometry for the double-interface model. Three independent bulk scalar fields $\phi_1,\phi_2,\phi_3$ obey outer Dirichlet conditions at $x=-\frac{d}{2}-L_L$ and $x=\frac{d}{2}+L_R$ and interact at $x=\mp\frac{d}{2}$ through first-order derivative couplings $C_1,C_2$ evaluated at one-sided spatial limits.}
    \label{fig:TwoInterfaceGeometry}
\end{figure}

We partition the finite spatial domain into three centered segments,
\begin{equation}
    I_1=\left[-\frac{d}{2}-L_L,\,-\frac{d}{2}\right]\,,\qquad I_2=\left[-\frac{d}{2},\,\frac{d}{2}\right]\,,\qquad I_3=\left[\frac{d}{2},\,\frac{d}{2}+L_R\right]\,,
    \label{eq:TwoInterfaceIntervals}
\end{equation}
carrying independent one-sided real massless scalar fields $\phi_1,\phi_2,\phi_3$ subject to outer Dirichlet boundary conditions $\phi_1\!\left(t,-\frac{d}{2}-L_L\right)=\phi_3\!\left(t,\frac{d}{2}+L_R\right)=0$ (see figure~\ref{fig:TwoInterfaceGeometry}). In this centered convention, setting $L_L=L_R=L$ yields the parity-symmetric $\mathcal{PT}$ geometry of section~\ref{sec:OpenChannelSpectrumLattice} directly, while setting $L_L=d=L_R=L$ yields the equal-length benchmark of section~\ref{sec:MultiInterfaceExtension} without shifting coordinates.

The real-time action is
\begin{align}
    S={}&\frac{1}{2}\sum_{a=1}^{3}\int\!\mathrm{d}t \int_{I_a}\!\mathrm{d}x\, \left[(\partial_t\phi_a)^2-(\partial_x\phi_a)^2\right] \notag\\
    &+\int\!\mathrm{d}t\,C_1\phi_1\!\left(t,-\frac{d}{2}-0\right) \partial_t\phi_2\!\left(t,-\frac{d}{2}+0\right) +\int\!\mathrm{d}t\,C_2\phi_2\!\left(t,\frac{d}{2}-0\right) \partial_t\phi_3\!\left(t,\frac{d}{2}+0\right)\,,
    \label{eq:TwoInterfaceActions}
\end{align}
where $-\frac{d}{2}\mp 0$ and $\frac{d}{2}\mp 0$ denote one-sided spatial limits. Varying the four interface endpoint values independently and integrating by parts gives the free wave equations $(-\partial_t^2+\partial_x^2)\phi_a=0$ on each segment together with the four matching conditions
\begin{align}
    -\phi_1'\!\left(-\frac{d}{2}-0\right)+C_1\dot\phi_2\!\left(-\frac{d}{2}+0\right)&=0\,, & \phi_2'\!\left(-\frac{d}{2}+0\right)-C_1\dot\phi_1\!\left(-\frac{d}{2}-0\right)&=0\,, \label{eq:TwoInterfaceMatchingLeft}\\
    -\phi_2'\!\left(\frac{d}{2}-0\right)+C_2\dot\phi_3\!\left(\frac{d}{2}+0\right)&=0\,, & \phi_3'\!\left(\frac{d}{2}+0\right)-C_2\dot\phi_2\!\left(\frac{d}{2}-0\right)&=0\,,
    \label{eq:TwoInterfaceMatchingRight}
\end{align}
where a prime denotes $\partial_x$ with respect to the global coordinate $x$ and a dot denotes $\partial_t$. The temporal boundary term of $\delta S$ yields the conserved covariant symplectic form~\cite{Lee:1990nz} (verified in appendix~\ref{app:TwoInterfaceZeroMode}),
\begin{align}
    \Omega_t={}&\sum_{a=1}^{3}\int_{I_a}\!\mathrm{d}x\,\delta\dot\phi_a\wedge\delta\phi_a
    +C_1\delta\phi_1\!\left(t,-\frac{d}{2}-0\right)\wedge\delta\phi_2\!\left(t,-\frac{d}{2}+0\right) \notag\\
    &+C_2\delta\phi_2\!\left(t,\frac{d}{2}-0\right)\wedge\delta\phi_3\!\left(t,\frac{d}{2}+0\right)\,.
    \label{eq:TwoInterfaceSymplecticMain}
\end{align}

\paragraph{Zero-frequency phase space and canonical inertia.}
Because the harmonic matching equations will later be divided by $k$, we solve the $k=0$ sector directly first. Static bulk solutions obeying the outer Dirichlet conditions take the form
\begin{equation*}
    f_1(x)=a_1\!\left(x+\frac{d}{2}+L_L\right)\,,\qquad f_2(x)=b_2+a_2x\,, \qquad f_3(x)=a_3\!\left(\frac{d}{2}+L_R-x\right)\,.
\end{equation*}
At zero frequency every time derivative in eqs.~\eqref{eq:TwoInterfaceMatchingLeft}--\eqref{eq:TwoInterfaceMatchingRight} vanishes, forcing $a_1=a_2=a_3=0$ while leaving the constant $b_2$ unconstrained. The resulting static flat direction is
\begin{equation}
    f_\mathrm{z}(x)=
    \begin{cases} 0\,, & x\in I_1\,,\\
        b_2\,,& x\in I_2\,,\\
        0\,, & x\in I_3\,,
    \end{cases}
    \label{eq:TwoInterfaceZeroMode}
\end{equation}
with coupling-independent configuration-space norm
\begin{equation}
    \lVert f_\mathrm{z}\rVert^2=\int_{-d/2}^{d/2}\!\mathrm{d}x\,|b_2|^2=d\,|b_2|^2\,.
    \label{eq:TwoInterfaceCommonKernel}
\end{equation}
Because the scalar field is noncompact, integrating over the zero-mode coordinate $q_0:=b_2\in\mathbb{R}$ renders both the interacting thermal trace $Z_C$ and the decoupled ($C_1=C_2=0$) reference trace $Z_0$ individually divergent.

In full phase space, however, the static mode~\eqref{eq:TwoInterfaceZeroMode} does not stand alone: it extends to an exact length-two generalized zero-frequency Jordan chain,
\begin{equation}
    \phi_1(t,x)=C_1 v\!\left(x+\frac{d}{2}+L_L\right)\,,\qquad
    \phi_2(t,x)=q_0+vt\,,\qquad
    \phi_3(t,x)=C_2 v\!\left(x-\frac{d}{2}-L_R\right)\,,
    \label{eq:TwoInterfaceFullZeroChain}
\end{equation}
which satisfies the bulk wave equations, the outer Dirichlet conditions, and all four matching equations~\eqref{eq:TwoInterfaceMatchingLeft}--\eqref{eq:TwoInterfaceMatchingRight} for arbitrary segment lengths $(L_L,d,L_R)$. As proved in appendix~\ref{app:TwoInterfaceZeroMode}, this two-dimensional zero-frequency subspace is symplectically orthogonal under~\eqref{eq:TwoInterfaceSymplecticMain} to every positive-frequency normal mode. Restricting the symplectic form~\eqref{eq:TwoInterfaceSymplecticMain} and bulk Hamiltonian to~\eqref{eq:TwoInterfaceFullZeroChain} gives a single decoupled free particle,
\begin{equation}
    \Omega_0 = M_0\,\delta v\wedge\delta q_0 = \delta p_0\wedge\delta q_0\,,\qquad
    p_0 = M_0 v\,,\qquad
    H_0 = \frac{1}{2}M_0 v^2 = \frac{p_0^2}{2M_0}\,,
    \label{eq:TwoInterfaceGeneralZeroCanonical}
\end{equation}
with canonical inertia
\begin{equation}
    M_0 = d + C_1^2 L_L + C_2^2 L_R =: A_C\,.
    \label{eq:TwoInterfaceCanonicalMass}
\end{equation}
The static flat direction is therefore shared identically by the coupled and decoupled theories, but its canonical free-particle inertia shifts from $M_0|_{C=0}=d$ to $A_C$. This single observation organizes all three infrared prescriptions studied in sections~\ref{sec:TwoDerivativeInterfaces}--\ref{sec:MultiInterfaceExtension}.

\subsection{Positive-frequency matching, reduced determinant, and additivity}

For positive frequencies $\phi_a(t,x)=\mathrm{e}^{-\mathrm{i}kt}f_a(x)$ with $k>0$, the outer Dirichlet conditions select the mode ansatz
\begin{align}
    f_1(x)&=A\sin\!\left[k\!\left(x+\frac{d}{2}+L_L\right)\right]\,, \qquad
    f_2(x)=B\cos\!\left[k\!\left(x+\frac{d}{2}\right)\right]+D\sin\!\left[k\!\left(x+\frac{d}{2}\right)\right]\,, \notag\\
    f_3(x)&=E\sin\!\left[k\!\left(\frac{d}{2}+L_R-x\right)\right]\,.
    \label{eq:TwoInterfaceModeAnsatz}
\end{align}
Writing $c_L=\cos(kL_L)$, $s_L=\sin(kL_L)$, and analogously $(c_d,s_d)$ and $(c_R,s_R)$, the one-sided endpoint data at $x=\mp\frac{d}{2}$ are
\begin{equation*}
    \begin{array}{c|cc}
        \text{position} & f & f'/k \\ \hline
        -\frac{d}{2}-0 & A s_L & A c_L \\
        -\frac{d}{2}+0 & B & D \\
        \frac{d}{2}-0 & B c_d + D s_d & -B s_d + D c_d \\
        \frac{d}{2}+0 & E s_R & -E c_R
    \end{array}
\end{equation*}
Substituting into eqs.~\eqref{eq:TwoInterfaceMatchingLeft}--\eqref{eq:TwoInterfaceMatchingRight} with $\partial_t=-\mathrm{i}k$ yields the homogeneous linear system $M(k)(A,B,D,E)^T=0$, where
\begin{equation}
    M(k)=
    \begin{pmatrix}
        c_L & \mathrm{i}C_1 & 0 & 0 \\
        \mathrm{i}C_1 s_L & 0 & 1 & 0 \\
        0 & s_d & -c_d & -\mathrm{i}C_2 s_R \\
        0 & \mathrm{i}C_2 c_d & \mathrm{i}C_2 s_d & -c_R
    \end{pmatrix}\,.
    \label{eq:TwoInterfaceMatchingMatrixMain}
\end{equation}
Evaluating $F_C(k):=\det M(k)$ gives the exact secular equation
\begin{align}
    F_C(k)={}&\cos(kd)\left[ C_1^2\cos(kL_R)\sin(kL_L) +C_2^2\cos(kL_L)\sin(kL_R)\right]\notag\\
    &+\sin(kd)\left[ \cos(kL_L)\cos(kL_R) -C_1^2C_2^2\sin(kL_L)\sin(kL_R)\right]=0\,,
    \label{eq:TwoInterfaceSecular}
\end{align}
which is manifestly even in each $C_i$, invariant under left--right exchange $(C_1,L_L)\leftrightarrow(C_2,L_R)$, and reduces at $C_1=C_2=0$ to the decoupled reference function
\begin{equation}
    F_0(k)=\sin(kd)\cos(kL_L)\cos(kL_R)\,.
    \label{eq:TwoInterfaceReferenceSecular}
\end{equation}
The positive roots $k_{n,0}$ of $F_0(k)$ are the union (counted with multiplicity) of the Dirichlet--Neumann outer towers $k_{n,L}=(n+\frac{1}{2})\pi/L_L$, $k_{n,R}=(n+\frac{1}{2})\pi/L_R$ ($n\ge 0$) and the Neumann--Neumann middle tower $k_{n,M}=n\pi/d$ ($n\ge 1$), whose omitted $n=0$ member is the static mode~\eqref{eq:TwoInterfaceZeroMode}.

\paragraph{Reduced positive-spectrum determinant.}
To isolate the positive-frequency spectrum $k_{n,C},k_{n,0}>0$ while keeping the entire-function normalization fixed by $M(k)$~\cite{Elizalde:1994gf,Kirsten:2003py,Dunne:2007rt}, we factor out the common simple zero at $k=0$ by defining
\begin{equation*}
    \widetilde F_C(k):=\frac{F_C(k)}{k}\,, \qquad \widetilde F_0(k):=\frac{F_0(k)}{k}\,.
\end{equation*}
Expanding around $k=0$ shows that the infrared slope is controlled directly by the canonical zero-mode inertia~\eqref{eq:TwoInterfaceCanonicalMass}:
\begin{equation}
    \widetilde F_C(0)=A_C\,, \qquad \widetilde F_0(0)=d\,, \qquad A_C = d+C_1^2L_L+C_2^2L_R\,.
    \label{eq:TwoInterfaceSmallKSlope}
\end{equation}
Along the positive imaginary axis $k=\mathrm{i}\kappa$ ($\kappa>0$), direct division gives the strictly positive ratio
\begin{equation}
    \frac{F_C(\mathrm{i}\kappa)}{F_0(\mathrm{i}\kappa)} =1+C_1^2C_2^2\tanh(\kappa L_L)\tanh(\kappa L_R) +\coth(\kappa d) \left[C_1^2\tanh(\kappa L_L)+C_2^2\tanh(\kappa L_R)\right]\,,
    \label{eq:TwoInterfaceImaginaryRatioMain}
\end{equation}
whose ultraviolet limit factorizes into the product of the two local single-interface factors,
\begin{equation}
    H_{\mathrm{UV}}:=\lim_{\kappa\to\infty} \frac{F_C(\mathrm{i}\kappa)}{F_0(\mathrm{i}\kappa)} =(1+C_1^2)(1+C_2^2)\,.
    \label{eq:TwoInterfaceHighFrequencyFactor}
\end{equation}

In the fixed normalization of eq.~\eqref{eq:TwoInterfaceMatchingMatrixMain}, the reduced Hadamard ratio reads
\begin{equation}
    \frac{\widetilde F_C(k)}{\widetilde F_0(k)} =\frac{A_C}{d} \prod_{n>0} \frac{1-k^2/k_{n,C}^2}{1-k^2/k_{n,0}^2}\,.
    \label{eq:TwoInterfaceHadamardRatio}
\end{equation}
Setting $G(k):=\frac{d}{A_C}\widetilde F_C(k)/\widetilde F_0(k)$ normalizes $G(0)=1$ with $G(\mathrm{i}\infty)=dH_{\mathrm{UV}}/A_C$. Since $G(\mathrm{i}\kappa)>0$ behaves as $1+\mathcal{O}(\kappa^2)$ near $\kappa=0$ and $\partial_\kappa\log G(\mathrm{i}\kappa)$ decays exponentially at large $\kappa$, the relative spectral zeta function on the strictly positive roots,
\begin{equation*}
    \Delta\zeta(s):=\sum_{n>0}\left(k_{n,C}^{-2s}-k_{n,0}^{-2s}\right) = \frac{\sin(\pi s)}{\pi}\int_0^\infty\!\mathrm{d}\kappa\,\kappa^{-2s}\,\partial_\kappa\log G(\mathrm{i}\kappa)\,,
\end{equation*}
extends analytically to $s=0$ (appendix~\ref{app:TwoInterfaceThermalMellin}), with $\Delta\zeta(0)=0$ and $\Delta\zeta'(0)=\log(dH_{\mathrm{UV}}/A_C)$. The reduced positive-spectrum determinant is therefore
\begin{equation}
    \operatorname{Det}_{\mathrm{red}} :=\exp\!\bigl[-\Delta\zeta'(0)\bigr] =\frac{A_C}{dH_{\mathrm{UV}}}\,.
    \label{eq:TwoInterfaceRelativeDeterminantRatio}
\end{equation}

The corresponding ratio of positive-frequency oscillator partition functions,
\begin{equation}
    \mathcal Z_{\mathrm{red}}(\beta;C_1,C_2) :=\prod_{n>0} \frac{\left[2\sinh\!\left(\beta\hbar k_{n,C}/2\right)\right]^{-1}} {\left[2\sinh\!\left(\beta\hbar k_{n,0}/2\right)\right]^{-1}}\,,
    \label{eq:TwoInterfaceRelativeThermalRatio}
\end{equation}
has a high-temperature expansion whose $\beta^0$ finite part $\Delta s_2^{(+)}:=\operatorname{FP}_{\beta\to 0}\log\mathcal Z_{\mathrm{red}}(\beta;C_1,C_2)$ is free of $\log\beta$ terms because $\Delta\zeta(0)=0$. Evaluating the Mellin representation in appendix~\ref{app:TwoInterfaceThermalMellin} yields
\begin{equation}
    \Delta s_2^{(+)}=-\frac{1}{2}\log \operatorname{Det}_{\mathrm{red}} =\frac{1}{2}\log \frac{d(1+C_1^2)(1+C_2^2)} {d+C_1^2L_L+C_2^2L_R}\,.
    \label{eq:TwoInterfaceRelativeFinitePart}
\end{equation}
Writing this relative to the isolated single-interface defect entropies $S_{\mathrm{defect}}(C_i)=\frac{1}{2}\log(1+C_i^2)$ separates the local ultraviolet sum from a geometry-dependent infrared interaction term,
\begin{equation}
    \Delta s_2^{(+)} = S_{\mathrm{defect}}(C_1) + S_{\mathrm{defect}}(C_2) + s_{\mathrm{int}}\,,\qquad
    s_{\mathrm{int}} := \frac{1}{2}\log\frac{d}{d+C_1^2L_L+C_2^2L_R}\,.
    \label{eq:TwoInterfaceInteractionFinitePart}
\end{equation}

\paragraph{Restoration of additivity by the canonical zero sector.}
Equation~\eqref{eq:TwoInterfaceInteractionFinitePart} shows that the positive-frequency spectrum is nonadditive by $\frac{1}{2}\log(d/A_C)$. Because the zero-frequency canonical pair~\eqref{eq:TwoInterfaceGeneralZeroCanonical} decouples symplectically from all positive-frequency oscillators, introducing a common infrared volume regulator $\mathcal{V}_0=\int\mathrm{d}q_0$ yields the canonical zero-mode partition function
\begin{equation}
    Z_0(\beta;C_1,C_2) = \int \frac{\mathrm{d}q_0\,\mathrm{d}p_0}{2\pi\hbar}\,\mathrm{e}^{-\beta p_0^2/(2A_C)} = \mathcal{V}_0\sqrt{\frac{A_C}{2\pi\beta\hbar^2}}\,.
    \label{eq:TwoInterfaceGeneralZeroZ}
\end{equation}
In the ratio of the volume-regulated canonical traces $Z_{\mathrm{can}}:=Z_0\,Z^{(+)}$, both $\mathcal{V}_0$ and the $\beta^{-1/2}$ factor cancel against the decoupled reference $C_1=C_2=0$, leaving a finite zero-mode ratio
\begin{equation}
    \frac{Z_0(\beta;C_1,C_2)}{Z_0(\beta;0,0)} = \sqrt{\frac{A_C}{d}}\,.
    \label{eq:TwoInterfaceZeroRatioAdditivity}
\end{equation}
Its logarithm $+\frac{1}{2}\log(A_C/d)$ cancels $s_{\mathrm{int}}$ identically in the high-temperature expansion, restoring strict additivity of the relative defect entropy for \emph{arbitrary} segment lengths $(L_L,d,L_R)$:
\begin{align}
    S_{\mathrm{defect}}(C_1,C_2) &:= \operatorname{FP}_{\beta\to 0}\log\frac{Z_{\mathrm{can}}(\beta;C_1,C_2)}{Z_{\mathrm{can}}(\beta;0,0)} \notag\\
    &= \Delta s_2^{(+)} + \frac{1}{2}\log\frac{A_C}{d} = \frac{1}{2}\log(1+C_1^2) + \frac{1}{2}\log(1+C_2^2)\,.
    \label{eq:TwoInterfaceGeneralAdditivity}
\end{align}
Thus the nonadditivity of $\Delta s_2^{(+)}$ is entirely the recoil of the canonical zero-mode inertia omitted from the positive-root determinant.

\subsection{Large-separation and short-distance contact limits}
\label{subsec:TwoInterfaceLimits}

At large separation $d$, the positive-spectrum interaction term $s_{\mathrm{int}}$ and the finite-temperature Matsubara remainder behave differently. Writing $B_C:=C_1^2L_L+C_2^2L_R$, the infrared slope ratio produces an algebraic $1/d$ series in the pure $\beta^0$ coefficient,
\begin{equation}
    s_{\mathrm{int}} =-\frac{B_C}{2d}+\frac{B_C^2}{4d^2}+\mathcal{O}(d^{-3})\,.
    \label{eq:TwoInterfaceLargeDistance}
\end{equation}
By contrast, at fixed finite temperature $\beta$, defining $a_1(\kappa)=C_1^2\tanh(\kappa L_L)$ and $a_2(\kappa)=C_2^2\tanh(\kappa L_R)$ with $\rho_i(\kappa)=(1-a_i)/(1+a_i)$ factorizes eq.~\eqref{eq:TwoInterfaceImaginaryRatioMain} as
\begin{equation}
    \frac{F_C(\mathrm{i}\kappa)}{F_0(\mathrm{i}\kappa)} =\frac{(1+a_1)(1+a_2)}{1-\mathrm{e}^{-2\kappa d}} \left[1-\rho_1(\kappa)\rho_2(\kappa)\,\mathrm{e}^{-2\kappa d}\right]\,.
    \label{eq:TwoInterfaceMultipleReflectionMain}
\end{equation}
At the lowest nonzero thermal scale $\kappa_1=2\pi/(\beta\hbar)$, multiple reflections across the middle segment are exponentially suppressed as $\mathcal{O}\!\left(\exp[-4\pi d/(\beta\hbar)]\right)$. In the volume-regulated canonical trace~\eqref{eq:TwoInterfaceGeneralAdditivity}, the algebraic $1/d$ contribution cancels against the zero-mode inertia, leaving only exponentially small finite-temperature corrections at large $d$.

In the opposite short-distance regime $d\to 0$, bringing two conformal interfaces together generally produces a Casimir singularity whose finite part depends on the ultraviolet renormalization scheme defining the fused interface~\cite{Bachas:2007td,Konechny:2015qla}. Taking $d\to 0$ directly within our fixed three-segment Hilbert space illustrates this infrared--ultraviolet sensitivity explicitly. The secular function~\eqref{eq:TwoInterfaceSecular} limits smoothly to
\begin{equation}
    F_{C,d=0}(k)=C_1^2\cos(kL_R)\sin(kL_L) +C_2^2\cos(kL_L)\sin(kL_R)\,,
    \label{eq:TwoInterfaceContactSecular}
\end{equation}
which still retains $L_L$ and $L_R$ separately, whereas the positive-spectrum finite term diverges logarithmically for $B_C>0$:
\begin{equation}
    \Delta s_2^{(+)} =\frac{1}{2}\log d +\frac{1}{2}\log\frac{(1+C_1^2)(1+C_2^2)} {C_1^2L_L+C_2^2L_R}+o(1)\,, \qquad d\to 0\,.
    \label{eq:TwoInterfaceContactDivergence}
\end{equation}
This divergence diagnoses the collapse of the separated three-segment reference geometry: both the reference infrared slope $\widetilde F_0(0)=d$ and the static-mode norm~\eqref{eq:TwoInterfaceCommonKernel} vanish as $d\to 0$, while the coupled inertia $A_C\to B_C$ remains finite. Restoring the canonical zero-mode ratio~\eqref{eq:TwoInterfaceZeroRatioAdditivity} cancels the $\frac{1}{2}\log d$ singularity in the high-temperature finite part~\eqref{eq:TwoInterfaceGeneralAdditivity}, yet defining a genuine fused two-field interface at $d=0$ requires integrating out the collapsing middle interval with a microscopic renormalization prescription (such as a fixed lattice ratio $d/a$ or an explicit contact Jacobian) rather than extrapolating the separated three-field family.

\paragraph{Physical status of the additive prescription.}
Within the three-segment Hamiltonian theory, two properties distinguish the volume-regulated canonical trace~\eqref{eq:TwoInterfaceGeneralAdditivity} as the physical defect entropy. First, the zero mode~\eqref{eq:TwoInterfaceFullZeroChain} is a canonical degree of freedom rather than a gauge redundancy; retaining its inertia $A_C$ cancels the algebraic $1/d$ recoil tail~\eqref{eq:TwoInterfaceLargeDistance} so that distant interfaces interact only through exponentially small thermal reflections~\eqref{eq:TwoInterfaceMultipleReflectionMain} and reproduce the sum of single-interface values. Second, static evaluation of the $\omega=0$ block in the Euclidean DtN reduction yields the same additive constant (section~\ref{sec:EuclideanDtNZeroSector}). Because unprimed noncompact traces diverge, however, this selection still depends on the infrared treatment of the zero sector via a common volume regulator $\mathcal{V}_0$.

\section{Euclidean Dirichlet-to-Neumann reduction and zero-sector prescriptions}
\label{sec:EuclideanDtNZeroSector}

To connect the Hamiltonian spectral calculation of section~\ref{sec:TwoDerivativeInterfaces} with the Euclidean path-integral formulation of Part~I~\cite{Deng:2026part1}, we perform a Dirichlet-to-Neumann (DtN) boundary reduction on the thermal circle~\cite{Burghelea:1992,Barvinsky:2005ms}. While the Matsubara determinant ratio matches the imaginary-axis secular ratio identically at every nonzero frequency, evaluating the static Matsubara block directly does not commute with taking the adiabatic $\omega\to 0^+$ limit. Resolving this mismatch unifies the three infrared prescriptions for the double-interface system.

\subsection{Boundary-reduced Matsubara kernel and nonzero-frequency match}

Applying the Wick rotation $t=-\mathrm{i}\tau$ ($\exp(\mathrm{i}S/\hbar)\to\exp(-S_E/\hbar)$) in the same convention as Part~I~\cite{Deng:2026part1} (sections~3.3 and~5.2) to eq.~\eqref{eq:TwoInterfaceActions} yields the Euclidean action on the thermal circle $\tau\sim\tau+\beta\hbar$,
\begin{align}
    S_E={}&\frac{1}{2}\sum_{a=1}^{3}\int_0^{\beta\hbar}\!\mathrm{d}\tau \int_{I_a}\!\mathrm{d}x\, \left[(\partial_\tau\phi_a)^2+(\partial_x\phi_a)^2\right] \notag\\
    &-\mathrm{i}C_1\int_0^{\beta\hbar}\!\mathrm{d}\tau\, \phi_1\!\left(-\frac{d}{2}-0,\tau\right)\partial_\tau\phi_2\!\left(-\frac{d}{2}+0,\tau\right) \notag\\
    &-\mathrm{i}C_2\int_0^{\beta\hbar}\!\mathrm{d}\tau\, \phi_2\!\left(\frac{d}{2}-0,\tau\right)\partial_\tau\phi_3\!\left(\frac{d}{2}+0,\tau\right)\,,
    \label{eq:EuclideanDtNAction}
\end{align}
with the centered intervals~\eqref{eq:TwoInterfaceIntervals} and outer Dirichlet conditions. Expanding each real field into Matsubara modes,
\begin{equation}
    \phi_a(x,\tau)=\sum_{n\in\mathbb Z}\phi_{a,n}(x)\,\mathrm{e}^{\mathrm{i}\omega_n\tau}\,, \qquad \omega_n=\frac{2\pi n}{\beta\hbar}\,, \qquad \phi_{a,-n}=\phi_{a,n}^{*}\,,
    \label{eq:EuclideanDtNMatsubaraExpansion}
\end{equation}
we integrate out the bulk interiors at fixed interface values. For $\omega>0$, the on-shell action of an interval of length $\ell$ with endpoint values $(u,v)$ defines the standard two-endpoint DtN kernel
\begin{equation}
    K_{\ell}(\omega)=\omega
    \begin{pmatrix} \coth(\omega\ell)&-\mathrm{csch}(\omega\ell)\\
        -\mathrm{csch}(\omega\ell)&\coth(\omega\ell)
    \end{pmatrix}\,.
    \label{eq:EuclideanDtNIntervalKernel}
\end{equation}
Imposing the outer Dirichlet conditions on $I_1$ and $I_3$ leaves four boundary values per Matsubara level,
\begin{equation}
    X_n=\bigl(q_{L,n},u_n,v_n,q_{R,n}\bigr)^T =\bigl(\phi_{1,n}(-\tfrac{d}{2}-0),\,\phi_{2,n}(-\tfrac{d}{2}+0),\,\phi_{2,n}(\tfrac{d}{2}-0),\,\phi_{3,n}(\tfrac{d}{2}+0)\bigr)^T\,.
    \label{eq:EuclideanDtNBoundaryVectorMain}
\end{equation}
Pairing conjugate levels $\pm n$ gives the reduced boundary action (appendix~\ref{app:EuclideanDtNConventions})
\begin{equation}
    S_{E,\partial}=\beta\hbar\left[ \frac{1}{2}X_0^TK_{\partial,C}^{(0)}X_0 +\sum_{n>0}X_{-n}^TK_{\partial,C}(\omega_n)X_n\right]\,, \qquad K_{\partial,C}(-\omega)=K_{\partial,C}(\omega)^T\,,
    \label{eq:EuclideanDtNMatsubaraPairing}
\end{equation}
where the four-endpoint Gaussian kernel at $\omega>0$ is
\begin{equation}
    K_{\partial,C}(\omega)=\omega
    \begin{pmatrix} \coth(\omega L_L)&C_1&0&0\\
        -C_1&\coth(\omega d)&-\mathrm{csch}(\omega d)&0\\
        0&-\mathrm{csch}(\omega d)&\coth(\omega d)&C_2\\
        0&0&-C_2&\coth(\omega L_R)
    \end{pmatrix}\,.
    \label{eq:EuclideanDtNBoundaryKernel}
\end{equation}
The antisymmetric entries $\pm\omega C_i$ survive in~\eqref{eq:EuclideanDtNMatsubaraPairing} because they pair conjugate Fourier vectors $X_{-n}$ and $X_n$.

\begin{figure}[t]
    \centering
    \begin{minipage}[t]{0.48\textwidth}
        \centering
        \includegraphics[width=\textwidth]{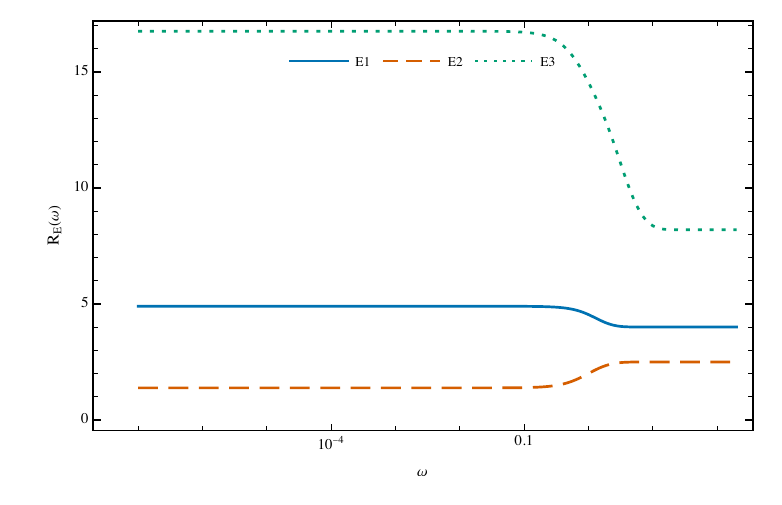}
    \end{minipage}\hfill
    \begin{minipage}[t]{0.48\textwidth}
        \centering
        \includegraphics[width=\textwidth]{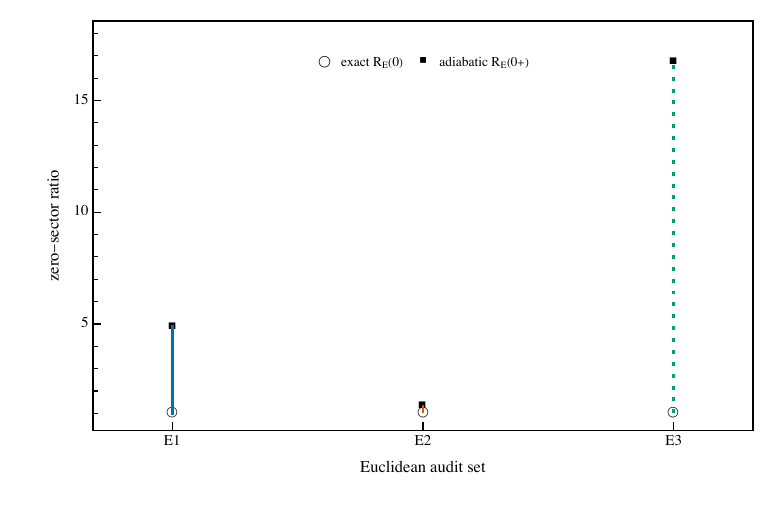}
    \end{minipage}
    \caption{Left: boundary-reduced Matsubara ratio $R_E(\omega)$ for the three parameter sets E1--E3 of appendix~\ref{app:EuclideanDtNValidation}, matching $F_C(\mathrm{i}\omega)/F_0(\mathrm{i}\omega)$ identically. Right: mismatch between the strict static pseudodeterminant ratio $R_E^{\mathrm{exact}}(0)=1$ and the adiabatic limit $R_E(0^+)=A_C/d$.}
    \label{fig:EuclideanDtNFrequencyAndZeroComparison}
\end{figure}

Evaluating $\det K_{\partial,C}(\omega)$ and dividing by the decoupled kernel $K_{\partial,0}(\omega)$ at $C_1=C_2=0$ yields, for every $\omega>0$,
\begin{align}
    R_E(\omega) &:=\frac{\det K_{\partial,C}(\omega)}{\det K_{\partial,0}(\omega)} \notag\\
    &=1+C_1^2C_2^2\tanh(\omega L_L)\tanh(\omega L_R) +\coth(\omega d) \left[C_1^2\tanh(\omega L_L) +C_2^2\tanh(\omega L_R)\right]\,.
    \label{eq:EuclideanDtNRatio}
\end{align}
Comparison with eq.~\eqref{eq:TwoInterfaceImaginaryRatioMain} establishes the exact nonzero-frequency identity
\begin{equation}
    R_E(\omega)=\frac{F_C(\mathrm{i}\omega)} {F_0(\mathrm{i}\omega)}\,, \qquad \omega>0\,,
    \label{eq:EuclideanDtNSecularIdentity}
\end{equation}
with adiabatic infrared and ultraviolet endpoints
\begin{align}
    \lim_{\omega\to 0^+}R_E(\omega) &=\frac{A_C}{d}\,, &A_C&=d+C_1^2L_L+C_2^2L_R\,, \label{eq:EuclideanDtNDynamicIR}\\
    \lim_{\omega\to\infty}R_E(\omega) &=H_{\mathrm{UV}}\,, &H_{\mathrm{UV}}&=(1+C_1^2)(1+C_2^2)\,.
    \label{eq:EuclideanDtNUV}
\end{align}
Figure~\ref{fig:EuclideanDtNFrequencyAndZeroComparison} illustrates $R_E(\omega)$ and its infrared endpoint across representative parameter sets defined in appendix~\ref{app:EuclideanDtNValidation}.

\subsection{Noncommuting static and adiabatic limits}
\label{subsec:EuclideanDtNZeroObstruction}

At exact $\omega=0$, the interface terms in eq.~\eqref{eq:EuclideanDtNAction} drop out identically because each contains $\partial_\tau$. The target and reference static boundary kernels therefore coincide:
\begin{equation}
    K_{\partial,C}^{(0)}=K_{\partial,0}^{(0)}=
    \begin{pmatrix} L_L^{-1}&0&0&0\\
        0&d^{-1}&-d^{-1}&0\\
        0&-d^{-1}&d^{-1}&0\\
        0&0&0&L_R^{-1}
    \end{pmatrix}\,.
    \label{eq:EuclideanDtNExactStaticKernel}
\end{equation}
Both matrices annihilate $u_\mathrm{z}:=(0,1,1,0)^T$, the boundary image of the static mode~\eqref{eq:TwoInterfaceZeroMode}. Factoring out the common flat-direction volume and taking the pseudodeterminant over the three nonzero eigenvalues~\cite{McKane:1995vp} gives
\begin{equation}
    \operatorname{pdet}K_{\partial,C}^{(0)} =\operatorname{pdet}K_{\partial,0}^{(0)} =\frac{2}{L_LdL_R}\,, \qquad R_E^{\mathrm{exact}}(0) :=\frac{\operatorname{pdet}K_{\partial,C}^{(0)}} {\operatorname{pdet}K_{\partial,0}^{(0)}}=1\,.
    \label{eq:EuclideanDtNExactZeroRatio}
\end{equation}
Equivalently, lifting only this static null direction via $K_{\partial,X,\varepsilon}^{(0)}:=K_{\partial,X}^{(0)}+\varepsilon^2P_{\mathrm{z}}$ ($X\in\{C,0\}$), with rank-one projector $P_{\mathrm{z}}:=u_{\mathrm{z}}u_{\mathrm{z}}^T/(u_{\mathrm{z}}^Tu_{\mathrm{z}})$, gives $\det K_{\partial,C,\varepsilon}^{(0)}/\det K_{\partial,0,\varepsilon}^{(0)}=1$ for all $\varepsilon>0$. Because unprimed noncompact traces diverge, this static-projector prescription is not selected uniquely without declaring the infrared regulator.

Comparing eqs.~\eqref{eq:EuclideanDtNDynamicIR} and~\eqref{eq:EuclideanDtNExactZeroRatio} reveals that static evaluation and the adiabatic limit do not commute whenever $C_1$ or $C_2$ is nonzero:
\begin{equation}
    R_E^{\mathrm{exact}}(0)=1 \neq \lim_{\omega\to 0^+}R_E(\omega)=\frac{A_C}{d}\,.
    \label{eq:EuclideanDtNNoncommutingLimits}
\end{equation}
The physical origin of this noncommutativity is transparent from the structure of $K_{\partial,C}(\omega)$ and the canonical zero sector~\eqref{eq:TwoInterfaceGeneralZeroCanonical}. Setting $\omega=0$ directly removes the derivative couplings, leaving a purely configuration-space static block insensitive to $C_i$. Taking $\omega>0$ first keeps the $\mathcal{O}(\omega)$ interface mixing alive; in the middle segment, the soft eigenvalue along $u_{\mathrm{z}}$ scales as $\frac{1}{2}d\omega^2+\mathcal{O}(\omega^4)$ and competes at $\mathcal{O}(\omega^2)$ with the Schur complement of the $\mathcal{O}(\omega)$ interface mixing, elevating the effective inertia from $d$ to $A_C=d+C_1^2L_L+C_2^2L_R$. In real time, this reflects the fact that a purely static constant $\phi_2=b_2$ decouples from the interfaces, whereas any time-dependent shift $\phi_2=b(t)+\psi_2$ generates endpoint cross terms $C_1\psi_1\bigl(-\tfrac{d}{2}-0\bigr)\dot b + C_2 b\,\dot\psi_3\bigl(\tfrac{d}{2}+0\bigr)$ and excites the linear outer slopes of the canonical chain~\eqref{eq:TwoInterfaceFullZeroChain}. Consistently, adding a local Hamiltonian pinning mass $\frac{1}{2}\varepsilon^2 q_0^2$ to the canonical zero mode~\eqref{eq:TwoInterfaceGeneralZeroCanonical} shifts its frequency to $\varepsilon/\sqrt{A_C}$, so the lifted zero-mode partition ratio tends to $\sqrt{A_C/d}$ rather than unity (appendix~\ref{app:TwoInterfaceZeroMode}).

We also note why finite-dimensional zero-sector choices alter the $\beta^0$ constant: for a single harmonic oscillator $Z_\omega(\beta)=[2\sinh(\beta\hbar\omega/2)]^{-1}$, shifting the frequency from $\omega$ to $\omega'$ shifts both $\log Z_\omega$ and the entropy $\mathcal{S}_\omega=(1-\beta\partial_\beta)\log Z_\omega$ by
\begin{equation}
    \lim_{\beta\to 0^+}\left[\log Z_\omega-\log Z_{\omega'}\right]
    =\lim_{\beta\to 0^+}\left[\mathcal{S}_\omega-\mathcal{S}_{\omega'}\right]
    =\log\frac{\omega'}{\omega}\,,
    \label{eq:EuclideanDtNFiniteModeCounterexample}
\end{equation}
so the infrared prescription directly enters the high-temperature finite term and forbids arbitrary deletion of finitely many positive roots.

\subsection{Unified classification of infrared zero-sector prescriptions}

\begin{figure}[t]
    \centering
    \begin{minipage}[t]{0.48\textwidth}
        \centering
        \includegraphics[width=\textwidth]{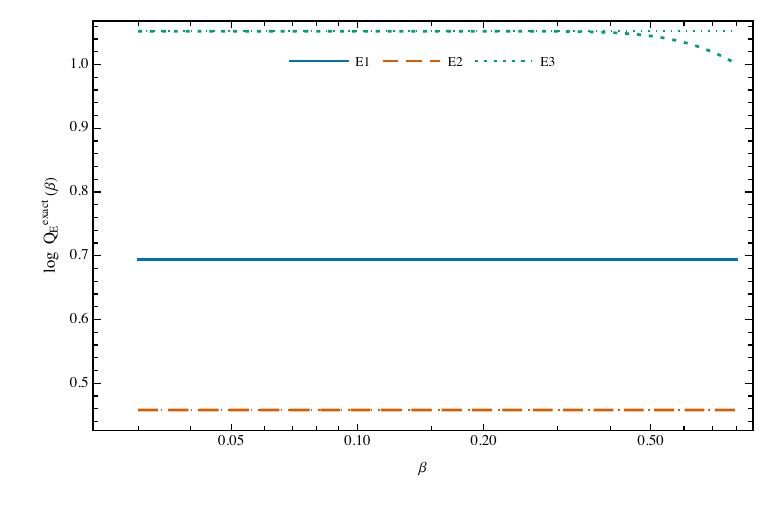}
    \end{minipage}\hfill
    \begin{minipage}[t]{0.48\textwidth}
        \centering
        \includegraphics[width=\textwidth]{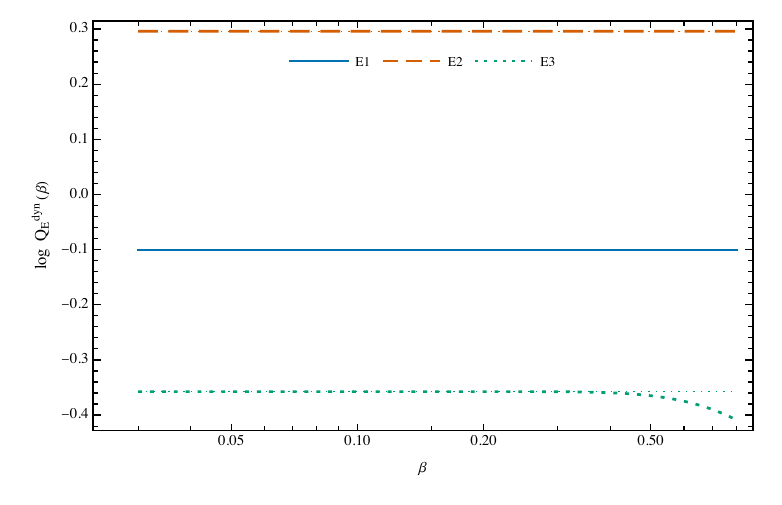}
    \end{minipage}
    \caption{Reduced Matsubara thermal quotients $\log\mathcal Q_E^{[P]}(\beta)$ for parameter sets E1--E3. Left: the strict static block approaches the additive value $\frac{1}{2}\log H_{\mathrm{UV}}$. Right: the adiabatic zero-block replacement $R_E(0^+)=A_C/d$ approaches the positive-spectrum finite term $\Delta s_2^{(+)}=\frac{1}{2}\log(dH_{\mathrm{UV}}/A_C)$. Dotted lines mark the analytic asymptotes.}
    \label{fig:EuclideanDtNThermalPrescriptions}
\end{figure}

Defining the ultraviolet-normalized response $D_E(\omega):=R_E(\omega)/H_{\mathrm{UV}}$, the reduced Matsubara quotient under a zero-sector prescription $P$ reads
\begin{equation}
    \log\mathcal Q_E^{[P]}(\beta) :=-\frac{1}{2}\log D_E^{[P]}(0) -\sum_{n=1}^{\infty}\log D_E(\omega_n)\,,
    \label{eq:EuclideanDtNReducedThermalQuotient}
\end{equation}
where each paired level $\pm n$ ($n\ge 1$) forms a complex Gaussian contributing $-\log D_E(\omega_n)$, while the real $n=0$ block carries the factor $-\frac{1}{2}$. Because $\log D_E(\omega)=\mathcal{O}(\mathrm{e}^{-2\ell_{\min}\omega})$ with $\ell_{\min}=\min\{L_L,d,L_R\}$, the nonzero-frequency sum vanishes exponentially as $\beta\to 0$ (appendix~\ref{app:EuclideanDtNExactStaticDerivation}), so the entire high-temperature constant is fixed by $D_E^{[P]}(0)$:
\begin{align}
    D_E^{\mathrm{exact}}(0)&=\frac{1}{H_{\mathrm{UV}}}\,, & \operatorname{FP}_{\beta\to 0} \log\mathcal Q_E^{\mathrm{exact}}(\beta) &=\frac{1}{2}\log H_{\mathrm{UV}}\,,
    \label{eq:EuclideanDtNExactThermalConstant}\\
    D_E^{\mathrm{dyn}}(0)&=\frac{A_C}{dH_{\mathrm{UV}}}\,, & \operatorname{FP}_{\beta\to 0} \log\mathcal Q_E^{\mathrm{dyn}}(\beta) &=\frac{1}{2}\log\frac{dH_{\mathrm{UV}}}{A_C} = \Delta s_2^{(+)}\,.
    \label{eq:EuclideanDtNDynamicThermalConstant}
\end{align}
Their difference is independent of temperature,
\begin{equation}
    \log\mathcal Q_E^{\mathrm{exact}}(\beta) -\log\mathcal Q_E^{\mathrm{dyn}}(\beta) =\frac{1}{2}\log\frac{A_C}{d}\,.
    \label{eq:EuclideanDtNThermalPrescriptionGap}
\end{equation}
Figure~\ref{fig:EuclideanDtNThermalPrescriptions} displays the convergence of both Matsubara quotients to their respective high-temperature asymptotes.

Table~\ref{tab:EuclideanDtNZeroSectorTaxonomy} brings together the three infrared zero-sector prescriptions obtained in sections~\ref{sec:TwoDerivativeInterfaces} and~\ref{sec:EuclideanDtNZeroSector}. The positive-spectrum reduced determinant omits the canonical zero mode and therefore misses its inertia factor $\sqrt{A_C/d}$; in the Euclidean Matsubara representation, this same omission corresponds to replacing the static block by the adiabatic endpoint $R_E(0^+)=A_C/d$. Conversely, both the volume-regulated canonical trace (which restores the free-particle zero mode $M_0=A_C$) and the strict static Euclidean DtN quotient (where $R_E^{\mathrm{exact}}(0)=1$ automatically cancels the common flat volume) yield the exact additive defect entropy $\frac{1}{2}\log H_{\mathrm{UV}}=S_{\mathrm{defect}}(C_1)+S_{\mathrm{defect}}(C_2)$ for arbitrary segment lengths. In section~\ref{sec:MultiInterfaceExtension}, we verify that this canonical zero-mode cancellation generalizes to chains of arbitrarily many interfaces.

\begin{table}[t]
    \centering
    \small
    \setlength{\tabcolsep}{4pt}
    \renewcommand{\arraystretch}{1.25}
    \begin{tabular*}{\textwidth}{@{\extracolsep{\fill}}>{\raggedright\arraybackslash}p{0.25\textwidth} >{\raggedright\arraybackslash}p{0.26\textwidth} >{\raggedright\arraybackslash}p{0.22\textwidth} >{\raggedright\arraybackslash}p{0.19\textwidth}@{}}
        \toprule
        Infrared prescription & $k=0$ / $\omega=0$ treatment & High-$T$ constant & Additivity\\
        \midrule
        Positive-spectrum reduction (or adiabatic $\mathcal Q_E^{\mathrm{dyn}}$) & Common zero factored out; $R_E(0^+)=A_C/d$ & $\Delta s_2^{(+)}=\tfrac{1}{2}\log\bigl(\tfrac{dH_{\mathrm{UV}}}{A_C}\bigr)$ & Nonadditive ($+\tfrac{1}{2}\log\tfrac{d}{A_C}$)\\[4pt]
        Volume-regulated canonical trace $Z_{\mathrm{can}}$ & Free-particle mode $M_0=A_C$ retained with $\mathcal{V}_0$ & $S_{\mathrm{defect}}=\tfrac{1}{2}\log H_{\mathrm{UV}}$ & Exact for all $(L_L,d,L_R)$\\[4pt]
        Euclidean DtN strict static quotient $\mathcal Q_E^{\mathrm{exact}}$ & Static block at $\omega=0$ first; $R_E^{\mathrm{exact}}(0)=1$ & $\tfrac{1}{2}\log H_{\mathrm{UV}}$ & Exact for all $(L_L,d,L_R)$\\
        \bottomrule
    \end{tabular*}
    \caption{Unified comparison of the three infrared zero-sector prescriptions for the general real double-interface model ($A_C=d+C_1^2L_L+C_2^2L_R$, $H_{\mathrm{UV}}=(1+C_1^2)(1+C_2^2)$).}
    \label{tab:EuclideanDtNZeroSectorTaxonomy}
\end{table}

\section{Multi-interface chains and exact additivity}\label{sec:MultiInterfaceExtension}

In sections~\ref{sec:TwoDerivativeInterfaces} and~\ref{sec:EuclideanDtNZeroSector}, we showed that retaining the canonical zero mode with a common infrared volume regulator $\mathcal{V}_0$ restores exact additivity of the double-interface defect entropy for arbitrary segment lengths. We now examine how this mechanism operates directly on equal-length real chains of $\mathcal{N}$ interfaces, where the oscillator spectrum admits an explicit tower decomposition while the zero sector depends on the parity of $\mathcal{N}$.

\subsection{Equal-length double-interface benchmark}\label{subsec:EqualLengthDoubleBenchmark}

Specializing the centered three-segment model of section~\ref{sec:TwoDerivativeInterfaces} directly to equal lengths $L_L=d=L_R=L$ places the fields on $I_1=[-\frac{3}{2}L,-\frac{1}{2}L]$, $I_2=[-\frac{1}{2}L,\frac{1}{2}L]$, and $I_3=[\frac{1}{2}L,\frac{3}{2}L]$, with interfaces at $x=\mp\frac{1}{2}L$. The canonical zero-frequency chain~\eqref{eq:TwoInterfaceFullZeroChain} and its Hamiltonian~\eqref{eq:TwoInterfaceGeneralZeroCanonical} reduce immediately to
\begin{equation}
    \phi_1 = C_1 v \left(x+\frac{3}{2}L\right)\,, \quad \phi_2 = q_0 + v t\,, \quad \phi_3 = C_2 v \left(x-\frac{3}{2}L\right)\,,
    \label{eq:MultiTwoInterfaceZeroMode}
\end{equation}
and
\begin{equation}
    H_0 = \frac{1}{2} L\left(1+C_1^2+C_2^2\right) v^2 = \frac{p_0^2}{2L\left(1+C_1^2+C_2^2\right)}\,,
    \label{eq:TwoInterfaceZeroHamiltonian}
\end{equation}
with canonical momentum $p_0=L(1+C_1^2+C_2^2)v$. Likewise, setting $L_L=d=L_R=L$ in the general secular equation~\eqref{eq:TwoInterfaceSecular} yields the factorized quantization condition
\begin{equation}
    0 = \sin(kL) \left[\left(1+C_1^2+C_2^2\right) \cos^2(kL) - C_1^2C_2^2\sin^2(kL)\right]\,.
    \label{eq:TwoInterfaceQuantization}
\end{equation}
For $C_1C_2\neq0$, we parametrize the two shifted towers in~\eqref{eq:TwoInterfaceQuantization} by an angle $\Delta$ defined through
\begin{equation}
    \tan \Delta := \frac{\sqrt{1+C_1^2+C_2^2}}{|C_1C_2|}\,, \quad \Delta\in \left(0,\frac{\pi}{2}\right)\,.
    \label{eq:TwoInterfaceDelta}
\end{equation}
When $C_1C_2=0$, one reaches the decoupled limit $\Delta=\frac{\pi}{2}$, where the two shifted towers merge into degenerate half-integer towers.
The positive spectrum is then
\begin{equation}
    \left\{\frac{n\pi}{L}\;\middle|\; n\in\left\{1,2,\ldots\right\}\right\} \cup \left\{\frac{n\pi+\Delta}{L}\;\middle|\; n\in\left\{0,1,\ldots\right\}\right\} \cup \left\{\frac{n\pi-\Delta}{L}\;\middle|\; n\in\left\{1,2,\ldots\right\}\right\}\,.
    \label{eq:TwoInterfaceSpectrum}
\end{equation}
With the common infrared volume regulator $\mathcal{V}_0=\int\mathrm{d}q_0$, the zero mode~\eqref{eq:MultiTwoInterfaceZeroMode} contributes
\begin{equation}
    Z_0 = \int \frac{\mathrm{d}q_0\,\mathrm{d}p_0}{2\pi\hbar}\, \mathrm{e}^{-\beta\frac{p_0^2}{2L\left(1+C_1^2+C_2^2\right)}} = \mathcal{V}_0 \sqrt{\frac{L\left(1+C_1^2+C_2^2\right)}{2\pi\beta\hbar^2}}\,,
    \label{eq:TwoInterfaceZeroPartition}
\end{equation}
and hence
\begin{equation}
    \log Z_0 = \log \mathcal{V}_0 + \frac{1}{2} \log \left(1+C_1^2+C_2^2\right) + \frac{1}{2} \log \frac{L}{2\pi\beta\hbar^2}\,.
    \label{eq:TwoInterfaceZeroLogPartition}
\end{equation}
The oscillator contribution associated with~\eqref{eq:TwoInterfaceSpectrum} is
\begin{equation}
    Z_\emptyset = \mathrm{Tr}_\emptyset\,\mathrm{e}^{-\beta H} = \prod_{n=1}^\infty \frac{1}{2\sinh\!\left[\frac{\beta\hbar}{2L}n\pi\right]} \prod_{n=0}^\infty \frac{1}{2\sinh\!\left[\frac{\beta\hbar}{2L}\left(n\pi+\Delta\right)\right]} \prod_{n=1}^\infty \frac{1}{2\sinh\!\left[\frac{\beta\hbar}{2L}\left(n\pi-\Delta\right)\right]}\,,
    \label{eq:TwoInterfaceOscillatorPartition}
\end{equation}
so that Hurwitz-$\zeta$ regularization of the vacuum energy gives
\begin{multline}
    \log Z_\emptyset = \frac{\pi\beta\hbar}{2L} \left[\left(\frac{\Delta}{\pi}\right)^2-\frac{\Delta}{\pi}+\frac{1}{4}\right] \\ - \sum_{n=1}^\infty \log \left(1-\mathrm{e}^{-\frac{\beta\hbar}{L}n\pi}\right) - \sum_{n=0}^\infty \log \left(1-\mathrm{e}^{-\frac{\beta\hbar}{L}\left(n\pi+\Delta\right)}\right) - \sum_{n=1}^\infty \log \left(1-\mathrm{e}^{-\frac{\beta\hbar}{L}\left(n\pi-\Delta\right)}\right)\,.
    \label{eq:TwoInterfaceOscillatorLogPartition}
\end{multline}
In the high-temperature expansion one uses the Dedekind-eta asymptotics~\cite{apostol2012modular}
\begin{equation}
    \sum_{n=1}^\infty \log \left(1-\mathrm{e}^{-\frac{\beta\hbar}{L}n\pi}\right) = \log \left(\mathrm{e}^{-\frac{\beta\hbar}{L}\pi};\mathrm{e}^{-\frac{\beta\hbar}{L}\pi}\right)_\infty = -\frac{\pi/6}{\beta\hbar/L} + \frac{1}{2} \log \frac{2}{\beta\hbar/L} + \mathcal{O}(\beta)\,,
    \label{eq:TwoInterfaceEtaExpansion}
\end{equation}
together with the shifted-pair expansion from Part~I~\cite{Deng:2026part1}, giving
\begin{equation}
    \log Z_\emptyset = \frac{\pi/2}{\beta\hbar/L} - \frac{1}{2} \log \frac{2}{\beta\hbar/L} - \log \left(2\sin\Delta\right) + \mathcal{O}(\beta)\,.
    \label{eq:TwoInterfaceOscillatorExpansion}
\end{equation}
Combining~\eqref{eq:TwoInterfaceZeroLogPartition} and~\eqref{eq:TwoInterfaceOscillatorExpansion} cancels the $\log\beta$ terms, and using the identity $\sin\Delta=\bigl[(1+C_1^2+C_2^2)/((1+C_1^2)(1+C_2^2))\bigr]^{1/2}$ eliminates the collective inertia $1+C_1^2+C_2^2$:
\begin{equation}
    \log Z(\beta;C_1,C_2) = \frac{\pi/2}{\beta\hbar/L} + \log \frac{\mathcal{V}_0}{\sqrt{4\pi\hbar}} + \frac{1}{2}\log\frac{1+C_1^2}{2} + \frac{1}{2}\log\frac{1+C_2^2}{2} + \mathcal{O}(\beta)\,.
    \label{eq:TwoInterfaceFinitePartition}
\end{equation}
Forming the thermal entropy $S(\beta;C_1,C_2)=(1-\beta\partial_\beta)\log Z(\beta;C_1,C_2)$ and subtracting the same-family decoupled reference at $C_1=C_2=0$ cancels both the infrared volume term $\log\!\left(\mathcal{V}_0/\sqrt{4\pi\hbar}\right)$ and the decoupled offset $-\log 2$, yielding the relative defect entropy
\begin{equation}
    S_{\mathrm{defect}}(C_1,C_2) = \lim_{\beta\to 0}\bigl[S(\beta;C_1,C_2) - S(\beta;0,0)\bigr] = \frac{1}{2}\log\left(1+C_1^2\right) + \frac{1}{2}\log\left(1+C_2^2\right)\,.
    \label{eq:TwoInterfaceDefectEntropy}
\end{equation}
Thus additivity emerges only after assembling the oscillator finite part and the canonical zero-mode inertia, even though the individual shifted towers depend on the collective angle~\eqref{eq:TwoInterfaceDelta}. We now prove that this cancellation persists for an arbitrary number of interfaces.

\subsection{General \texorpdfstring{$\mathcal{N}$}{N}-interface spectrum and exact additivity}\label{subsec:GeneralMultiInterfaceSpectrum}

For the general chain, let there be $\mathcal{N}$ interfaces and $\mathcal{N}+1$ equal segments. We place the interface locations at
\begin{equation}
    x_a=\left(a-\frac{\mathcal{N}+1}{2}\right)L\,, \quad a=0,1,\ldots,\mathcal{N}+1\,,
    \label{eq:MultiInterfaceCoordinates}
\end{equation}
so that the $j$-th interval is
\begin{equation}
    I_j=\left[x_{j-1},x_j\right]\,, \quad j=1,\ldots,\mathcal{N}+1\,.
    \label{eq:MultiInterfaceIntervals}
\end{equation}
The field on $I_j$ is denoted by $\phi_j$, and the interface at $x_a$ carries coupling $C_a$. The direct generalization of~\eqref{eq:TwoInterfaceActions} is
\begin{multline}
    S_{\mathcal{N}}=\sum_{j=1}^{\mathcal{N}+1}\int_{t_i}^{t_f}\mathrm{d}t\int_{x_{j-1}}^{x_j}\mathrm{d}x\,\frac{1}{2}\left[\left(\partial_t\phi_j\right)^2-\left(\partial_x\phi_j\right)^2\right] \\
    +\sum_{a=1}^{\mathcal{N}}\int_{t_i}^{t_f}\mathrm{d}t\,C_a\phi_a\left(t,x_a-0\right)\partial_t\phi_{a+1}\left(t,x_a+0\right)\,.
    \label{eq:MultiInterfaceAction}
\end{multline}
The outer boundary conditions are
\begin{equation}
    \phi_1\left(t,x_0\right)=0\,, \quad \phi_{\mathcal{N}+1}\left(t,x_{\mathcal{N}+1}\right)=0\,,
    \label{eq:MultiInterfaceDirichlet}
\end{equation}
and varying~\eqref{eq:MultiInterfaceAction} gives the free bulk equations together with
\begin{align}
    0&=-\partial_x\phi_a\left(t,x_a-0\right)+C_a\partial_t\phi_{a+1}\left(t,x_a+0\right)\,, \notag\\
    0&=\partial_x\phi_{a+1}\left(t,x_a+0\right)-C_a\partial_t\phi_a\left(t,x_a-0\right)\,, \quad a=1,\ldots,\mathcal{N}\,.
    \label{eq:MultiInterfaceConditions}
\end{align}
We first assume that all couplings $C_a$ are nonzero to carry out the polynomial-recursion and parity-Pfaffian proof, and then verify continuity across rank-dropping cuts where internal couplings vanish at the end of this subsection.

We first determine the nonzero-mode spectrum. For a mode $\phi_j=\mathrm{e}^{-\mathrm{i}kt}f_j(x)$ with $k>0$, introduce the one-sided interface values
\begin{equation}
    u_a=f_a\left(x_a-0\right)\,, \quad v_a=f_{a+1}\left(x_a+0\right)\,, \quad a=1,\ldots,\mathcal{N}\,,
    \label{eq:MultiInterfaceEndpointValues}
\end{equation}
with $v_0=0$ and $u_{\mathcal{N}+1}=0$ imposed by~\eqref{eq:MultiInterfaceDirichlet}. Expressing the solution on each interval in terms of its endpoint values, the two conditions in~\eqref{eq:MultiInterfaceConditions} become
\begin{align}
    \cos\left(kL\right)u_a-v_{a-1}+\mathrm{i}C_a\sin\left(kL\right)v_a&=0\,, \notag\\
    u_{a+1}-\cos\left(kL\right)v_a+\mathrm{i}C_a\sin\left(kL\right)u_a&=0\,.
    \label{eq:MultiInterfaceLinearSystem}
\end{align}
For $\sin\left(kL\right)\neq0$, equation~\eqref{eq:MultiInterfaceLinearSystem} is a $2\mathcal{N}\times2\mathcal{N}$ linear system. Let $D_b$ denote its leading principal minors after ordering the variables as $u_1,v_1,u_2,v_2,\ldots,u_{\mathcal{N}},v_{\mathcal{N}}$. They obey
\begin{equation}
    D_0=1\,, \quad D_1=\cos\left(kL\right)\,,
\end{equation}
and, with $D_{2a}$ for $a=1,\ldots,\mathcal{N}$ and $D_{2a+1}$ for $a=1,\ldots,\mathcal{N}-1$,
\begin{align}
    D_{2a}&=-\cos\left(kL\right)D_{2a-1}+C_a^2\sin^2\left(kL\right)D_{2a-2}\,, \notag\\
    D_{2a+1}&=\cos\left(kL\right)D_{2a}+D_{2a-1}\,.
    \label{eq:MultiInterfaceDetRecursion}
\end{align}
The determinant condition is $D_{2\mathcal{N}}=0$. To make its roots transparent, it is useful to remove the overall trigonometric factors and introduce two polynomials $P_a(y)$ and $R_a(y)$. With $y=\cot^2\left(kL\right)$, the minors in~\eqref{eq:MultiInterfaceDetRecursion} are related to these polynomials by
\begin{align}
    D_{2a}&=\sin^{2a}\left(kL\right)P_a\left(\cot^2\left(kL\right)\right)\,, \notag\\
    D_{2a+1}&=\cos\left(kL\right)\sin^{2a}\left(kL\right)R_a\left(\cot^2\left(kL\right)\right)\,.
    \label{eq:MultiInterfaceDPRRelation}
\end{align}
The polynomial $P_a$ therefore encodes the even principal minor that becomes the quantization determinant, while $R_a$ is the corresponding auxiliary polynomial needed to propagate the odd minors. Substituting~\eqref{eq:MultiInterfaceDPRRelation} into~\eqref{eq:MultiInterfaceDetRecursion} gives
\begin{equation}
    P_0(y)=1\,, \quad R_0(y)=1\,,
\end{equation}
\begin{align}
    P_a(y)&=C_a^2P_{a-1}(y)-yR_{a-1}(y)\,, \notag\\
    R_a(y)&=P_a(y)+\left(1+y\right)R_{a-1}(y)\,.
    \label{eq:MultiInterfacePolynomialRecursion}
\end{align}
The shifted spectrum is therefore obtained from
\begin{equation}
    P_{\mathcal{N}}\left(\cot^2\left(kL\right)\right)=0\,.
    \label{eq:MultiInterfaceShiftPolynomial}
\end{equation}
Let $y_\alpha$ be the positive roots of $P_{\mathcal{N}}$, and define $\Delta_\alpha$ by
\begin{equation}
    y_\alpha=\cot^2\Delta_\alpha\,, \quad 0<\Delta_\alpha<\frac{\pi}{2}\,.
    \label{eq:MultiInterfacePhaseDefinition}
\end{equation}
Then each root gives the pair of shifted towers
\begin{equation}
    k_{\ell,\alpha}^{(+)}=\frac{\ell\pi+\Delta_\alpha}{L}\,, \quad \ell=0,1,2,\ldots\,; \qquad k_{\ell,\alpha}^{(-)}=\frac{\ell\pi-\Delta_\alpha}{L}\,, \quad \ell=1,2,\ldots\,.
    \label{eq:MultiInterfaceShiftedTowers}
\end{equation}
For $\mathcal{N}=2\mathcal{M}-1$ there are $\mathcal{M}$ such shifted pairs and no unshifted oscillator tower. Substituting $\sin(kL)=0$ directly into the original matching conditions~\eqref{eq:MultiInterfaceConditions} shows that no nontrivial unshifted solution exists for odd $\mathcal{N}$, whereas for $\mathcal{N}=2\mathcal{M}$ there are $\mathcal{M}$ shifted pairs and, in addition, the unshifted tower
\begin{equation}
    k_\ell^{(0)}=\frac{\ell\pi}{L}\,, \quad \ell=1,2,\ldots\,.
    \label{eq:MultiInterfaceUnshiftedTower}
\end{equation}

The entropy depends on the shifted phases only through their product. The recurrence~\eqref{eq:MultiInterfacePolynomialRecursion} implies
\begin{equation}
    P_{\mathcal{N}}(-1)=\prod_{a=1}^{\mathcal{N}}\left(1+C_a^2\right)\,.
    \label{eq:MultiInterfacePminusOne}
\end{equation}
Indeed, at $y=-1$ one has $R_a(-1)=P_a(-1)$, and hence $P_a(-1)=\left(1+C_a^2\right)P_{a-1}(-1)$. If
\begin{equation}
    P_{\mathcal{N}}(y)=A_{\mathcal{N}}\prod_{\alpha=1}^{\lceil\mathcal{N}/2\rceil}\left(y-y_\alpha\right)\,,
\end{equation}
then
\begin{equation}
    \prod_{\alpha}\sin^2\Delta_\alpha =\frac{(-1)^{\lceil\mathcal{N}/2\rceil}A_{\mathcal{N}}}{P_{\mathcal{N}}(-1)}\,.
    \label{eq:MultiInterfaceSinProductGeneral}
\end{equation}
Thus it remains only to identify the leading coefficient of $P_{\mathcal{N}}$.

\paragraph{Parity-dependent zero sectors and additivity.}

For odd $\mathcal{N}=2\mathcal{M}-1$, induction in~\eqref{eq:MultiInterfacePolynomialRecursion} gives
\begin{equation}
    A_{2\mathcal{M}-1}=(-1)^{\mathcal{M}}\prod_{p=1}^{\mathcal{M}-1}C_{2p}^2\,.
    \label{eq:OddInterfaceLeadingCoefficient}
\end{equation}
Combining this with~\eqref{eq:MultiInterfacePminusOne} and~\eqref{eq:MultiInterfaceSinProductGeneral},
\begin{equation}
    \prod_{\alpha=1}^{\mathcal{M}}\sin\Delta_\alpha = \frac{\left|C_2C_4\cdots C_{2\mathcal{M}-2}\right|}{\sqrt{\prod_{a=1}^{2\mathcal{M}-1}\left(1+C_a^2\right)}}\,.
    \label{eq:OddInterfaceSinProduct}
\end{equation}
The oscillator partition function is the product over the shifted pairs in~\eqref{eq:MultiInterfaceShiftedTowers},
\begin{equation}
    Z_{\emptyset}^{(2\mathcal{M}-1)} = \prod_{\alpha=1}^{\mathcal{M}} \prod_{\ell=0}^{\infty}\frac{1}{2\sinh\left[\frac{\beta\hbar}{2L}\left(\ell\pi+\Delta_\alpha\right)\right]} \prod_{\ell=1}^{\infty}\frac{1}{2\sinh\left[\frac{\beta\hbar}{2L}\left(\ell\pi-\Delta_\alpha\right)\right]}\,.
    \label{eq:OddInterfaceOscillatorPartition}
\end{equation}
Using the same modular expansion as above for each shifted pair,
\begin{equation}
    \log Z_{\emptyset}^{(2\mathcal{M}-1)} = \frac{\mathcal{M}\pi/3}{\beta\hbar/L} -\sum_{\alpha=1}^{\mathcal{M}}\log\left(2\sin\Delta_\alpha\right) +\mathcal{O}(\beta)\,.
    \label{eq:OddInterfaceOscillatorExpansion}
\end{equation}
Combining~\eqref{eq:OddInterfaceOscillatorExpansion} with the product identity~\eqref{eq:OddInterfaceSinProduct}, the coupling-dependent oscillator contribution to the defect entropy is
\begin{equation}
    S_{\mathrm{osc}}^{(2\mathcal{M}-1)} = \frac{1}{2}\sum_{a=1}^{2\mathcal{M}-1}\log\left(1+C_a^2\right) -\sum_{p=1}^{\mathcal{M}-1}\log\left|C_{2p}\right|\,,
    \label{eq:OddInterfaceOscEntropy}
\end{equation}
where coupling-independent constants have been omitted.

The zero sector supplies the missing factor. The static zero-energy configurations are
\begin{equation}
    \phi_1=0\,, \quad \phi_{\mathcal{N}+1}=0\,, \quad \phi_j=q_j\,, \quad j=2,\ldots,\mathcal{N}\,,
    \label{eq:MultiInterfaceStaticSector}
\end{equation}
and have vanishing Hamiltonian. The first-order interface terms induce the symplectic form
\begin{equation}
    \Omega_0=\sum_{a=2}^{\mathcal{N}-1}C_a\,\mathrm{d}q_a\wedge\mathrm{d}q_{a+1}\,.
    \label{eq:MultiInterfaceStaticSymplectic}
\end{equation}
For $\mathcal{N}=2\mathcal{M}-1$ this form is nondegenerate on the $2\mathcal{M}-2$ static coordinates, with Pfaffian
\begin{equation}
    \operatorname{Pf}\Omega_0=C_2C_4\cdots C_{2\mathcal{M}-2}\,.
    \label{eq:OddInterfacePfaffian}
\end{equation}
Thus, up to a coupling-independent regularized volume factor $\mathcal{V}_0^{(2\mathcal{M}-1)}$,
\begin{equation}
    Z_0^{(2\mathcal{M}-1)} = \mathcal{V}_0^{(2\mathcal{M}-1)} \frac{\left|C_2C_4\cdots C_{2\mathcal{M}-2}\right|}{\left(2\pi\hbar\right)^{\mathcal{M}-1}}\,.
    \label{eq:OddInterfaceZeroPartition}
\end{equation}
This first-order zero sector has no $\beta^{-1/2}$ factor. From~\eqref{eq:OddInterfaceZeroPartition}, its coupling-dependent entropy contribution is
\begin{equation}
    S_0^{(2\mathcal{M}-1)}=\sum_{p=1}^{\mathcal{M}-1}\log\left|C_{2p}\right|\,.
    \label{eq:OddInterfaceZeroEntropy}
\end{equation}
Adding~\eqref{eq:OddInterfaceOscEntropy} and~\eqref{eq:OddInterfaceZeroEntropy} gives
\begin{equation}
    S_{\mathrm{defect}}^{(2\mathcal{M}-1)} = \frac{1}{2}\sum_{a=1}^{2\mathcal{M}-1}\log\left(1+C_a^2\right)\,.
    \label{eq:OddInterfaceDefectEntropy}
\end{equation}

For even $\mathcal{N}=2\mathcal{M}$, the static symplectic form~\eqref{eq:MultiInterfaceStaticSymplectic} has one null direction, which becomes the free-particle zero mode. Defining the velocity profile ratios
\begin{equation}
    \varrho_1=1\,, \quad \varrho_\ell=\prod_{p=1}^{\ell-1}\frac{C_{2p}}{C_{2p+1}}\,, \quad \ell=2,\ldots,\mathcal{M}\,,
    \label{eq:EvenInterfaceRProfile}
\end{equation}
the corresponding zero-mode velocities and spatial slopes may be chosen as
\begin{equation}
    r_{2\ell}=\varrho_\ell\,, \quad r_{2\ell-1}=0\,, \quad \ell=1,\ldots,\mathcal{M}\,,
    \label{eq:EvenInterfaceVelocityProfile}
\end{equation}
and
\begin{equation}
    \sigma_1=C_1\varrho_1\,, \quad \sigma_{2\ell+1}=C_{2\ell}\varrho_\ell\,, \quad \ell=1,\ldots,\mathcal{M}-1\,, \quad \sigma_{2\mathcal{M}+1}=C_{2\mathcal{M}}\varrho_{\mathcal{M}}\,.
    \label{eq:EvenInterfaceSlopeProfile}
\end{equation}
The dimensionless zero-mode mass is
\begin{equation}
    \mu_{2\mathcal{M}} = \sum_{\ell=1}^{\mathcal{M}}\varrho_\ell^2 +C_1^2\varrho_1^2 +\sum_{\ell=1}^{\mathcal{M}-1}C_{2\ell}^2\varrho_\ell^2 +C_{2\mathcal{M}}^2\varrho_{\mathcal{M}}^2\,,
    \label{eq:EvenInterfaceMassFactor}
\end{equation}
so that $M_0=L\mu_{2\mathcal{M}}$. For $\mathcal{M}=1$, this reduces to $\mu_2=1+C_1^2+C_2^2$, in agreement with~\eqref{eq:TwoInterfaceZeroHamiltonian}. The same recursion that fixes the velocity profile~\eqref{eq:EvenInterfaceVelocityProfile} also fixes the highest-power part of $P_{2\mathcal{M}}$, giving the leading coefficient
\begin{equation}
    A_{2\mathcal{M}}=(-1)^{\mathcal{M}}\mu_{2\mathcal{M}}\prod_{p=1}^{\mathcal{M}-1}C_{2p+1}^2\,,
    \label{eq:EvenInterfaceLeadingCoefficient}
\end{equation}
and therefore
\begin{equation}
    \prod_{\alpha=1}^{\mathcal{M}}\sin\Delta_\alpha = \frac{\sqrt{\mu_{2\mathcal{M}}}\left|C_3C_5\cdots C_{2\mathcal{M}-1}\right|}{\sqrt{\prod_{a=1}^{2\mathcal{M}}\left(1+C_a^2\right)}}\,.
    \label{eq:EvenInterfaceSinProduct}
\end{equation}

The oscillator partition function now contains both the $\mathcal{M}$ shifted pairs in~\eqref{eq:MultiInterfaceShiftedTowers} and the unshifted tower~\eqref{eq:MultiInterfaceUnshiftedTower}:
\begin{multline}
    Z_{\emptyset}^{(2\mathcal{M})}
    =
    \prod_{\ell=1}^{\infty}\frac{1}{2\sinh\left[\frac{\beta\hbar}{2L}\ell\pi\right]}
    \prod_{\alpha=1}^{\mathcal{M}}
    \prod_{\ell=0}^{\infty}\frac{1}{2\sinh\left[\frac{\beta\hbar}{2L}\left(\ell\pi+\Delta_\alpha\right)\right]} \\
    \times
    \prod_{\ell=1}^{\infty}\frac{1}{2\sinh\left[\frac{\beta\hbar}{2L}\left(\ell\pi-\Delta_\alpha\right)\right]}\,.
    \label{eq:EvenInterfaceOscillatorPartition}
\end{multline}
Its high-temperature expansion is
\begin{equation}
    \log Z_{\emptyset}^{(2\mathcal{M})} = \frac{\left(2\mathcal{M}+1\right)\pi/6}{\beta\hbar/L} -\frac{1}{2}\log\frac{2}{\beta\hbar/L} -\sum_{\alpha=1}^{\mathcal{M}}\log\left(2\sin\Delta_\alpha\right) +\mathcal{O}(\beta)\,.
    \label{eq:EvenInterfaceOscillatorExpansion}
\end{equation}
Using~\eqref{eq:EvenInterfaceSinProduct}, the coupling-dependent oscillator contribution is
\begin{equation}
    S_{\mathrm{osc}}^{(2\mathcal{M})} = \frac{1}{2}\sum_{a=1}^{2\mathcal{M}}\log\left(1+C_a^2\right) -\frac{1}{2}\log\mu_{2\mathcal{M}} -\sum_{p=1}^{\mathcal{M}-1}\log\left|C_{2p+1}\right|\,.
    \label{eq:EvenInterfaceOscEntropy}
\end{equation}

The zero-mode partition function contains the reduced Pfaffian of the non-null static directions and the Gaussian integral over the free-particle momentum. Up to a coupling-independent regularized volume $\mathcal{V}_0^{(2\mathcal{M})}$,
\begin{equation}
    Z_0^{(2\mathcal{M})} = \mathcal{V}_0^{(2\mathcal{M})} \frac{\left|C_3C_5\cdots C_{2\mathcal{M}-1}\right|}{\left(2\pi\hbar\right)^{\mathcal{M}-1}} \sqrt{\frac{L\mu_{2\mathcal{M}}}{2\pi\beta\hbar^2}}\,.
    \label{eq:EvenInterfaceZeroPartition}
\end{equation}
Consequently,
\begin{equation}
    S_0^{(2\mathcal{M})} = \sum_{p=1}^{\mathcal{M}-1}\log\left|C_{2p+1}\right| +\frac{1}{2}\log\mu_{2\mathcal{M}}\,,
    \label{eq:EvenInterfaceZeroEntropy}
\end{equation}
again up to coupling-independent constants. The logarithmic $\beta$-dependence in~\eqref{eq:EvenInterfaceOscillatorExpansion} is cancelled by the free-particle factor in~\eqref{eq:EvenInterfaceZeroPartition}, just as in the double-interface example. Combining~\eqref{eq:EvenInterfaceOscEntropy} with~\eqref{eq:EvenInterfaceZeroEntropy} gives
\begin{equation}
    S_{\mathrm{defect}}^{(2\mathcal{M})} = \frac{1}{2}\sum_{a=1}^{2\mathcal{M}}\log\left(1+C_a^2\right)\,.
    \label{eq:EvenInterfaceDefectEntropy}
\end{equation}

Equations~\eqref{eq:OddInterfaceDefectEntropy} and~\eqref{eq:EvenInterfaceDefectEntropy} prove the general additivity formula for equal-length chains with nonvanishing couplings ($C_a\neq 0$),
\begin{equation}
    S_{\mathrm{defect}}^{(\mathcal{N})} = \frac{1}{2}\sum_{a=1}^{\mathcal{N}}\log\left(1+C_a^2\right) = \sum_{a=1}^{\mathcal{N}}S_{\mathrm{defect}}(C_a)\,.
    \label{eq:MultiInterfaceAdditivity}
\end{equation}
Setting $\mathcal{V}_0^{(\mathcal{N})}=\mathcal{V}_0^{\mathcal{N}-1}$, the omitted coupling-independent constant in $\log(Z_0^{(\mathcal{N})}Z_{\emptyset}^{(\mathcal{N})})$ equals
\begin{equation*}
    \log\!\left[\frac{\mathcal{V}_0^{\mathcal{N}-1}}{2\,(4\pi\hbar)^{(\mathcal{N}-1)/2}}\right]
\end{equation*}
for both odd and even $\mathcal{N}$, matching identically the fully decoupled reference $C_1=\cdots=C_{\mathcal{N}}=0$ (two outer Dirichlet--Neumann segments and $\mathcal{N}-1$ interior Neumann--Neumann segments). Thus the nonzero-mode and zero-mode sectors are separately nonadditive: the oscillator finite part contains collective products of shifted phases while the zero sector contains the corresponding Pfaffian and, for even $\mathcal{N}$, the free-particle mass, yet their sum cancels all collective factors and establishes exact additivity.

\paragraph{Vanishing internal couplings and zero--soft recombination.}
When an internal coupling vanishes, the chain splits into decoupled subchains and the rank of $\Omega_0$ changes, so the high-temperature limit $\beta\to 0$ and the vanishing-coupling limit do not commute within the oscillator and static-Pfaffian sectors separately. The mechanism is already transparent for $\mathcal{N}=3$ as $C_2\to 0$ with $C_1,C_3\neq 0$. Setting $C_2=0$ cuts the four-segment chain into two independent Dirichlet--Neumann two-segment subchains and sends the static Pfaffian $\operatorname{Pf}\Omega_0=C_2$ in eq.~\eqref{eq:OddInterfacePfaffian} to zero. Directly from the recursion~\eqref{eq:MultiInterfacePolynomialRecursion},
\begin{equation}
    P_3(y) = C_2^2 y^2 - \bigl[(1+C_1^2)(1+C_3^2)+C_2^2(C_1^2+C_3^2)\bigr]y + C_1^2 C_2^2 C_3^2\,,
    \label{eq:ThreeInterfacePolynomial}
\end{equation}
so as $C_2\to 0$ the two roots separate as $y_2=\mathcal{O}(C_2^2)\to 0^+$ ($\Delta_2\to\pi/2$) and $y_1\sim(1+C_1^2)(1+C_3^2)/C_2^2\to\infty$, driving the lowest phase shift to zero, $\Delta_1\sim |C_2|/\sqrt{(1+C_1^2)(1+C_3^2)}\to 0^+$. At fixed $\beta>0$, the vanishing static Pfaffian factor in $Z_0^{(3)}=\mathcal{V}_0^2|C_2|/(2\pi\hbar)$ recombines with the soft $n=0$ oscillator mode $k_{0,1}^{(+)}=\Delta_1/L$ to give
\begin{equation}
    \lim_{C_2\to 0} Z_0^{(3)}\,\frac{1}{2\sinh\!\left(\frac{\beta\hbar\Delta_1}{2L}\right)} = \left(\mathcal{V}_0\sqrt{\frac{L(1+C_1^2)}{2\pi\beta\hbar^2}}\right)\left(\mathcal{V}_0\sqrt{\frac{L(1+C_3^2)}{2\pi\beta\hbar^2}}\right)\,,
    \label{eq:ThreeInterfaceZeroSoftRecombination}
\end{equation}
which reproduces the two decoupled free-particle zero modes of canonical inertias $L(1+C_1^2)$ and $L(1+C_3^2)$ on the two Dirichlet--Neumann subchains, while the remaining positive-frequency towers reduce to two coupling-independent $\sin(kL)\cos(kL)=0$ spectra. Direct evaluation at $C_2=0$ therefore still yields $S_{\mathrm{defect}}(C_1,0,C_3)=\frac{1}{2}\log(1+C_1^2)+\frac{1}{2}\log(1+C_3^2)$; extending this zero--soft recombination proof inductively to arbitrary vanishing subsets (including adjacent cuts) in a general $\mathcal{N}$-interface chain is left for future work.

\section{Non-Hermitian \texorpdfstring{$\mathcal{PT}$}{PT}-symmetric double-interface model}\label{sec:OpenChannelSpectrumLattice}

We now turn to complex derivative couplings in the spirit of $\mathcal{PT}$-symmetric non-Hermitian field theory~\cite{Bender:1998ke,Bender:2007nj,Ashida:2020dkc}. As proved in appendix~\ref{sec:SingleInterface}, a single interface with nonreal couplings $(g,g^*)$ ($\operatorname{Im} g\neq 0$) cannot generate genuinely non-Hermitian dynamics: real fields are overconstrained to zero, while complex fields reduce by a unitary redefinition to two Hermitian copies with real coupling $|g|$. A double-interface geometry with parity-symmetric outer lengths $L_L=L_R=L$ and conjugate couplings $(C,C^*)$ is therefore the minimal non-Hermitian $\mathcal{PT}$-symmetric realization. Under this specialization, the real infrared coefficient $A_C=d+C_1^2L_L+C_2^2L_R$ of section~\ref{sec:TwoDerivativeInterfaces} continues directly to $A_{\mathrm{PT}}=d+L(C^2+C^{*2})$.

\subsection{General \texorpdfstring{$\mathcal{PT}$}{PT} geometry and spectral classes}

Specializing the centered three-segment model~\eqref{eq:TwoInterfaceIntervals}--\eqref{eq:TwoInterfaceSymplecticMain} to parity-symmetric outer lengths $L_L=L_R=L$, an independent middle separation $d$, and complex conjugate couplings $(C_1,C_2)=(C,C^*)$ with $C:=C_R+\mathrm{i}C_I\in\mathbb{C}$ ($C_R,C_I\in\mathbb{R}$) defines the $\mathcal{PT}$-symmetric double-interface theory on $I_1=[-\frac{d}{2}-L,-\frac{d}{2}]$, $I_2=[-\frac{d}{2},\frac{d}{2}]$, and $I_3=[\frac{d}{2},\frac{d}{2}+L]$. While nonreal $C$ renders the action~\eqref{eq:TwoInterfaceActions} non-Hermitian, the four interface residuals derived from eqs.~\eqref{eq:TwoInterfaceMatchingLeft}--\eqref{eq:TwoInterfaceMatchingRight},
\begin{equation}
    \begin{aligned}
        \mathcal{B}_{1,L} & :=-\partial_x \phi_1\!\left(t,-\frac{d}{2}-0\right)+C\partial_t \phi_2\!\left(t,-\frac{d}{2}+0\right) = 0\,, \\
        \mathcal{B}_{2,L} & :=\partial_x \phi_2\!\left(t,-\frac{d}{2}+0\right)-C\partial_t \phi_1\!\left(t,-\frac{d}{2}-0\right) = 0\,, \\
        \mathcal{B}_{2,R} & :=-\partial_x \phi_2\!\left(t,\frac{d}{2}-0\right)+C^*\partial_t \phi_3\!\left(t,\frac{d}{2}+0\right) = 0\,, \\
        \mathcal{B}_{3,R} & :=\partial_x \phi_3\!\left(t,\frac{d}{2}+0\right)-C^*\partial_t \phi_2\!\left(t,\frac{d}{2}-0\right) = 0\,,
    \end{aligned}
    \label{eq:ContinuumInterfaceConditions}
\end{equation}
are paired symmetrically under combined parity and anti-linear time reversal,
\begin{equation}
    \mathcal{P}\phi_1(t,x) = \phi_3(t,-x)\,, \quad \mathcal{P}\phi_2(t,x) = \phi_2(t,-x)\,, \quad \mathcal{P}\phi_3(t,x) = \phi_1(t,-x)\,,
\end{equation}
\begin{equation}
    \mathcal{T}\mathrm{i}\mathcal{T}^{-1} = -\mathrm{i}\,, \quad \mathcal{T}\phi_\sigma(t,x) = \phi_\sigma(-t,x)\,.
\end{equation}
Indeed, $\mathcal{PT}$ preserves the bulk wave equations and outer Dirichlet conditions while exchanging the interface residuals,
\begin{equation}
    \mathcal{PT}\mathcal{B}_{1,L} = \mathcal{B}_{3,R}\,, \quad \mathcal{PT}\mathcal{B}_{2,L} = \mathcal{B}_{2,R}\,, \quad \mathcal{PT}\mathcal{B}_{2,R} = \mathcal{B}_{2,L}\,, \quad \mathcal{PT}\mathcal{B}_{3,R} = \mathcal{B}_{1,L}\,.
\end{equation}
Integrating the transformed interface terms in eq.~\eqref{eq:TwoInterfaceActions} by parts in time restores the original action, confirming that the variational problem is $\mathcal{PT}$ symmetric for every aspect ratio $d/L>0$ and that the symplectic form~\eqref{eq:TwoInterfaceSymplecticMain} satisfies $\mathcal{PT}^*\Omega=-\Omega$.

To track algebraic multiplicities at $k=0$ and at finite-frequency exceptional points simultaneously, we retain all powers of $k$ and $\omega$ in the harmonic matching equations. Choosing the branch $\omega=k$ and writing the Dirichlet-compatible ansatz~\eqref{eq:TwoInterfaceModeAnsatz} as
\begin{align}
    \phi_1 & = \mathcal{A}\,\mathrm{e}^{-\mathrm{i}\omega t}\sin\!\left[k\!\left(x+\frac{d}{2}+L\right)\right]\,, \notag\\
    \phi_2 & = \mathrm{e}^{-\mathrm{i}\omega t}\left\{\mathcal{B}\sin\!\left[k\!\left(x+\frac{d}{2}\right)\right]+\mathcal{C}\cos\!\left[k\!\left(x+\frac{d}{2}\right)\right]\right\}\,, \notag\\
    \phi_3 & = \mathcal{D}\,\mathrm{e}^{-\mathrm{i}\omega t}\sin\!\left[k\!\left(\frac{d}{2}+L-x\right)\right]\,,
\end{align}
eq.~\eqref{eq:ContinuumInterfaceConditions} yields the unscaled amplitude system $\mathsf{M}_{\mathrm{raw}}(k,\omega)(\mathcal{A},\mathcal{B},\mathcal{C},\mathcal{D})^T=0$, where
\begin{equation}
    \mathsf{M}_{\mathrm{raw}}(k,\omega) =
    \begin{pmatrix}
        - k \cos(kL) & 0 & - \mathrm{i} \omega C & 0 \\
        \mathrm{i} \omega C \sin(kL) & k & 0 & 0 \\
        0 & - k \cos(kd) & k \sin(kd) & - \mathrm{i} \omega C^* \sin(kL) \\
        0 & \mathrm{i} \omega C^* \sin(kd) & \mathrm{i} \omega C^* \cos(kd) & - k \cos(kL)
    \end{pmatrix}\,.
    \label{eq:ContinuumRawAmplitudeMatrix}
\end{equation}
Introducing the dimensionless parameters
\begin{equation}
    z:=kL\,, \quad \rho:=\frac{d}{L}\,, \quad \sigma_C:=C^2+C^{*2} = 2\bigl(C_R^2-C_I^2\bigr)\,, \quad \gamma_C:=|C|^4\,,
    \label{eq:GeneralDimensionlessParameters}
\end{equation}
the on-shell determinant factorizes as
\begin{equation}
    \det\mathsf{M}_{\mathrm{raw}}(k,k) = k^4 F_\rho(z)\,,
    \label{eq:ContinuumCharacteristicEquation}
\end{equation}
where the exact secular function is
\begin{equation}
    F_\rho(z) = \sigma_C\cos(\rho z)\sin z\cos z +\sin(\rho z)\left(\cos^2z-\gamma_C\sin^2z\right)\,.
    \label{eq:GeneralContinuumSecularFunction}
\end{equation}
Thus the unequal-length problem remains governed by a single entire secular function even though its roots need not organize into equally spaced towers.

\paragraph{General spectral structure.}
Equation~\eqref{eq:GeneralContinuumSecularFunction} obeys the exact symmetries
\begin{equation}
    F_\rho(-z) = -F_\rho(z)\,, \qquad F_\rho(z^*) = F_\rho(z)^*\,,
    \label{eq:GeneralSecularSymmetries}
\end{equation}
so generic nonreal momenta occur in $\mathcal{PT}$ quartets $\{z,-z,z^*,-z^*\}$. Rewriting eq.~\eqref{eq:GeneralContinuumSecularFunction} in harmonic form,
\begin{equation}
    4F_\rho(z) = (1+\sigma_C+\gamma_C)\sin[(\rho+2)z] +(1+\gamma_C-\sigma_C)\sin[(\rho-2)z] +2(1-\gamma_C)\sin(\rho z)\,,
    \label{eq:GeneralSecularHarmonicForm}
\end{equation}
makes the distinction between commensurate and incommensurate geometries transparent.

Because the three sine basis functions in eq.~\eqref{eq:ContinuumRawAmplitudeMatrix} vanish linearly at $k=0$, dividing out those three basis zeros yields the analytic characteristic determinant
\begin{equation}
    \mathcal{D}_\rho(k):=\frac{\det\mathsf{M}_{\mathrm{raw}}(k,k)}{k^3} = kF_\rho(kL)\,.
    \label{eq:ContinuumAnalyticCharacteristicEquation}
\end{equation}
Specializing eq.~\eqref{eq:TwoInterfaceFullZeroChain} gives the exact zero-frequency chain
\begin{equation}
    \phi_1 = Cv\left(x+\frac{d}{2}+L\right)\,, \quad \phi_2 = q_0+vt\,, \quad \phi_3 = C^*v\left(x-\frac{d}{2}-L\right)\,,
    \label{eq:GeneralContinuumZeroMode}
\end{equation}
with canonical inertia
\begin{equation}
    A_{\mathrm{PT}}:=d+L(C^2+C^{*2}) = d+L\sigma_C\,,
    \label{eq:GeneralZeroModeCoefficient}
\end{equation}
and reduced phase-space structure
\begin{equation}
    \Omega_0 = A_{\mathrm{PT}}\,\delta v\wedge\delta q_0\,, \quad p_0 = A_{\mathrm{PT}}v\,, \quad H_0 = \frac{1}{2}A_{\mathrm{PT}}v^2 = \frac{p_0^2}{2A_{\mathrm{PT}}}\quad (A_{\mathrm{PT}}\neq 0)\,.
    \label{eq:GeneralZeroModePhaseSpace}
\end{equation}
Expanding $F_\rho(kL)$ around $k=0$,
\begin{equation}
    F_\rho(kL) = kA_{\mathrm{PT}} -k^3\left[\sigma_C\left(\frac{2L^3}{3}+\frac{Ld^2}{2}\right) +d(1+\gamma_C)L^2+\frac{d^3}{6}\right]+\mathcal{O}(k^5)\,,
    \label{eq:GeneralSecularSmallMomentum}
\end{equation}
confirms that $A_{\mathrm{PT}}=0$ is the exact zero-frequency degeneracy surface, on which
\begin{equation}
    F_\rho(kL) = \frac{d}{3}\left[d^2-L^2(1+3\gamma_C)\right]k^3+\mathcal{O}(k^5)\,.
    \label{eq:GeneralCriticalSmallMomentum}
\end{equation}
Whenever the cubic coefficient is nonzero, $\mathcal{D}_\rho(k)$ acquires a quadruple zero at $k=0$; higher-order enhancement requires both $A_{\mathrm{PT}}=0$ and $d^2=L^2(1+3\gamma_C)$.

For any rational aspect ratio $\rho=p/r\in\mathbb{Q}_{>0}$ with coprime positive integers $p$ and $r$, setting $z=ru$ and $w=\mathrm{e}^{\mathrm{i}u}$ turns eq.~\eqref{eq:GeneralSecularHarmonicForm} into a finite polynomial equation,
\begin{equation}
    8\mathrm{i}w^{p+2r}F_{p/r}(ru) = \mathcal{P}_{p,r}(w^2)\,,
    \label{eq:RationalSecularPolynomialIdentity}
\end{equation}
where
\begin{equation}
    \mathcal{P}_{p,r}(y) = (1+\sigma_C+\gamma_C)(y^{p+2r}-1) +(1+\gamma_C-\sigma_C)(y^p-y^{2r}) +2(1-\gamma_C)(y^{p+r}-y^r)\,.
    \label{eq:RationalSecularPolynomial}
\end{equation}
Every rational geometry therefore reduces to an algebraic problem of degree at most $p+2r$ in $y=\mathrm{e}^{2\mathrm{i}u}$, with each nonzero root $y_j$ generating a periodic momentum tower
\begin{equation}
    k_{n,j} = \frac{r}{L}\left(\frac{\operatorname{Log}y_j}{2\mathrm{i}}+n\pi\right)\,, \quad n\in\mathbb{Z}\,,
    \label{eq:RationalMomentumFamilies}
\end{equation}
and real towers corresponding to roots on the unit circle. Integer ratios ($r=1$) generically produce $p+2$ phase families. For instance, at $d=2L$ ($\rho=2$) the secular function factorizes explicitly as
\begin{equation}
    F_2(z) = \sin z\cos z\left[(\sigma_C+2)\cos^2z-(\sigma_C+2\gamma_C)\sin^2z\right]\,,
    \label{eq:DoubleMiddleLengthSecularFunction}
\end{equation}
giving both integer and half-integer unshifted towers together with a shifted pair controlled by
\begin{equation}
    \tan^2\Delta_2 = \frac{\sigma_C+2}{\sigma_C+2\gamma_C}\,,
    \label{eq:DoubleMiddleLengthPhaseShift}
\end{equation}
whose phase structure already differs from the equal-length case $\rho=1$. By contrast, a non-integer rational geometry such as $d/L=3/2$ ($\rho=3/2$) produces a degree-seven polynomial $\mathcal{P}_{3,2}(y)$ whose roots organize into finitely many towers repeating with spacing $2\pi/L$, with phase shifts determined algebraically rather than by a single tangent angle. When $\rho$ is irrational, the harmonics $\rho$ and $2$ in eq.~\eqref{eq:GeneralSecularHarmonicForm} are incommensurate: $F_\rho(z)$ is quasiperiodic, cannot be reduced to a finite polynomial, and does not decompose into finitely many translated towers. Rational approximants $p_j/r_j\to\rho$ converge uniformly on compact subsets ($F_{p_j/r_j}\to F_\rho$), ensuring local convergence of simple roots while multiple roots require a dedicated exceptional-point analysis.

For arbitrary $\rho$, multiple finite-frequency secular roots obey
\begin{equation}
    F_\rho(z) = 0\,, \qquad \partial_zF_\rho(z) = 0\,,
    \label{eq:GeneralExceptionalPointConditions}
\end{equation}
and correspond to genuine non-diagonalizable exceptional points~\cite{Heiss:2012dx} whenever the nullity of $\mathsf{M}_{\mathrm{raw}}(k,k)$ falls below the algebraic multiplicity (distinguishing them from ordinary diagonalizable degeneracies such as the $C=0$ half-integer overlap at $d=L$). Outside $\rho=1$, $A_{\mathrm{PT}}>0$ guarantees positive zero-mode kinetic energy but does not alone guarantee that all finite-frequency roots remain real; the unbroken region is the connected component of coupling space bounded by the first encounter with eq.~\eqref{eq:GeneralExceptionalPointConditions} or $A_{\mathrm{PT}}=0$. Finally, at the singular couplings $C=\pm\mathrm{i}$ ($\sigma_C=-2$, $\gamma_C=1$), eq.~\eqref{eq:GeneralSecularHarmonicForm} collapses to
\begin{equation}
    F_\rho(z) = \sin[(\rho-2)z]\,,
    \label{eq:GeneralSingularCouplingSecularFunction}
\end{equation}
leaving a single arithmetic family for $\rho\neq 2$ and vanishing identically at $d=2L$, where the matching problem becomes rank-deficient at every $k$.

\subsection{Equal-length phase diagram and exceptional chains}

\begin{figure}[t]
    \centering
    \begin{tikzpicture}[>=Stealth, scale=1.75, font=\small]
        \begin{scope}
            \clip (-2.05,-1.85) rectangle (2.05,1.85);
            \fill[red!6] (-2.05,-1.85) rectangle (2.05,1.85);
            \fill[blue!8]
                plot[domain=-2.1:2.1, samples=80] (\x, {sqrt(0.5 + \x*\x)})
                -- plot[domain=2.1:-2.1, samples=80] (\x, {-sqrt(0.5 + \x*\x)})
                -- cycle;
            \draw[thick, dashed, orange!80!black, domain=-1.9:1.9, samples=80]
                plot (\x, {sqrt(0.625 + \x*\x)});
            \draw[thick, dashed, orange!80!black, domain=-1.9:1.9, samples=80]
                plot (\x, {-sqrt(0.625 + \x*\x)});
            \draw[very thick, blue!70!black, domain=-1.9:1.9, samples=80]
                plot (\x, {sqrt(0.5 + \x*\x)});
            \draw[very thick, blue!70!black, domain=-1.9:1.9, samples=80]
                plot (\x, {-sqrt(0.5 + \x*\x)});
        \end{scope}

        \draw[->, thick, teal!65!black] (-2.2,0) -- (2.28,0) node[right, black] {$C_R$};
        \draw[->, thin, black!70] (0,-1.95) -- (0,2.05) node[above, black] {$C_I$};

        \fill[blue!70!black] (0,0.7071) circle (1.3pt);
        \fill[blue!70!black] (0,-0.7071) circle (1.3pt);
        \node[left=3pt, blue!70!black, font=\footnotesize] at (0,0.66) {$\frac{1}{\sqrt{2}}$};
        \node[left=3pt, blue!70!black, font=\footnotesize] at (0,-0.66) {$-\frac{1}{\sqrt{2}}$};

        \fill[red!75!black] (0,1.0) circle (2.0pt);
        \fill[red!75!black] (0,-1.0) circle (2.0pt);
        \node[right=3pt, red!75!black] at (0,1.09) {$C=+\mathrm{i}$};
        \node[right=3pt, red!75!black] at (0,-1.09) {$C=-\mathrm{i}$};

        \node[blue!65!black, align=center] at (1.28,0.42) {Unbroken\\($\Xi>0$, real)};
        \node[teal!65!black, font=\footnotesize] at (-1.28,-0.16) {Hermitian ($C_I=0$)};
        \node[red!65!black, align=center] at (0,1.52) {Broken ($\Xi<0$)};
        \node[red!65!black, align=center] at (0,-1.52) {Broken ($\Xi<0$)};

        \node[blue!70!black, font=\footnotesize] at (1.55,1.42) {$\Xi=0$};
        \node[orange!80!black, font=\footnotesize] (xiN) at (-1.15,1.60) {$\Xi_N=0$};
        \draw[->, thin, orange!80!black] (xiN.south) -- (-1.15,1.41);
    \end{tikzpicture}
    \caption{Phase diagram of the equal-length ($d=L$) $\mathcal{PT}$-symmetric double-interface model in the complex coupling plane $C=C_R+\mathrm{i}C_I$. The solid blue hyperbola $\Xi=1+2(C_R^2-C_I^2)=0$ (vertices at $C_I=\pm 1/\sqrt{2}$) separates the shaded unbroken real-spectrum phase ($\Xi>0$, containing the Hermitian axis $C_I=0$) from the broken complex-conjugate regions ($\Xi<0$), which contain the isolated singular points $C=\pm\mathrm{i}$. The dashed curves illustrate the finite-$N$ spatial-lattice zero-mode critical surface $\Xi_N=\Xi+1/N=0$ (drawn schematically at small $N$ to resolve the $\mathcal{O}(N^{-1})$ shift into $\Xi<0$); note that $\Xi_N>0$ ensures positive zero-mode inertia, whereas reality of nonzero triplets is governed by $\mathcal{D}_n>0$ in eq.~\eqref{eq:LatticeNearCriticalCubic}.}
    \label{fig:PTPhaseDiagram}
\end{figure}
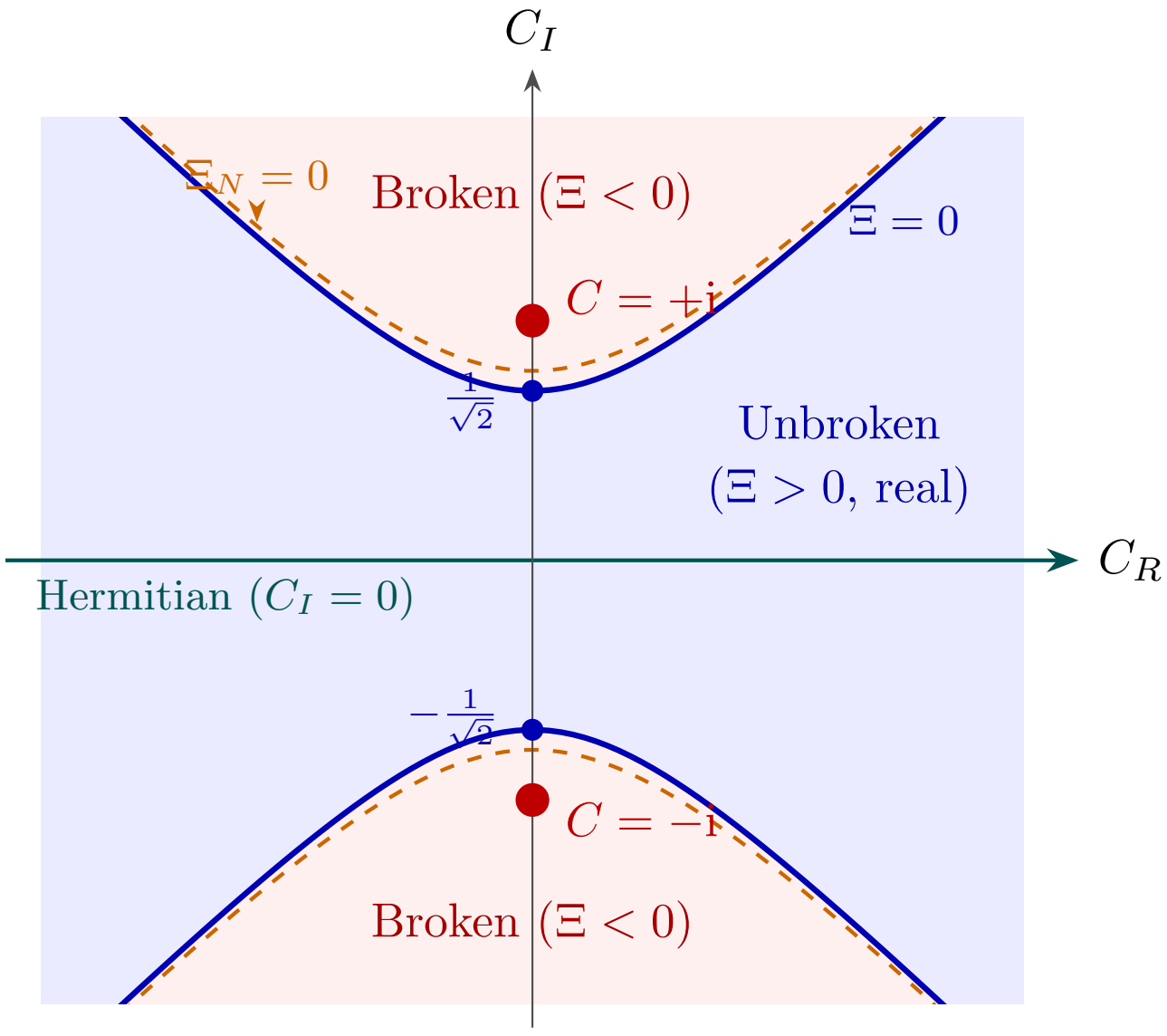

On the equal-length solvable locus $d=L$ ($\rho=1$), defining the discriminant
\begin{equation}
    \Xi:=1+C^2+C^{*2} = 1+\sigma_C = 1+2\bigl(C_R^2-C_I^2\bigr)
\end{equation}
factorizes eq.~\eqref{eq:GeneralContinuumSecularFunction} into
\begin{equation}
    F_1(z) = \sin z\left[\Xi\cos^2z-|C|^4\sin^2z\right]\,.
    \label{eq:EqualLengthSecularFactorization}
\end{equation}
For $k\neq 0$, this always yields the coupling-independent unshifted tower $k_n^{(0)}=n\pi/L$ ($n=1,2,\ldots$). The remaining two towers depend on the sign of $\Xi$: for $\Xi>0$, setting $0<\Delta\leq\pi/2$ via $\tan^2\Delta=\Xi/|C|^4$ gives real shifted towers
\begin{equation}
    k_n^{(+)} = \frac{n\pi+\Delta}{L}\quad (n = 0,1,\ldots)\,, \qquad k_n^{(-)} = \frac{n\pi-\Delta}{L}\quad (n = 1,2,\ldots)\,,
    \label{eq:ContinuumRealSpectrum}
\end{equation}
whereas for $\Xi<0$ ($C\neq\pm\mathrm{i}$), setting $\eta=\operatorname{arctanh}(\sqrt{-\Xi}/|C|^2)>0$ yields an isolated imaginary mode together with complex-conjugate towers,
\begin{equation}
    k_I = \frac{\mathrm{i}\eta}{L}\,, \qquad k_n^{(+)} = \frac{n\pi+\mathrm{i}\eta}{L}\,, \qquad k_n^{(-)} = \frac{n\pi-\mathrm{i}\eta}{L}\quad (n = 1,2,\ldots)\,.
    \label{eq:ContinuumComplexSpectrum}
\end{equation}
Consequently, on the locus $d=L$ the pair $(\Xi,|1+C^2|^2)$ furnishes a complete four-regime phase diagram in the $(C_R,C_I)$ plane, illustrated in figure~\ref{fig:PTPhaseDiagram}.

\paragraph{Unbroken real spectrum ($\Xi>0$).}
In the unbroken phase $\Xi>0$, both the canonical zero mode $H_0=p_0^2/(2L\Xi)$ and the three real oscillator towers~\eqref{eq:ContinuumRealSpectrum} have the exact form analyzed in section~\ref{subsec:EqualLengthDoubleBenchmark} upon substituting $1+C_1^2+C_2^2\to\Xi$ and $\tan\Delta=\sqrt{\Xi}/|C|^2$ into eqs.~\eqref{eq:TwoInterfaceZeroPartition}--\eqref{eq:TwoInterfaceOscillatorExpansion}. Using the identity $\sin\Delta=\sqrt{\Xi/|1+C^2|^2}$ to cancel the collective zero-mode factor $\frac{1}{2}\log\Xi$, the high-temperature expansion of $\log Z=\log Z_0+\log Z_\emptyset$ follows directly:
\begin{equation}
    \log Z = \frac{\pi/2}{\beta\hbar/L} + \log \frac{\mathcal{V}_0}{\sqrt{4\pi\hbar}} + \frac{1}{2} \log \frac{1+C^2}{2} + \frac{1}{2} \log \frac{1+C^{*2}}{2} + \mathcal{O}(\beta)\,.
    \label{eq:ContinuumHighTemperaturePartitionFunction}
\end{equation}
Taking conjugate logarithm branches, the unsubtracted high-temperature constant is
\begin{equation}
    s_\infty(C,C^*) = \frac{1}{2} \log \frac{1+C^2}{2} + \frac{1}{2} \log \frac{1+C^{*2}}{2}\,,
    \label{eq:ContinuumUnsubtractedConstant}
\end{equation}
with $s_\infty(0,0)=-\log 2$. Subtracting the decoupled reference value $s_\infty(0,0)$ yields the relative defect entropy
\begin{equation}
    S_{\mathrm{defect}}(C,C^*) = s_\infty(C,C^*) - s_\infty(0,0) = \frac{1}{2}\log(1+C^2) + \frac{1}{2}\log(1+C^{*2}) = \log\left|1+C^2\right|\,,
    \label{eq:ContinuumDefectEntropy}
\end{equation}
which vanishes at $C=0$ and continues eq.~\eqref{eq:TwoInterfaceDefectEntropy} directly to conjugate couplings.

\paragraph{Broken complex-conjugate spectrum ($\Xi<0$).}
For $\Xi<0$ ($C\neq\pm\mathrm{i}$), the complex-conjugate towers~\eqref{eq:ContinuumComplexSpectrum} combine into the real product
\begin{equation}
    Z_{\mathrm{sh}} = \prod_{n=1}^\infty \frac{1}{2\sinh\!\left[\frac{\beta\hbar}{2L}(n\pi+\mathrm{i}\eta)\right]} \frac{1}{2\sinh\!\left[\frac{\beta\hbar}{2L}(n\pi-\mathrm{i}\eta)\right]} = \prod_{n=1}^\infty \frac{1}{4\left(\sinh^2\frac{n\pi\beta\hbar}{2L}+\sin^2\frac{\eta\beta\hbar}{2L}\right)}\,,
\end{equation}
while the isolated imaginary mode $\omega_I=\mathrm{i}\eta/L$ (whose real-time solutions grow or decay as $\mathrm{e}^{\mp\eta t/L}$) and the inverted zero-mode Gaussian $H_0=p_0^2/(2L\Xi)$ both diverge as real sums or integrals. Analytically continuing both factors from $\Xi>0$ gives
\begin{equation}
    Z_I = \frac{1}{2\sinh\!\left(\frac{\mathrm{i}\beta\hbar\eta}{2L}\right)} = \frac{1}{2\mathrm{i}\sin\!\left(\frac{\beta\hbar\eta}{2L}\right)}\,, \qquad
    Z_0 = \mathcal{V}_0 \sqrt{\frac{L\Xi}{2\pi\beta\hbar^2}} = \mathrm{i}\mathcal{V}_0 \sqrt{\frac{-L\Xi}{2\pi\beta\hbar^2}}\,.
\end{equation}
With consistent square-root branches, the factors of $\mathrm{i}$ cancel and produce a real meromorphic continuation,
\begin{equation}
    Z = \mathcal{V}_0 \sqrt{\frac{-L\Xi}{2\pi\beta\hbar^2}} \frac{1}{2\sin\!\left(\frac{\eta\beta\hbar}{2L}\right)} \prod_{n=1}^\infty \frac{1}{2\sinh\!\left(\frac{n\pi\beta\hbar}{2L}\right)} \prod_{n=1}^\infty \frac{1}{4\left(\sinh^2\frac{n\pi\beta\hbar}{2L}+\sin^2\frac{\eta\beta\hbar}{2L}\right)} \in\mathbb{R}\,,
    \label{eq:ContinuumBrokenPartitionFunction}
\end{equation}
which changes sign across simple poles at $\eta=2m\pi L/(\beta\hbar)$ ($m\in\mathbb{N}$) and represents an analytically continued spectral amplitude rather than a positive thermal trace.

\paragraph{Critical exceptional surface ($\Xi=0$) and singular points ($C=\pm\mathrm{i}$).}
Approaching a fixed critical coupling on $\Xi=0$ from the unbroken side gives $\Delta\sim\sqrt{\Xi}/|C|^2$. The vanishing zero-mode factor $Z_0\propto\sqrt{\Xi}$ compensates the diverging soft-oscillator factor $\bigl[2\sinh(\beta\hbar\Delta/(2L))\bigr]^{-1}\sim L/(\beta\hbar\Delta)$, while the three nonzero towers coalesce into the regulated limiting amplitude
\begin{equation}
    Z_{\mathrm{EP}}^{\mathrm{reg}}:=\lim_{\Xi\to 0^+}Z = |C|^2 \frac{\mathcal{V}_0}{\sqrt{2\pi\hbar}} \left(\frac{L}{\beta\hbar}\right)^{3/2} \prod_{n=1}^{\infty}\left[2\sinh\!\left(\frac{n\pi\beta\hbar}{2L}\right)\right]^{-3}\,.
    \label{eq:ContinuumCriticalPartitionFunction}
\end{equation}
This limit captures the coalescing spectral determinant rather than three independent coincident oscillators, because the underlying dynamics becomes non-diagonalizable with higher-order Jordan blocks characteristic of exceptional points~\cite{Heiss:2012dx,Ashida:2020dkc}.

At the singular points $C=\pm\mathrm{i}$, the identity
\begin{equation}
    1-\left(\frac{\sqrt{-\Xi}}{|C|^2}\right)^2 = \frac{|1+C^2|^2}{|C|^4}
\end{equation}
shows that approaching $C\to\pm\mathrm{i}$ through $\Xi<0$ sends $\eta\to\infty$. The shifted towers escape to complex infinity while eq.~\eqref{eq:ContinuumBrokenPartitionFunction} crosses infinitely many poles of $\csc(\eta\beta\hbar/(2L))$, so the limiting value depends on the approach path and contour prescription. Direct evaluation at $C=\pm\mathrm{i}$ instead retains only the unshifted tower and a negative-inertia zero mode.

\paragraph{Zero-frequency sector and exceptional chains.}
On the equal-length locus, $A_{\mathrm{PT}}=L\Xi$ and the general chain~\eqref{eq:GeneralContinuumZeroMode} becomes
\begin{equation}
    \phi_1 = C v \left(x+\frac{3}{2}L\right)\,, \quad \phi_2 = q_0 + v t\,, \quad \phi_3 = C^* v \left(x-\frac{3}{2}L\right)\,.
    \label{eq:ContinuumZeroMode}
\end{equation}
For $\Xi\neq 0$, the analytic determinant obeys $\mathcal{D}_1(k)=L\Xi k^2+\mathcal{O}(k^4)$, and the restricted phase space has
\begin{equation}
    \Omega_0 = L\Xi\,\delta v\wedge\delta q_0\,, \qquad p_0 = L\Xi v\,, \qquad H_0 = \frac{1}{2}L\Xi v^2 = \frac{p_0^2}{2L\Xi}\,,
    \label{eq:ContinuumZeroModePhaseSpace}
\end{equation}
so the zero root has algebraic multiplicity two and geometric multiplicity one, with the sign of $\Xi$ fixing the kinetic sign.

At $\Xi=0$, the zero-frequency degeneracy and every nonzero shifted root coalesce simultaneously because of eq.~\eqref{eq:EqualLengthSecularFactorization}, giving
\begin{equation}
    \mathcal{D}_1(k) = -|C|^4k\sin^3(kL) = -|C|^4L^3k^4+\mathcal{O}(k^6)\,.
    \label{eq:ContinuumCriticalAnalyticDeterminant}
\end{equation}
Every nonzero root $k_n=n\pi/L$ is triple (generating length-three Jordan chains), while $k=0$ has algebraic multiplicity four and geometric multiplicity one. Setting $u:=x+\frac{3}{2}L$, $y:=x+\frac{1}{2}L$, and $r:=x-\frac{3}{2}L$, the length-two chain $\Phi^{[0]}=(0,1,0)$, $\Phi^{[1]}=(Cu,t,C^*r)$ extends to
\begin{align}
    \Phi^{[2]} &= \left(Ctu\,,\;\frac{t^2+y^2}{2}+C^2Ly\,,\;C^*tr\right)\,, \notag\\
    \Phi^{[3]} &= \left(C\left[\frac{t^2u}{2}+\frac{u^3}{6}-\frac{L^2u}{2}\right]\,,\;\frac{t^3}{6}+t\left[\frac{y^2}{2}+C^2Ly\right]\,,\;C^*\left[\frac{t^2r}{2}+\frac{r^3}{6}+C^2L^2r\right]\right)\,,
    \label{eq:ContinuumCriticalFourthZeroMode}
\end{align}
obeying
\begin{equation}
    \partial_t \Phi^{[j]} = \Phi^{[j-1]}\,, \qquad j = 1,2,3\,.
    \label{eq:ContinuumCriticalZeroModeChain}
\end{equation}
By eq.~\eqref{eq:ContinuumCriticalAnalyticDeterminant}, no fifth generalized zero mode exists. Although $\Omega_0$ and $H_0$ vanish on the $(q_0,v)$ subplane, the full four-dimensional critical chain is symplectically nondegenerate with pairings $\Omega(\Phi^{[0]},\Phi^{[3]})=-L^3|C|^4$ and $\Omega(\Phi^{[1]},\Phi^{[2]})=L^3|C|^4$. At $C=\pm\mathrm{i}$ ($\Xi=-1$), $\mathcal{D}_1(k)=-k\sin(kL)=-Lk^2+\mathcal{O}(k^4)$ confirms that the zero sector remains the length-two chain~\eqref{eq:ContinuumZeroMode} with negative inertia $\Omega_0=-L\,\delta v\wedge\delta q_0$ and unbounded energy $H_0=-\frac{1}{2}Lv^2$.

\subsection{\texorpdfstring{$\mathcal{PT}$}{PT}-symmetric spatial lattice}\label{sec:SpatialLattice}

To resolve diagonalizability, finite-cutoff spectral flow, exceptional-point coalescence, and the escaping modes at $C=\pm\mathrm{i}$ within a finite-dimensional canonical system, we now construct an exact $\mathcal{PT}$-symmetric spatial lattice.

\paragraph{Commensurate and incommensurate geometries at finite cutoff.}
For general aspect ratios $\rho=d/L$, a uniform lattice of spacing $a$ puts $L=Na$ and $d_{N,M}=Ma$, where $N$ denotes the number of lattice links per outer segment of length $L$ (whereas Part~I~\cite{Deng:2026part1} denoted by $N_x$ the number of links per half-interval of length $L/2$). An exact rational ratio $d/L=p/r$ is realized by
\begin{equation}
    N = rK\,, \qquad M = pK\,, \qquad a = \frac{L}{rK} = \frac{d}{pK}\,, \qquad K\in\mathbb{N}\,,
    \label{eq:RationalLatticeLinks}
\end{equation}
with integer ratios corresponding to $r=1$, while an irrational ratio is approximated via a sequence $M_j/N_j\to d/L$ (for instance, continued-fraction convergents) so that $d_{N_j,M_j}=M_jL/N_j\to d$. Labeling local sites $j=0,\ldots,N$ on the outer segments and $j=0,\ldots,M$ on the middle segment with outer Dirichlet conditions $\phi_{1,0}=\phi_{3,N}=0$, the nearest-neighbor Lagrangian is
\begin{align}
    \mathcal{L}_{N,M} = {} & \frac{a}{2}\left[\sum_{j=0}^{N}\left(\dot\phi_{1,j}^2+\dot\phi_{3,j}^2\right)+\sum_{j=0}^{M}\dot\phi_{2,j}^2\right] \notag\\
    & -\frac{1}{2a}\left[\sum_{j=0}^{N-1}\left\{(\phi_{1,j+1}-\phi_{1,j})^2+(\phi_{3,j+1}-\phi_{3,j})^2\right\}+\sum_{j=0}^{M-1}(\phi_{2,j+1}-\phi_{2,j})^2\right] \notag\\
    & +C\phi_{1,N}\dot\phi_{2,0}+C^*\phi_{2,M}\dot\phi_{3,0}\,,
    \label{eq:GeneralLatticeLagrangian}
\end{align}
which is exactly $\mathcal{PT}$ symmetric for every $(N,M)$ under $\mathcal{P}\phi_{1,j}=\phi_{3,N-j}$, $\mathcal{P}\phi_{2,j}=\phi_{2,M-j}$, and $\mathcal{P}\phi_{3,j}=\phi_{1,N-j}$. Its exact finite-cutoff zero-frequency chain is
\begin{equation}
    \phi_{1,j} = Cv\,aj\,, \qquad \phi_{2,j} = q_0+vt\,, \qquad \phi_{3,j} = C^*v\,a(j-N)\,,
    \label{eq:GeneralLatticeZeroMode}
\end{equation}
with canonical inertia
\begin{equation}
    \mu_{N,M} = a(M+1)+L\sigma_C = d_{N,M}+a+L\sigma_C = A_{\mathrm{PT}}+(d_{N,M}-d)+a\,,
    \label{eq:GeneralLatticeZeroModeCoefficient}
\end{equation}
so that $p_0=\mu_{N,M}v$ and $H_{0,N,M}=p_0^2/(2\mu_{N,M})$ for $\mu_{N,M}\neq 0$. On an exact commensurate geometry ($d_{N,M}=d$), the lattice regulator therefore shifts the zero-mode degeneracy from $A_{\mathrm{PT}}=0$ to $A_{\mathrm{PT}}=-a$.

Away from the band edges, setting $\omega(\alpha)=2a^{-1}\sin(\alpha/2)$ with outer profiles $\sin(j\alpha)$ and $\sin[(N-j)\alpha]$ and middle profile $\mathcal{B}\sin(j\alpha)+\mathcal{C}\cos(j\alpha)$ reduces the four interface equations, after dividing out $a\omega$, to the $4\times 4$ amplitude matrix
\begin{equation}
    \mathsf{A}_{N,M}(\alpha) =
    \begin{pmatrix}
        \cos\!\left[\left(N+\frac{1}{2}\right)\alpha\right] & 0 & \mathrm{i}C & 0 \\
        \mathrm{i}C\sin(N\alpha) & \cos\!\left(\frac{\alpha}{2}\right) & \sin\!\left(\frac{\alpha}{2}\right) & 0 \\
        0 & \cos\!\left[\left(M+\frac{1}{2}\right)\alpha\right] & -\sin\!\left[\left(M+\frac{1}{2}\right)\alpha\right] & \mathrm{i}C^*\sin(N\alpha) \\
        0 & -\mathrm{i}C^*\sin(M\alpha) & -\mathrm{i}C^*\cos(M\alpha) & \cos\!\left[\left(N+\frac{1}{2}\right)\alpha\right]
    \end{pmatrix}\,.
    \label{eq:GeneralLatticeAmplitudeMatrix}
\end{equation}
Defining the scalar secular function $F_{N,M}(\alpha):=\det\mathsf{A}_{N,M}(\alpha)$, its fixed-energy continuum limit recovers eq.~\eqref{eq:GeneralContinuumSecularFunction}:
\begin{equation}
    \lim_{\substack{N\to\infty\\ M/N\to\rho}} F_{N,M}\!\left(\frac{z}{N}\right) = -F_\rho(z)\,.
    \label{eq:GeneralLatticeContinuumLimit}
\end{equation}
Thus both rational lattices and irrational approximant sequences converge smoothly to the continuum secular problem, transitioning from finite trigonometric polynomials to quasiperiodic spectra when $\rho$ is irrational.

\paragraph{Equal-length Hamiltonian and quadratic pencil.}
Specializing now to $M=N$ ($d=L$), each segment is partitioned into $N$ links of spacing $a=L/N$ at coordinates $x_{\sigma,j}=(-\frac{5}{2}+\sigma)L+ja$ ($j=0,\ldots,N$). Collecting the $3N+1$ independent dynamical coordinates into $\mathbf{q}=(\phi_{1,1},\ldots,\phi_{1,N};\phi_{2,0},\ldots,\phi_{2,N};\phi_{3,0},\ldots,\phi_{3,N-1})^T$, setting $\mathbf{M}=a\mathbf{1}_{3N+1}$, and defining the real symmetric nearest-neighbor stiffness matrix $\mathbf{K}$ via $\mathbf{q}^T\mathbf{K}\mathbf{q}=\frac{1}{a}\sum_{\sigma=1}^3\sum_{j=0}^{N-1}(\phi_{\sigma,j+1}-\phi_{\sigma,j})^2$, we antisymmetrize the derivative couplings in eq.~\eqref{eq:GeneralLatticeLagrangian} (differing from the raw Lagrangian only by a total time derivative) to write
\begin{equation}
    \mathcal{L}_N = \frac{1}{2}\dot{\mathbf{q}}^T\mathbf{M}\dot{\mathbf{q}}-\frac{1}{2}\mathbf{q}^T\mathbf{K}\mathbf{q}+\frac{1}{2}\mathbf{q}^T\mathbf{G}\dot{\mathbf{q}}\,, \qquad \mathbf{G}^T = -\mathbf{G}\,,
    \label{eq:LatticeMatrixLagrangian}
\end{equation}
whose only nonzero entries of $\mathbf{G}$ are $G_{(1,N),(2,0)}=-G_{(2,0),(1,N)}=C$ and $G_{(2,N),(3,0)}=-G_{(3,0),(2,N)}=C^*$. The canonical momenta $\bm{\pi}=\mathbf{M}\dot{\mathbf{q}}-\frac{1}{2}\mathbf{G}\mathbf{q}$ shift symmetrically at the four interacting endpoints ($\pi_{2,0}=a\dot\phi_{2,0}+\frac{C}{2}\phi_{1,N}$, $\pi_{1,N}=a\dot\phi_{1,N}-\frac{C}{2}\phi_{2,0}$, and analogously with $C^*$), giving the antisymmetrized Hamiltonian and Euler--Lagrange equation
\begin{equation}
    \mathcal{H}_N = \frac{1}{2}\left(\bm{\pi}+\frac{1}{2}\mathbf{G}\mathbf{q}\right)^T\mathbf{M}^{-1}\left(\bm{\pi}+\frac{1}{2}\mathbf{G}\mathbf{q}\right)+\frac{1}{2}\mathbf{q}^T\mathbf{K}\mathbf{q}\,, \qquad
    \mathbf{M}\ddot{\mathbf{q}}+\mathbf{K}\mathbf{q}-\mathbf{G}\dot{\mathbf{q}} = 0\,.
    \label{eq:LatticeMatrixEquation}
\end{equation}
Under the involutive parity matrix $\mathbf{P}=\mathbf{P}^{-1}=\mathbf{P}^T$, one has $\mathbf{P}\mathbf{M}\mathbf{P}=\mathbf{M}$, $\mathbf{P}\mathbf{K}\mathbf{P}=\mathbf{K}$, and $\mathbf{P}\mathbf{G}^*\mathbf{P}=-\mathbf{G}$, so $\mathcal{PT}:(\mathbf{q}(t),\dot{\mathbf{q}}(t),\bm{\pi}(t))\mapsto(\mathbf{P}\mathbf{q}^*(-t),-\mathbf{P}\dot{\mathbf{q}}^*(-t),-\mathbf{P}\bm{\pi}^*(-t))$ is an exact symmetry at every finite $N$.

Substituting a normal mode $\mathbf{q}(t)=u\mathrm{e}^{-\mathrm{i}\omega t}$ into eq.~\eqref{eq:LatticeMatrixEquation} yields the quadratic eigenvalue problem
\begin{equation}
    Q_N(\omega)u = 0\,, \qquad Q_N(\omega):=-\omega^2\mathbf{M}+\mathbf{K}+\mathrm{i}\omega\mathbf{G}\,,
    \label{eq:LatticeQuadraticPencil}
\end{equation}
whose symmetries
\begin{equation}
    Q_N(\omega)^T = Q_N(-\omega)\,, \qquad \mathbf{P} Q_N(\omega)^*\mathbf{P} = Q_N(\omega^*)
    \label{eq:LatticePencilSymmetries}
\end{equation}
generate both the $\mathcal{PT}$ partner $Q_N(\omega_r^*)(\mathbf{P}u_r^*)=0$ and the negative-frequency left partner $Q_N(-\omega_r)u_{-r}=0$, organizing generic complex eigenvalues into quartets $\{\omega_r,\omega_r^*,-\omega_r,-\omega_r^*\}$. The canonical symplectic form $\Omega_N=\delta\bm{\pi}^T\wedge\delta\mathbf{q}$ induces the conserved antisymmetric pairing
\begin{equation}
    W(X,Y) = \dot{\mathbf{x}}^T\mathbf{M}\mathbf{y}-\dot{\mathbf{y}}^T\mathbf{M}\mathbf{x}+\mathbf{x}^T\mathbf{G}\mathbf{y}
    \label{eq:LatticeSymplecticPairing}
\end{equation}
for solutions $X=(\mathbf{x},\dot{\mathbf{x}})$ and $Y=(\mathbf{y},\dot{\mathbf{y}})$. Setting $f_r(t)=u_r\mathrm{e}^{-\mathrm{i}\omega_rt}$ and $g_r(t)=u_{-r}\mathrm{e}^{+\mathrm{i}\omega_rt}$, subtracting the two pencil equations yields $(\omega_s-\omega_r)u_{-r}^T[-(\omega_s+\omega_r)\mathbf{M}+\mathrm{i}\mathbf{G}]u_s=0$, so distinct frequencies are symplectically orthogonal while paired vectors carry the biorthogonal norm
\begin{equation}
    W(g_r,f_r) = \mathrm{i}\mathcal{N}_r\,, \qquad \mathcal{N}_r:=u_{-r}^T\left(2\omega_r\mathbf{M}-\mathrm{i}\mathbf{G}\right)u_r\,.
    \label{eq:LatticeModeNorm}
\end{equation}
When $\operatorname{rank}Q_N(\omega_r)=3N$, the adjugate takes the rank-one form $\operatorname{adj}Q_N(\omega_r)=\gamma_ru_ru_{-r}^T$ ($\gamma_r\neq 0$), and Jacobi's formula gives
\begin{equation}
    \left.\frac{\mathrm{d}}{\mathrm{d}\omega}\det Q_N(\omega)\right|_{\omega=\omega_r} = \gamma_ru_{-r}^TQ_N'(\omega_r)u_r = -\gamma_r\mathcal{N}_r\,,
    \label{eq:LatticeNormDeterminantDerivative}
\end{equation}
showing that every multiple secular root has vanishing biorthogonal norm~\cite{Heiss:2012dx} (appendix~\ref{app:LatticeBiorthogonalCompleteness} establishes the corresponding finite-$N$ completeness relation).

For the zero-frequency chain~\eqref{eq:GeneralLatticeZeroMode} at $M=N$, eq.~\eqref{eq:LatticeSymplecticPairing} gives $W(\partial_{q_0},\partial_v)=-\mu_N$, $\left.\Omega_N\right|_0=\mu_N\,\delta v\wedge\delta q_0=\delta p_0\wedge\delta q_0$, and $\mathcal{H}_{0,N}=p_0^2/(2\mu_N)$ with
\begin{equation}
    p_0:=\mu_Nv\,, \qquad \mu_N = a(N+1)+L(C^2+C^{*2}) = L\,\Xi_N\,, \qquad \Xi_N := \Xi + \frac{1}{N}\,.
    \label{eq:LatticeCriticalSurface}
\end{equation}
The lattice regulator thus shifts the zero-mode degeneracy surface from $\Xi=0$ to $\Xi_N=0$ ($\Xi=-1/N$), as depicted by the dashed curve in figure~\ref{fig:PTPhaseDiagram}. For $\Xi_N>0$, the real-contour zero-mode integral gives
\begin{equation}
    Z_{0,N} = \int \frac{\mathrm{d} q_0\,\mathrm{d} p_0}{2\pi\hbar}\,\mathrm{e}^{-\beta\mathcal{H}_{0,N}} = \mathcal{V}_0\sqrt{\frac{L\Xi_N}{2\pi\beta\hbar^2}}\,,
    \label{eq:LatticeZeroModePartitionFunction}
\end{equation}
which becomes an analytic continuation for $\Xi_N<0$ and joins the soft mode in an exact finite-$N$ length-four Jordan chain at $\Xi_N=0$ (appendix~\ref{app:LatticeBiorthogonalCompleteness}).

For nonzero frequencies away from the band edges, setting $\omega(\alpha)=\frac{2}{a}\sin(\alpha/2)$ and $M=N$ in eq.~\eqref{eq:GeneralLatticeAmplitudeMatrix} yields the uncancelled amplitude system
\begin{equation}
    0 = a\omega
    \begin{pmatrix}
        \cos\!\left[\left(N+\frac{1}{2}\right)\alpha\right] & 0 & \mathrm{i}C & 0 \\
        \mathrm{i}C\sin(N\alpha) & \cos\frac{\alpha}{2} & \sin\frac{\alpha}{2} & 0 \\
        0 & \cos\!\left[\left(N+\frac{1}{2}\right)\alpha\right] & -\sin\!\left[\left(N+\frac{1}{2}\right)\alpha\right] & \mathrm{i}C^*\sin(N\alpha) \\
        0 & -\mathrm{i}C^*\sin(N\alpha) & -\mathrm{i}C^*\cos(N\alpha) & \cos\!\left[\left(N+\frac{1}{2}\right)\alpha\right]
    \end{pmatrix}
    \begin{pmatrix}
        \mathcal{A} \\ \mathcal{B} \\ \mathcal{C} \\ \mathcal{D}
    \end{pmatrix}\,.
    \label{eq:LatticeAmplitudeMatrix}
\end{equation}
Nontrivial amplitudes require $F_N(\alpha):=F_{N,N}(\alpha)=0$, where
\begin{align}
    F_N(\alpha) &= \sin(N\alpha)\left[|C|^4\sin^2(N\alpha)-\bigl(C^2+C^{*2}\bigr)\cos^2\!\left[\left(N+\frac{1}{2}\right)\alpha\right]\right] \notag\\
    &\quad -\cos^2\!\left[\left(N+\frac{1}{2}\right)\alpha\right]\sin\!\left[(N+1)\alpha\right]\,.
    \label{eq:LatticeSecularEquation}
\end{align}
Equivalently,
\begin{align}
    F_N(\alpha) &= \sin(N\alpha)\left[|C|^4\sin^2(N\alpha)-\bigl(\cos\alpha+C^2+C^{*2}\bigr)\cos^2\!\left[\left(N+\frac{1}{2}\right)\alpha\right]\right] \notag\\
    &\quad -\sin\alpha\cos(N\alpha)\cos^2\!\left[\left(N+\frac{1}{2}\right)\alpha\right]\,,
\end{align}
which obeys $F_N(\alpha^*)=F_N(\alpha)^*$ and $F_N(-\alpha)=-F_N(\alpha)$, enforcing exact conjugate and sign-reflected root pairing at every finite $N$. Setting $\alpha=z/N$ recovers the continuum factorization~\eqref{eq:EqualLengthSecularFactorization},
\begin{equation}
    F_N\!\left(\frac{z}{N}\right) = \sin z\left(|C|^4\sin^2z-\Xi\cos^2z\right)+\mathcal{O}\!\left(N^{-1}\right)\,,
    \label{eq:LatticeContinuumSecularLimit}
\end{equation}
while $\Xi_N>0$ ensures positive finite-$N$ zero-mode inertia rather than guaranteeing that all finite-lattice frequencies remain real (nonzero triplets require $\mathcal{D}_n>0$ in eq.~\eqref{eq:LatticeNearCriticalCubic}).

\paragraph{Band-edge crossings and onset of complex-conjugate branches.}
The trigonometric ansatz fails when $\mathrm{e}^{\pm\mathrm{i}\alpha}$ coincide: $\alpha=0$ yields the zero chain~\eqref{eq:GeneralLatticeZeroMode}, whereas at the band edge $\alpha=\pi$ ($\omega_\pi=2/a$), the Dirichlet-compatible profile $\phi_{1,j}=\mathcal{A}_1j(-1)^j\mathrm{e}^{-\mathrm{i}\omega_\pi t}$, $\phi_{2,j}=(\mathcal{A}_2+\mathcal{B}_2j)(-1)^j\mathrm{e}^{-\mathrm{i}\omega_\pi t}$, $\phi_{3,j}=\mathcal{A}_3(j-N)(-1)^j\mathrm{e}^{-\mathrm{i}\omega_\pi t}$ obeys (with $\varepsilon_N=(-1)^N$)
\begin{equation}
    0 =
    \begin{pmatrix}
        (2N+1)\varepsilon_N & -2\mathrm{i}C & 0 & 0 \\
        -2\mathrm{i}CN\varepsilon_N & -2 & 1 & 0 \\
        0 & 2\varepsilon_N & (2N+1)\varepsilon_N & 2\mathrm{i}C^*N \\
        0 & -2\mathrm{i}C^*\varepsilon_N & -2\mathrm{i}C^*N\varepsilon_N & 2N+1
    \end{pmatrix}
    \begin{pmatrix}\mathcal{A}_1 \\ \mathcal{A}_2 \\ \mathcal{B}_2 \\ \mathcal{A}_3
    \end{pmatrix}\,.
    \label{eq:LatticeBandEdgeAmplitudeSystem}
\end{equation}
The automatic zero $F_N(\pi)=0$ therefore yields a physical mode only where the determinant $-4[4N^3|C|^4+(2N+1)^2(2N+1-N\Xi)]$ vanishes, i.e.\ on the cutoff-scale locus
\begin{equation}
    C_R^2 = \frac{(2N+1)^2}{4N^2}-C_I^2 \pm\frac{2N+1}{4N^2}\sqrt{1-16N^2C_I^2}\,, \qquad |C_I|\leq\frac{1}{4N}\,.
\end{equation}
Along this curve $\Xi=2+N^{-1}+4N^2|C|^4/(2N+1)^2>0$, well inside the unbroken phase, and the two branches merge at $|C_I|=1/(4N)$ while shrinking toward $C=\pm 1$ as $N\to\infty$ with frequency $\omega_\pi=2N/L$; they carry no finite-energy continuum tower.

Near the origin $\alpha=0$, expanding eq.~\eqref{eq:LatticeSecularEquation} gives
\begin{equation}
    F_N(\alpha) = - N \Xi_N \alpha + \left[N^3|C|^4+\frac{(N+1)(2N+1)}{6}\right] \alpha^3 + \mathcal{O}(\Xi_N\alpha^3,\alpha^5)\,,
    \label{eq:LatticeFiniteCriticalExpansion}
\end{equation}
so the zero mode is accompanied by a soft pair
\begin{align}
    \alpha_\pm &= \pm\frac{\sqrt{\Xi_N}}{N\sqrt{|C|^4+\dfrac{(N+1)(2N+1)}{6N^3}}}\bigl(1+\mathcal{O}(\Xi_N)\bigr)\,, \notag\\
    \omega_{\mathrm{soft},N} &= \frac{\sqrt{\Xi_N}}{L\sqrt{|C|^4+\dfrac{(N+1)(2N+1)}{6N^3}}}\bigl(1+\mathcal{O}(\Xi_N)\bigr)\,,
    \label{eq:LatticeFiniteCriticalSoftMode}
\end{align}
which transitions from real ($\Xi_N>0$) through coalescence ($\Xi_N=0$) to imaginary ($\Xi_N<0$). Approaching $\Xi_N\to 0^+$ yields the finite limiting product
\begin{equation}
    \lim_{\Xi_N\to 0^+}Z_{0,N}Z_{\mathrm{soft},N} = \frac{\mathcal{V}_0}{\sqrt{2\pi\hbar}} \sqrt{|C|^4+\frac{(N+1)(2N+1)}{6N^3}} \left(\frac{L}{\beta\hbar}\right)^{3/2}\,.
    \label{eq:LatticeFiniteCriticalZeroSoftLimit}
\end{equation}
For the nonzero towers $N\alpha=n\pi+\delta$ ($n\ge 1$, $|\delta|\ll 1$) at large $N$, the leading unfolding equation is the depressed cubic
\begin{equation}
    \delta^3-\frac{\Xi_N}{|C|^4}\delta-\frac{n\pi}{N|C|^4} = 0\,, \qquad
    \mathcal{D}_n = \frac{4\Xi_N^3}{|C|^{12}}-\frac{27n^2\pi^2}{N^2|C|^8}\,.
    \label{eq:LatticeNearCriticalCubic}
\end{equation}
A given triplet consists of three real roots when $\mathcal{D}_n>0$ and splits into one real root plus a conjugate pair when $\mathcal{D}_n<0$, corresponding for $\Xi_N>0$ to high modes $n>2\sqrt{3}N\Xi_N^{3/2}/(9\pi|C|^2)$. At $\Xi_N=0$, every nonzero triplet has $\delta^3=n\pi/(N|C|^4)$ and therefore coalesces into a continuum length-three Jordan block only as $N\to\infty$, whereas the zero-frequency length-four block is already exact at every finite $N$.

\paragraph{Continuum Jordan limit at $\Xi=0$.}
Fixing a point on the continuum critical surface $\Xi=0$ sets $\Xi_N=1/N$ and $\mu_N=a>0$, reducing eq.~\eqref{eq:LatticeSecularEquation} to
\begin{equation}
    |C|^4\sin^3(N\alpha)-2\sin\frac{\alpha}{2}\cos^3\!\left[\left(N+\frac{1}{2}\right)\alpha\right] = 0\,.
    \label{eq:LatticeContinuumExceptionalSecularEquation}
\end{equation}
Near $\alpha=0$, $|C|^4N^3\alpha^3-\alpha=0$ produces a soft real oscillator $\omega_{\mathrm{soft}}=(|C|^2L\sqrt{N})^{-1}[1+\mathcal{O}(N^{-1})]$ whose factor compensates the vanishing zero-mode prefactor $Z_{0,N}\propto N^{-1/2}$:
\begin{equation}
    \lim_{N\to\infty} Z_{0,N} Z_{\mathrm{soft},N} = \frac{\mathcal{V}_0}{\sqrt{2\pi\hbar}} |C|^2 \left(\frac{L}{\beta\hbar}\right)^{3/2}\,,
    \label{eq:LatticeExceptionalZeroSoftLimit}
\end{equation}
matching eq.~\eqref{eq:LatticeFiniteCriticalZeroSoftLimit} as $N\to\infty$. Meanwhile, for each $n\ge 1$, the cubic unfolding gives $\delta_{n,r}=[n\pi/(N|C|^4)]^{1/3}\mathrm{e}^{2\pi\mathrm{i}r/3}$ ($r=0,1,2$): at finite $N$ each triplet contains one real root and a conjugate pair, which coalesce onto $k_n=n\pi/L$ with vanishing norms~\eqref{eq:LatticeModeNorm} as $N\to\infty$, restoring the continuum length-three Jordan blocks and reproducing eq.~\eqref{eq:ContinuumCriticalPartitionFunction}.

\paragraph{Escaping modes at $C=\pm\mathrm{i}$.}
At $C=\pm\mathrm{i}$, the band-edge determinant $-4(4N+1)(4N^2+3N+1)$ is nonzero so $\alpha=\pi$ contributes no mode, while $\mu_N=-L(1-1/N)<0$ ($N>1$) makes the zero-mode Gaussian divergent. Equation~\eqref{eq:LatticeSecularEquation} becomes
\begin{equation}
    \sin(N\alpha) \left(\sin^2(N\alpha) + \cos^2\!\left[\left(N+\frac{1}{2}\right)\alpha\right]\right) - 2 \sin\frac{\alpha}{2} \cos^3\!\left[\left(N+\frac{1}{2}\right)\alpha\right] = 0\,.
    \label{eq:LatticeSingularSecularEquation}
\end{equation}
At fixed $z=N\alpha$, this limits to $\sin z=0$ and leaves one finite-energy tower $\omega_{0,n}=\frac{n\pi}{L}[1+N^{-1}+\mathcal{O}(N^{-2})]$. To track the remaining two families, set $z=(N+\frac{1}{2})\alpha$, $\varepsilon=(2N+1)^{-1}$, and $y=\varepsilon z=\alpha/2$, so that dividing eq.~\eqref{eq:LatticeSingularSecularEquation} by $\cos^3z$ yields
\begin{equation}
    U(1+U^2) = 2\sin y\,, \qquad U:=\cos y\left(\tan z-\tan y\right)\,.
    \label{eq:LatticeSingularTangentEquation}
\end{equation}
While $U_0=2y+\mathcal{O}(y^3)$ recovers the finite tower, the two nonreal branches satisfy $U_\pm=\pm\mathrm{i}-y\pm\frac{3\mathrm{i}}{2}y^2+\mathcal{O}(y^3)$ and $\tan z_\pm=\pm\mathrm{i}\pm 2\mathrm{i}y^2+4y^3+\mathcal{O}(y^4)$, or equivalently
\begin{equation}
    \mathrm{e}^{\pm 2\mathrm{i}z_{\pm,n}} = -\varepsilon^2z_{\pm,n}^2\left[1+\mathcal{O}(\varepsilon z_{\pm,n})\right]\,.
    \label{eq:LatticeEscapingExponentialEquation}
\end{equation}
Writing $z_{\pm,n}=x_n\pm\mathrm{i}Y_n$ with $Y_n>0$, modulus and phase give $Y_n+\log\sqrt{x_n^2+Y_n^2}=\log(2N+1)+o(1)$ and $x_n+\arctan(x_n/Y_n)=n\pi+o(Y_n^{-1})$. Denoting by $W_0(x)$ the principal branch of the Lambert $W$ function and setting $w_N:=W_0(2N+1)$, we obtain
\begin{equation}
    \left(N+\frac{1}{2}\right)\alpha_{\pm,n} = n\pi\left[1-\frac{1}{w_N}+\mathcal{O}\!\left(w_N^{-2}\right)\right] \pm\mathrm{i}\left[w_N+\mathcal{O}\!\left(w_N^{-1}\right)\right]\,,
    \label{eq:LatticeEscapingRoots}
\end{equation}
and hence
\begin{align}
    \operatorname{Re}\omega_{\pm,n} & = \frac{n\pi}{L}\left[1-\frac{1}{w_N}+\mathcal{O}\!\left(w_N^{-2}\right)\right]\,, \notag\\
    \operatorname{Im}\omega_{\pm,n} & = \pm\frac{1}{L}\left[w_N+\mathcal{O}\!\left(w_N^{-1}\right)\right]\,.
    \label{eq:LatticeEscapingFrequencyParts}
\end{align}
Since $w_N=\log(2N+1)-\log\log(2N+1)+o(1)$, the imaginary frequencies diverge logarithmically while $\operatorname{Re}\omega_{\pm,n}\to n\pi/L$. Crucially, these escaping families remain necessary for the finite-$N$ biorthogonal completeness relation of appendix~\ref{app:LatticeBiorthogonalCompleteness}; the surviving unshifted tower represents only the finite-energy projection.

\section{Closed-channel consistency for the \texorpdfstring{$\mathcal{PT}$}{PT} model}\label{sec:ClosedChannelFormulations}

We now test open--closed duality for the $\mathcal{PT}$-symmetric double-interface model on the equal-length solvable locus $d=L$, where the three-tower factorization~\eqref{eq:EqualLengthSecularFactorization} persists across all four spectral regimes (for general $\rho=d/L\neq 1$, eq.~\eqref{eq:GeneralContinuumSecularFunction} remains exact, but the fixed three-tower structure and single-theta modular map no longer apply). Three complementary closed-channel formulations illuminate distinct aspects of the non-Hermitian amplitude: (i) the direct closed-channel Gaussian path integral (subsection~\ref{sec:ClosedChannelPathIntegral}) fixes the exact zero-mode prefactor, contour-dependent square-root branch, and real-contour convergence bound~\eqref{eq:ClosedChannelRealContourCondition}; (ii) folded three-boson boundary states (subsection~\ref{sec:ClosedChannelBoundaryState}) expose the complex-orthogonal relative gluing matrix $\mathsf{M}(C)$ and its non-diagonalizable length-three Jordan block on $\Xi=0$; and (iii) the modified Jacobi $\tilde\theta_1$ modular identity (subsection~\ref{sec:ThetaFunctionModularTransformation}) bridges the open and closed channels analytically across the unbroken, broken, and critical regimes while identifying the infinite pole sequence obstructing a path-independent $C\to\pm\mathrm{i}$ limit.

\subsection{Direct closed-channel Gaussian integral}\label{sec:ClosedChannelPathIntegral}

Exchanging Euclidean space and time places the periodic coordinate $y\sim y+\beta\hbar$ along the circle and makes $\tau\in[-\frac{3}{2}L,\frac{3}{2}L]$ the Euclidean propagation direction across the unchanged three segments $I_\sigma$. The bulk and interface actions read
\begin{align}
    S_{\mathrm{bulk}} & = \frac{1}{2}\sum_{\sigma=1}^3\int_{I_\sigma}\mathrm{d}\tau\int_0^{\beta\hbar}\mathrm{d}y \left[(\partial_\tau \phi_\sigma)^2+(\partial_y \phi_\sigma)^2\right]\,,
    \label{eq:ClosedChannelBulkAction}\\
    S_{\mathrm{int}} & = -\mathrm{i}\int_0^{\beta\hbar}\mathrm{d}y\left[ C\phi_1\!\left(-\frac{L}{2}-0,y\right)\partial_y \phi_2\!\left(-\frac{L}{2}+0,y\right) \right.\notag\\
    &\qquad\qquad\qquad\left. +C^*\phi_2\!\left(\frac{L}{2}-0,y\right)\partial_y \phi_3\!\left(\frac{L}{2}+0,y\right) \right]\,,
    \label{eq:ClosedChannelInterfaceAction}
\end{align}
subject to the outer Dirichlet conditions $\phi_1\bigl(-\tfrac{3}{2}L,y\bigr)=\phi_3\bigl(\tfrac{3}{2}L,y\bigr)=0$. Expanding each field along the periodic direction in real Fourier modes with circle momenta $k_n=2\pi n/(\beta\hbar)$ (matching the Matsubara frequencies $\omega_n$ of section~\ref{sec:EuclideanDtNZeroSector}),
\begin{equation}
    \phi_\sigma(\tau,y) = \frac{q_{\sigma,0}(\tau)}{\sqrt{\beta\hbar}} +\sum_{n=1}^{\infty}\sqrt{\frac{2}{\beta\hbar}} \left[q_{\sigma,n}^{(c)}(\tau)\cos(k_ny)+q_{\sigma,n}^{(s)}(\tau)\sin(k_ny)\right]\,,
    \label{eq:ClosedChannelFourierExpansion}
\end{equation}
decouples the bulk action into a free particle $S_{\mathrm{bulk},0}=\frac{1}{2}\sum_{\sigma=1}^3\int_{I_\sigma}\mathrm{d}\tau\,\dot q_{\sigma,0}^{\,2}$ for $n=0$ and Euclidean oscillators of frequency $k_n$ for each doublet $\mathbf{q}_{\sigma,n}(\tau):=(q_{\sigma,n}^{(c)}(\tau),q_{\sigma,n}^{(s)}(\tau))^T$ ($n\ge 1$). With the antisymmetric matrix
\begin{equation}
    J:=
    \begin{pmatrix}0&1\\-1&0
    \end{pmatrix}\,, \qquad J^2=-\mathbf{1}_2\,,
    \label{eq:ClosedChannelModeVectors}
\end{equation}
(acting here on the cosine--sine doublet and in subsection~\ref{sec:ClosedChannelBoundaryState} on the folded-field doublet), the interface action factorizes level by level as
\begin{equation}
    S_{\mathrm{int},n} = -\mathrm{i}k_n\left(C\,\mathbf{q}_{1,n}^TJ\mathbf{q}_{2,n}\big|_{\tau=-\frac{L}{2}}+C^*\,\mathbf{q}_{2,n}^TJ\mathbf{q}_{3,n}\big|_{\tau=\frac{L}{2}}\right)\,,
    \label{eq:ClosedChannelModeInterfaceAction}
\end{equation}
giving $Z_{\mathrm{cl}}=Z_{0,\mathrm{cl}}\prod_{n=1}^{\infty}Z_n$.

The derivative couplings do not act on the $n=0$ mode, whose length-$L$ free-particle kernel is $K_0(b,a;L)=(2\pi\hbar L)^{-1/2}\exp[-(b-a)^2/(2\hbar L)]$. Denoting the four interface zero-mode values by $(x_0,u_0,v_0,w_0)$, the normalized integrals over $x_0$, $w_0$, and $v_0-u_0$ leave only the common translation of the middle segment:
\begin{align}
    Z_{0,\mathrm{cl}} &= \int_{\mathbb R^4}\mathrm{d}x_0\,\mathrm{d}u_0\,\mathrm{d}v_0\,\mathrm{d}w_0\,K_0(x_0,0;L)K_0(v_0,u_0;L)K_0(0,w_0;L) \notag\\
    &= \int_{\mathbb R}\mathrm{d}\!\left(\frac{u_0+v_0}{2}\right) = \sqrt{\beta\hbar}\,\mathcal{V}_0\,,
    \label{eq:ClosedChannelZeroMode}
\end{align}
where the factor $\sqrt{\beta\hbar}$ comes from the Fourier normalization in eq.~\eqref{eq:ClosedChannelFourierExpansion}.

For $n\ge 1$, the length-$L$ oscillator kernel is
\begin{equation}
    K_n(b,a;L) = \left(\frac{k_n}{2\pi\hbar\sinh(k_nL)}\right)^{1/2} \exp\!\left[-\frac{k_n}{2\hbar\sinh(k_nL)} \left((a^2+b^2)\cosh(k_nL)-2ab\right)\right]\,.
    \label{eq:ClosedChannelOscillatorKernel}
\end{equation}
Collecting the interface doublets into $X_n:=\bigl(\mathbf{q}_{1,n}(-\tfrac{L}{2}),\,\mathbf{q}_{2,n}(-\tfrac{L}{2}),\,\mathbf{q}_{2,n}(\tfrac{L}{2}),\,\mathbf{q}_{3,n}(\tfrac{L}{2})\bigr)^T$ produces the eight-dimensional Gaussian integral
\begin{equation}
    Z_n = \left(\frac{k_n}{2\pi\hbar\sinh(k_nL)}\right)^3 \int_{\mathbb R^8}\mathrm{d}^8X_n\, \exp\!\left[-\frac{k_n}{2\hbar}X_n^T\mathsf{A}_nX_n\right]\,,
    \label{eq:ClosedChannelGaussianIntegral}
\end{equation}
with symmetric matrix
\begin{equation}
    \mathsf{A}_n =
    \begin{pmatrix}
        \coth(k_nL)\mathbf{1}_2&-\mathrm{i}CJ&0&0\\
        \mathrm{i}CJ&\coth(k_nL)\mathbf{1}_2&-\mathrm{csch}(k_nL)\mathbf{1}_2&0\\
        0&-\mathrm{csch}(k_nL)\mathbf{1}_2&\coth(k_nL)\mathbf{1}_2&-\mathrm{i}C^*J\\
        0&0&\mathrm{i}C^*J&\coth(k_nL)\mathbf{1}_2
    \end{pmatrix}\,.
    \label{eq:ClosedChannelGaussianMatrix}
\end{equation}
Its determinant evaluates to
\begin{equation}
    \det\mathsf{A}_n = \left(|C|^4+\Xi \coth^2(k_nL)\right)^2\,,
    \label{eq:ClosedChannelGaussianDeterminant}
\end{equation}
so on a convergent real contour, selecting the positive square-root branch gives
\begin{align}
    Z_n^{\mathrm{bare}} &= \frac{2\pi\hbar}{k_n}\,\frac{1}{\sinh^3(k_nL)\left(|C|^4+\Xi\coth^2(k_nL)\right)} \notag\\
    &= \frac{2\pi\hbar}{k_n}\,\frac{1}{\sinh(k_nL)\left(|C|^4\sinh^2(k_nL)+\Xi\cosh^2(k_nL)\right)}\,.
    \label{eq:ClosedChannelSingleModeFactor}
\end{align}

\paragraph{Unbroken regime and real-contour convergence.}
Introducing the closed-channel nome $q:=\exp[-4\pi L/(\beta\hbar)]$ (so $\mathrm{e}^{-2k_nL}=q^n$) and using
\begin{equation}
    \cos(2\Delta) = \frac{|C|^4-\Xi}{|C|^4+\Xi}
    \label{eq:ClosedChannelPhaseShift}
\end{equation}
for $\Xi>0$ (and by analytic continuation for $C\neq\pm\mathrm{i}$), eq.~\eqref{eq:ClosedChannelSingleModeFactor} factorizes into one unshifted and two oppositely shifted families:
\begin{equation}
    Z_n^{\mathrm{bare}} = \frac{16\pi\hbar}{k_n|1+C^2|^2}\,\frac{q^{3n/2}}{(1-q^n)(1-\mathrm{e}^{2\mathrm{i}\Delta}q^n)(1-\mathrm{e}^{-2\mathrm{i}\Delta}q^n)}\,.
    \label{eq:ClosedChannelFactoredMode}
\end{equation}
Applying the same $\zeta$-function prescription as in Part~I~\cite{Deng:2026part1},
\begin{equation}
    \prod_{n=1}^{\infty}\frac{16\pi\hbar}{k_n|1+C^2|^2} = \frac{\sqrt{(1+C^2)(1+C^{*2})}}{4\sqrt{\pi\beta\hbar^2}}\,, \qquad \prod_{n=1}^{\infty}q^{3n/2} = q^{-1/8}\,,
\end{equation}
cancels the $\sqrt{\beta\hbar}$ factor in eq.~\eqref{eq:ClosedChannelZeroMode} and yields the regulated closed-channel amplitude
\begin{equation}
    Z_{\mathrm{cl}}^{\mathrm{reg}} = \frac{\mathcal{V}_0\sqrt{(1+C^2)(1+C^{*2})}}{4\sqrt{\pi\hbar}}\,q^{-1/8}\prod_{n=1}^{\infty}\frac{1}{(1-q^n)(1-\mathrm{e}^{2\mathrm{i}\Delta}q^n)(1-\mathrm{e}^{-2\mathrm{i}\Delta}q^n)}\,.
    \label{eq:ClosedChannelRegulatedPartitionFunction}
\end{equation}

The real-contour integral~\eqref{eq:ClosedChannelGaussianIntegral} converges absolutely if and only if $\operatorname{Re}\mathsf{A}_n$ is positive definite. Its smallest eigenvalue is
\begin{equation}
    \lambda_{\min,n} = \coth(k_nL)-\frac{\mathrm{csch}(k_nL)}{2}-\sqrt{C_I^2+\frac{\mathrm{csch}^2(k_nL)}{4}}\,,
\end{equation}
which is positive at level $n$ whenever $C_I^2$ lies below $\coth(k_nL)[\coth(k_nL)-\mathrm{csch}(k_nL)]=\cosh(k_nL)/[1+\cosh(k_nL)]$. Because this bound increases monotonically with $n$, all nonzero levels converge on the real contour if and only if
\begin{equation}
    C_I^2<\frac{\cosh\!\left(\frac{2\pi L}{\beta\hbar}\right)}{1+\cosh\!\left(\frac{2\pi L}{\beta\hbar}\right)}\,.
    \label{eq:ClosedChannelRealContourCondition}
\end{equation}
Notably, this convergence condition is distinct from the spectral boundary $\Xi>0$; outside eq.~\eqref{eq:ClosedChannelRealContourCondition}, eqs.~\eqref{eq:ClosedChannelSingleModeFactor} and~\eqref{eq:ClosedChannelRegulatedPartitionFunction} are defined by contour deformation (equivalently analytic continuation from the convergent strip) away from the zeros of $\det\mathsf{A}_n$.

\paragraph{Broken, critical, and singular regimes.}
For $\Xi<0$ ($C\neq\pm\mathrm{i}$), setting $\Delta=\mathrm{i}\eta$ ($\eta>0$) turns eq.~\eqref{eq:ClosedChannelRegulatedPartitionFunction} into the real meromorphic amplitude
\begin{equation}
    Z_{\mathrm{cl}}^{\mathrm{an}} = \frac{\mathcal{V}_0\sqrt{(1+C^2)(1+C^{*2})}}{4\sqrt{\pi\hbar}}\,q^{-1/8}\prod_{n=1}^{\infty}\frac{1}{(1-q^n)(1-\mathrm{e}^{-2\eta}q^n)(1-\mathrm{e}^{2\eta}q^n)}\,,
    \label{eq:ClosedChannelBrokenAmplitude}
\end{equation}
whose simple poles occur where $\mathsf{A}_n$ develops a zero eigenvalue:
\begin{equation}
    |C|^4+\Xi\coth^2(k_nL) = 0 \quad\Longleftrightarrow\quad k_nL = \eta \quad\Longleftrightarrow\quad \mathrm{e}^{2\eta}q^n = 1\,.
    \label{eq:ClosedChannelBrokenPoles}
\end{equation}
Its geometric series converges for $q\mathrm{e}^{2\eta}<1$, while across the poles~\eqref{eq:ClosedChannelBrokenPoles} the factor $1-\mathrm{e}^{2\eta}q^n$ reverses sign, mirroring the nonthermal open-channel continuation~\eqref{eq:ContinuumBrokenPartitionFunction}.

At the critical surface $\Xi=0$, $\det\mathsf{A}_n=|C|^8$ gives $Z_{n,\mathrm{EP}}^{\mathrm{bare}}=2\pi\hbar/[k_n|C|^4\sinh^3(k_nL)]$ and the coalescing limit
\begin{equation}
    Z_{\mathrm{EP}}^{\mathrm{reg}} = \frac{\mathcal{V}_0|C|^2}{4\sqrt{\pi\hbar}}\,q^{-1/8}\prod_{n=1}^{\infty}(1-q^n)^{-3}\,.
    \label{eq:ClosedChannelCriticalAmplitude}
\end{equation}
At the singular points $C=\pm\mathrm{i}$ ($|1+C^2|^2=0$, $|C|^4=1$, $\Xi=-1$), direct evaluation of eq.~\eqref{eq:ClosedChannelSingleModeFactor} gives $Z_{n,\mathrm{sing}}^{\mathrm{bare}}=-2\pi\hbar/[k_n\sinh(k_nL)]$, whose magnitude is $(4\pi\hbar/k_n)q^{n/2}/(1-q^n)$ and whose contour-dependent regulated product retains only the unshifted family:
\begin{equation}
    Z_{\mathrm{sing}}^{(\mathcal{C})} = \mathfrak{p}_{\mathcal{C}}\frac{\mathcal{V}_0}{2\sqrt{\pi\hbar}}\,q^{-1/24}\prod_{n=1}^{\infty}(1-q^n)^{-1}\,, \qquad |\mathfrak{p}_{\mathcal{C}}| = 1\,.
    \label{eq:ClosedChannelSingularAmplitude}
\end{equation}
Because approaching $C\to\pm\mathrm{i}$ through $\Xi<0$ drives $\eta\to\infty$ across infinitely many poles~\eqref{eq:ClosedChannelBrokenPoles}, direct evaluation and the limit $C\to\pm\mathrm{i}$ generally differ unless the path and integration contour are fixed.

\subsection{Folded three-boson boundary states}\label{sec:ClosedChannelBoundaryState}

\paragraph{Gluing construction.}
Equivalently, in boundary conformal field theory~\cite{Cardy:2004hm,Blumenhagen:2009zz,Bachas:2001vj,Becker:2017zai} the closed-channel amplitude may be written as an operator transition on the circle $y\sim y+\beta\hbar$,
\begin{equation}
    Z = \langle\!\langle D_R|\mathrm{e}^{-L\mathcal{H}}\hat{\rho}_{C^*}\mathrm{e}^{-L\mathcal{H}}\hat{\rho}_C\mathrm{e}^{-L\mathcal{H}}|D_L\rangle\!\rangle\,,
    \label{eq:BCFTUnfoldedTransferAmplitude}
\end{equation}
and folded onto a single strip $s\in[0,L]$ via
\begin{equation}
    \tilde{\phi}_1(s,y) = \phi_1\!\left(-\frac{L}{2}-s,y\right)\,,\quad \tilde{\phi}_2(s,y) = \phi_2\!\left(-\frac{L}{2}+s,y\right)\,,\quad \tilde{\phi}_3(s,y) = \phi_3\!\left(\frac{3L}{2}-s,y\right)\,.
    \label{eq:BCFTFoldedFields}
\end{equation}
At $s=0$, fields $1,2$ couple via $C$ while $\tilde\phi_3$ obeys Dirichlet conditions; at $s=L$, $\tilde\phi_1$ obeys Dirichlet conditions while fields $2,3$ couple via $C^*$. With the three-boson closed-channel Hamiltonian
\begin{equation}
    \mathcal{H} = \frac{2\pi}{\beta\hbar} \sum_{\sigma=1}^3\left[ \frac{p_\sigma^2}{2} +\sum_{n=1}^{\infty}n\left(N_n^{(\sigma)}+\bar N_n^{(\sigma)}\right) -\frac{1}{12} \right]\,,
    \label{eq:BCFTClosedHamiltonian}
\end{equation}
the folded overlap takes the form $Z={}_L\!\langle\!\langle I_L|\mathrm{e}^{-L\mathcal{H}}|I_R\rangle\!\rangle_R$, where $L,R$ label the bra and ket boundary states at $s=0$ and $s=L$.

For a two-component folded interface doublet $\Phi$, with $J$ from eq.~\eqref{eq:ClosedChannelModeVectors}, the Euclidean matching condition following from eq.~\eqref{eq:ClosedChannelInterfaceAction} reads
\begin{equation}
    \partial_n \Phi = \mathrm{i}CJ\partial_y \Phi\,, \qquad (\mathbf{1}+CJ)a_n+(\mathbf{1}-CJ)\bar a_{-n} = 0\,,
    \label{eq:BCFTSingleInterfaceGluing}
\end{equation}
where $\partial_n$ denotes the outward normal derivative on the folded strip $s\in[0,L]$: at $s=0$ one has $\partial_n=-\partial_s$, giving $\partial_s\Phi_{12}=-\mathrm{i}CJ\partial_y\Phi_{12}$ for $\Phi_{12}=(\tilde\phi_1,\tilde\phi_2)^T$, whereas at $s=L$ one has $\partial_n=+\partial_s$, giving $\partial_s\Phi_{23}=+\mathrm{i}C^*J\partial_y\Phi_{23}$ for $\Phi_{23}=(\tilde\phi_2,\tilde\phi_3)^T$. For $C\neq\pm\mathrm{i}$, solving eq.~\eqref{eq:BCFTSingleInterfaceGluing} gives $a_n=R(C)\bar a_{-n}$ with the complex-orthogonal gluing matrix
\begin{equation}
    R(C) = \frac{1}{1+C^2}
    \begin{pmatrix}
        C^2-1&2C\\
        -2C&C^2-1
    \end{pmatrix}\,, \qquad R(C)^TR(C)=\mathbf{1}_2\,, \qquad \det R(C)=1\,,
    \label{eq:BCFTSingleGluingMatrix}
\end{equation}
having reciprocal eigenvalues $r_\pm(C)=(C\pm\mathrm{i})/(C\mp\mathrm{i})$. Embedding $R(C)$ and $R(C^*)$ into the three-boson basis yields the composite gluing matrices
\begin{align}
    \mathsf{R}_L(C) & =
    \begin{pmatrix}
        \dfrac{C^2-1}{C^2+1}&\dfrac{2C}{C^2+1}&0\\
        -\dfrac{2C}{C^2+1}&\dfrac{C^2-1}{C^2+1}&0\\
        0&0&1
    \end{pmatrix}\,, &
    \mathsf{R}_R(C^*) & =
    \begin{pmatrix}
        1&0&0\\
        0&\dfrac{C^{*2}-1}{C^{*2}+1}&\dfrac{2C^*}{C^{*2}+1}\\
        0&-\dfrac{2C^*}{C^{*2}+1}&\dfrac{C^{*2}-1}{C^{*2}+1}
    \end{pmatrix}\,.
    \label{eq:BCFTLeftGluingMatrix}
\end{align}
Using the dual bra matrix $\overline{\mathsf{R}}_L(C):=\mathsf{R}_L(C)^*=\mathsf{R}_L(C^*)$, which obeys $\overline{\mathsf{R}}_L(C)^\dagger\mathsf{R}_L(C)=\mathsf{R}_L(C)^T\mathsf{R}_L(C)=\mathbf{1}$, the oscillator overlap is governed by the relative gluing matrix
\begin{equation}
    \mathsf{M}(C):=\overline{\mathsf{R}}_L(C)^\dagger\mathsf{R}_R(C^*) = \mathsf{R}_L(C)^T\mathsf{R}_R(C^*)\,.
    \label{eq:BCFTRelativeGluingMatrix}
\end{equation}
Its basis-independent characteristic polynomial is
\begin{equation}
    \det(\lambda\mathbf{1}-\mathsf{M}) = (\lambda-1)\left[\lambda^2-2\frac{|C|^4-\Xi}{|1+C^2|^2}\lambda+1\right]\,.
    \label{eq:BCFTCharacteristicPolynomial}
\end{equation}
By eq.~\eqref{eq:ClosedChannelPhaseShift}, its eigenvalues are $\{1,\mathrm{e}^{2\mathrm{i}\Delta},\mathrm{e}^{-2\mathrm{i}\Delta}\}$, directly reproducing the open-channel spectrum $\mathrm{e}^{2\mathrm{i}kL}\in\{1,\mathrm{e}^{2\mathrm{i}\Delta},\mathrm{e}^{-2\mathrm{i}\Delta}\}$.

Writing $\mathbf{a}_n=(a_n^{(1)},a_n^{(2)},a_n^{(3)})^T$ and similarly $\bar{\mathbf{a}}_n$, the oscillator boundary states
\begin{equation}
    |I_R\rangle\!\rangle_{R,\emptyset} = \exp\!\left[\sum_{n=1}^{\infty}\mathbf{a}_{-n}^T\mathsf{R}_R(C^*)\bar{\mathbf{a}}_{-n}\right]|0_R\rangle\,, \qquad {}_{L,\emptyset}\!\langle\!\langle I_L| = \langle 0_L|\exp\!\left[\sum_{n=1}^{\infty}\bar{\mathbf{a}}_n^T\overline{\mathsf{R}}_L(C)^\dagger\mathbf{a}_n\right]
    \label{eq:BCFTBoundaryState}
\end{equation}
contract at level $n$ to
\begin{equation}
    Z_{\emptyset,n} = \frac{1}{\det(\mathbf{1}-q^n\mathsf{M})} = \frac{1}{(1-q^n) (1-\mathrm{e}^{2\mathrm{i}\Delta}q^n) (1-\mathrm{e}^{-2\mathrm{i}\Delta}q^n)}\,.
    \label{eq:BCFTOscillatorLevel}
\end{equation}
Here $q=\exp[-4\pi L/(\beta\hbar)]$ is the closed-channel nome, and the three factors match eq.~\eqref{eq:ClosedChannelFactoredMode} identically. For the zero-mode sector, the boundary states
\begin{align}
    {}_{0,L}\!\langle\!\langle I_L| & = \mathcal{N}_L\int_{\mathbb R^2}\mathrm{d} q_1\,\mathrm{d} q_2^{(L)}\,\langle q_1,q_2^{(L)},q_3 = 0| = 2\pi\mathcal{N}_L\langle p_1 = 0,p_2^{(L)} = 0,q_3 = 0|\,,
    \label{eq:BCFTLeftZeroModeState}\\
    |I_R\rangle\!\rangle_{0,R} & = \mathcal{N}_R\int_{\mathbb R^2}\mathrm{d} q_2^{(R)}\,\mathrm{d} q_3\,|q_1 = 0,q_2^{(R)},q_3\rangle = 2\pi\mathcal{N}_R |q_1 = 0,p_2^{(R)} = 0,p_3 = 0\rangle
    \label{eq:BCFTRightZeroModeState}
\end{align}
evolve under $\mathcal{H}_0=\frac{\pi}{\beta\hbar}(p_1^2+p_2^2+p_3^2)$ so that the fixed and relative coordinates integrate out, leaving the middle-segment translation $Z_{0,\mathrm{BCFT}}=\mathcal{N}_L\mathcal{N}_R\mathcal{V}_0$. Including the three Casimir factors $\exp[\pi L/(2\beta\hbar)]=q^{-1/8}$ gives
\begin{equation}
    Z_{\mathrm{BCFT}} = \mathcal{N}_L\mathcal{N}_R\mathcal{V}_0\,q^{-1/8} \prod_{n=1}^{\infty} \frac{1}{(1-q^n) (1-\mathrm{e}^{2\mathrm{i}\Delta}q^n) (1-\mathrm{e}^{-2\mathrm{i}\Delta}q^n)}\,.
    \label{eq:BCFTFullAmplitude}
\end{equation}
Matching eq.~\eqref{eq:BCFTFullAmplitude} against the Gaussian path integral~\eqref{eq:ClosedChannelRegulatedPartitionFunction} fixes the zero-mode normalization and its square-root branch,
\begin{equation}
    \mathcal{N}_L\mathcal{N}_R = \frac{\sqrt{(1+C^2)(1+C^{*2})}}{4\sqrt{\pi\hbar}}\,.
    \label{eq:BCFTNormalization}
\end{equation}

\paragraph{Regimes of the gluing matrix.}
In the unbroken regime ($\Xi>0$, $0<\Delta\le\pi/2$), the eigenvalues of $\mathsf{M}(C)$ lie on the unit circle and eq.~\eqref{eq:BCFTFullAmplitude} is strictly positive for $0<q<1$. In the broken regime ($\Xi<0$, $C\neq\pm\mathrm{i}$), the reciprocal eigenvalues become $\mathrm{e}^{\mp 2\eta}$, reproducing eq.~\eqref{eq:ClosedChannelBrokenAmplitude}; its geometric expansion converges for $q\mathrm{e}^{2\eta}<1$ and encounters simple poles at $\mathrm{e}^{2\eta}q^n=1$, matching eq.~\eqref{eq:ClosedChannelBrokenPoles}.

At a generic point of the critical surface $\Xi=0$, all three eigenvalues of $\mathsf{M}(C)$ coalesce to unity, yet $\mathsf{M}(C)$ becomes non-diagonalizable with a single length-three Jordan block, mirroring the open-channel exceptional-point coalescence~\cite{Heiss:2012dx}:
\begin{equation}
    \mathsf{M} = \mathbf{1}+\mathsf{N}\,, \qquad \mathsf{N}^3 = 0\,, \quad \mathsf{N}^2\neq 0\,, \qquad \operatorname{rank}\mathsf{N} = 2\,, \quad \operatorname{rank}\mathsf{N}^2 = 1\,.
    \label{eq:BCFTCriticalJordanForm}
\end{equation}
Despite this Jordan structure, $\det(\mathbf{1}-q^n\mathsf{M})^{-1}=(1-q^n)^{-3}$, and continuing eq.~\eqref{eq:BCFTNormalization} to $\Xi=0$ yields $Z_{0,\mathrm{BCFT}}^{\mathrm{reg}}=\mathcal{V}_0|C|^2/(4\sqrt{\pi\hbar})$, reproducing the regulated amplitude~\eqref{eq:ClosedChannelCriticalAmplitude}.

Finally, at the singular couplings $C=\pm\mathrm{i}$, $\mathbf{1}+CJ$ in eq.~\eqref{eq:BCFTSingleInterfaceGluing} is noninvertible and eq.~\eqref{eq:BCFTSingleGluingMatrix} breaks down. Introducing the chiral projectors $P_\pm=\frac{1}{2}(\mathbf{1}\mp\mathrm{i}J)$, eq.~\eqref{eq:BCFTSingleInterfaceGluing} splits into separate chiral constraints ($P_-a_n=P_+\bar a_{-n}=0$ for $C=\mathrm{i}$, and $P_+a_n=P_-\bar a_{-n}=0$ for $C=-\mathrm{i}$) that do not define squeezed boundary states of the form~\eqref{eq:BCFTBoundaryState}. Approaching $C\to\pm\mathrm{i}$ through $\Xi<0$ sends $\eta\to\infty$ so the shifted families $k=(n\pi\mp\mathrm{i}\eta)/L$ escape to complex infinity across the poles~\eqref{eq:ClosedChannelBrokenPoles}, confirming that direct evaluation~\eqref{eq:ClosedChannelSingularAmplitude} and the limit $C\to\pm\mathrm{i}$ represent inequivalent prescriptions.

\subsection{Modular \texorpdfstring{$\tilde\theta_1$}{theta1} identity across the four regimes}\label{sec:ThetaFunctionModularTransformation}

The open-channel spectrum at $d=L$ combines one unshifted free-boson tower with two oppositely shifted towers, linking directly to the closed channel through the Jacobi $\theta_1$ function. Applying the Jacobi triple-product identity to the series representation of $\theta_1(a\tau+b|\tau)$ gives
\begin{align}
    \theta_1(a\tau+b|\tau) & = -\mathrm{i}\mathrm{e}^{\pi\mathrm{i}\tau/4}\mathrm{e}^{\pi\mathrm{i}(a\tau+b)}\left(1-\mathrm{e}^{-2\pi\mathrm{i}(a\tau+b)}\right)\notag\\
    & \quad\times\prod_{n=1}^{\infty}\left(1-\mathrm{e}^{2\pi\mathrm{i}(a\tau+b)}\mathrm{e}^{2\pi\mathrm{i}\tau n}\right)\left(1-\mathrm{e}^{-2\pi\mathrm{i}(a\tau+b)}\mathrm{e}^{2\pi\mathrm{i}\tau n}\right)\left(1-\mathrm{e}^{2\pi\mathrm{i}\tau n}\right)\,.
    \label{eq:ThetaTripleProduct}
\end{align}
We define the modified function with explicit characteristic prefactor $(a,b)$ by
\begin{align}
    \tilde{\theta}_1(a\tau+b|\tau) := {} & \mathrm{i}\mathrm{e}^{\pi\mathrm{i}a^2\tau+\pi\mathrm{i}ab}\theta_1(a\tau+b|\tau) \notag \\
    = {} & -\mathrm{e}^{\pi\mathrm{i}\left(a^2-a+\frac{1}{4}\right)\tau}\mathrm{e}^{\pi\mathrm{i}b(a-1)}\left(1-\mathrm{e}^{2\pi\mathrm{i}\tau a}\mathrm{e}^{2\pi\mathrm{i}b}\right) \notag \\
    & \times \prod_{n=1}^{\infty}\left(1-\mathrm{e}^{2\pi\mathrm{i}\tau(n+a)}\mathrm{e}^{2\pi\mathrm{i}b}\right)\left(1-\mathrm{e}^{2\pi\mathrm{i}\tau(n-a)}\mathrm{e}^{-2\pi\mathrm{i}b}\right)\left(1-\mathrm{e}^{2\pi\mathrm{i}\tau n}\right)\,.
    \label{eq:ModifiedThetaProduct}
\end{align}
Using the standard modular transformation $\theta_1(z/\tau|-1/\tau)=-\mathrm{i}(-\mathrm{i}\tau)^{1/2}\mathrm{e}^{\pi\mathrm{i}z^2/\tau}\theta_1(z|\tau)$ with the principal square-root branch yields
\begin{equation}
    -(-\mathrm{i}\tau)^{-1/2}\tilde{\theta}_1\!\left(-\frac{a}{\tau}+b\middle|-\frac{1}{\tau}\right) = \mathrm{i}\tilde{\theta}_1(b\tau-a|\tau)\,.
    \label{eq:ModifiedThetaModularTransformation}
\end{equation}

\paragraph{Unbroken real-spectrum regime.}
Setting $a=\Delta/\pi$, $b=0$, and $\tau=\mathrm{i}2L/(\beta\hbar)$ converts the left-hand side of eq.~\eqref{eq:ModifiedThetaModularTransformation} into the open-channel oscillator product,
\begin{align}
    & -\log \left[-\left(\frac{2L}{\beta\hbar}\right)^{-1/2}\tilde{\theta}_1\!\left(\frac{\Delta}{\pi}\mathrm{i}\frac{\beta\hbar}{2L}\middle|\mathrm{i}\frac{\beta\hbar}{2L}\right)\right] \notag \\
    = {} & \frac{1}{2}\log \frac{2L}{\beta\hbar}+\frac{\pi\beta\hbar}{2L}\left[\left(\frac{\Delta}{\pi}\right)^2-\frac{\Delta}{\pi}+\frac{1}{4}\right] -\sum_{n=1}^{\infty}\log \left(1-\mathrm{e}^{-\frac{\pi\beta\hbar}{L}n}\right) \notag \\
    & - \sum_{n=0}^{\infty}\log \left(1-\mathrm{e}^{-\frac{\pi\beta\hbar}{L}\left(n+\frac{\Delta}{\pi}\right)}\right) - \sum_{n=0}^{\infty}\log \left(1-\mathrm{e}^{-\frac{\pi\beta\hbar}{L}\left(n+1-\frac{\Delta}{\pi}\right)}\right)\,,
    \label{eq:ThetaOpenChannelLog}
\end{align}
while the right-hand side becomes the closed-channel product,
\begin{align}
    \mathrm{i}\tilde{\theta}_1\!\left(-\frac{\Delta}{\pi}\middle|\mathrm{i}\frac{2L}{\beta\hbar}\right) & = 2\sin\Delta\,\mathrm{e}^{-\frac{\pi L}{2\beta\hbar}}\prod_{n=1}^{\infty}\left(1-\mathrm{e}^{-\frac{4\pi nL}{\beta\hbar}}\right) \notag\\
    & \quad\times \prod_{n=1}^{\infty}\left[1-2\cos(2\Delta)\mathrm{e}^{-\frac{4\pi nL}{\beta\hbar}}+\mathrm{e}^{-\frac{8\pi nL}{\beta\hbar}}\right]\,.
    \label{eq:ThetaClosedChannelProduct}
\end{align}
Multiplying the inverse of the left-hand side by the zero-mode prefactor $Z_0/\sqrt{2L/(\beta\hbar)}=\mathcal{V}_0\sqrt{\Xi/(4\pi\hbar)}$ removes the explicit $\frac{1}{2}\log[2L/(\beta\hbar)]$ term; using $\sin\Delta=\sqrt{\Xi/|1+C^2|^2}$ then equates the open-channel thermal partition function to the closed-channel amplitude~\eqref{eq:ClosedChannelRegulatedPartitionFunction}, including the exact coupling-dependent prefactor.

\paragraph{Broken, critical, and singular regimes.}
For $\Xi<0$ ($C\neq\pm\mathrm{i}$), substituting $\Delta=\mathrm{i}\eta$ into eq.~\eqref{eq:ThetaClosedChannelProduct} gives
\begin{align}
    \mathrm{i}\tilde{\theta}_1\!\left(-\mathrm{i}\frac{\eta}{\pi}\middle|\mathrm{i}\frac{2L}{\beta\hbar}\right) & = 2\mathrm{i}\sinh\eta\,\mathrm{e}^{-\frac{\pi L}{2\beta\hbar}}\prod_{n=1}^{\infty}\left(1-\mathrm{e}^{-\frac{4\pi nL}{\beta\hbar}}\right) \notag\\
    & \quad\times \prod_{n=1}^{\infty}\left(1-\mathrm{e}^{2\eta}\mathrm{e}^{-\frac{4\pi nL}{\beta\hbar}}\right)\left(1-\mathrm{e}^{-2\eta}\mathrm{e}^{-\frac{4\pi nL}{\beta\hbar}}\right)\,.
    \label{eq:ThetaBrokenChannelProduct}
\end{align}
The zeros of $\theta_1(-\mathrm{i}\eta/\pi|\mathrm{i}2L/(\beta\hbar))$ occur at
\begin{equation}
    \eta = \frac{2\pi nL}{\beta\hbar}\,,\qquad n = 1,2,\ldots\,,
    \label{eq:ThetaBrokenPoles}
\end{equation}
producing the exact pole sequence of both the open-channel imaginary mode and the closed-channel amplitude~\eqref{eq:ClosedChannelBrokenPoles}. For $q\mathrm{e}^{2\eta}<1$, the inverse of eq.~\eqref{eq:ThetaBrokenChannelProduct} expands as a convergent boundary-state overlap, while beyond that domain it provides the meromorphic continuation between successive poles.

On the critical surface $\Xi=0$ ($\Delta\to 0$), oddness of $\theta_1$ gives
\begin{equation}
    \theta_1\!\left(-\frac{\Delta}{\pi}\middle|\mathrm{i}\frac{2L}{\beta\hbar}\right) = -\frac{\Delta}{\pi}\theta_1'\!\left(0\middle|\mathrm{i}\frac{2L}{\beta\hbar}\right)+\mathcal{O}(\Delta^3)\,,\qquad \theta_1'(0|\tau) = 2\pi\eta_D(\tau)^3\,,
    \label{eq:ThetaCriticalExpansion}
\end{equation}
where $\eta_D(\tau)=\mathrm{e}^{\pi\mathrm{i}\tau/12}\prod_{m=1}^\infty(1-\mathrm{e}^{2\pi\mathrm{i}m\tau})$ denotes the Dedekind eta function (distinguished by the subscript from the broken-phase rapidity $\eta$). The linear zero in $\Delta$ cancels against $\sqrt{\Xi}\sim|C|^2\Delta$ in the zero-mode prefactor, smoothly reproducing the triply degenerate limiting amplitude~\eqref{eq:ClosedChannelCriticalAmplitude}. Finally, approaching $C=\pm\mathrm{i}$ through $\Xi<0$ sends $\eta\to\infty$ across the infinite pole sequence~\eqref{eq:ThetaBrokenPoles}, confirming from the modular viewpoint that no path-independent limit connects the broken amplitude to the direct singular prescription~\eqref{eq:ClosedChannelSingularAmplitude}. Structurally, the $\tilde\theta_1$ product exhibits the double-interface oscillator spectrum as one unshifted free-boson tower combined with one single-interface-type shifted pair: at $\Xi=0$ the shifted pair merges with the unshifted tower to form $\eta_D(\tau)^{-3}$, whereas at $C=\pm\mathrm{i}$ it decouples to complex infinity leaving only $\eta_D(\tau)^{-1}$ at finite energy.

\section{Discussion and outlook}\label{sec:Discussion}

In this paper we have extended the derivative-coupled free-scalar interface of Part~I~\cite{Deng:2026part1} to general real double-interface geometries, equal-length multi-interface chains, and non-Hermitian $\mathcal{PT}$-symmetric double-interface models. Taken together, our results clarify both the infrared mechanism governing additivity of the defect entropy and the minimal setting in which genuine non-Hermitian $\mathcal{PT}$-symmetric dynamics emerges in this class of theories.

\paragraph{Zero-mode inertia, multi-interface additivity, and Euclidean prescriptions.}
Every interior segment bounded by two derivative interfaces hosts a constant flat direction whose noncompact integration causes unprimed thermal traces to diverge. On three segments of arbitrary lengths (section~\ref{sec:TwoDerivativeInterfaces}), this static mode pairs symplectically with a linear-slope partner to form a decoupled canonical free particle, explaining why the oscillator spectrum and the zero sector are separately nonadditive yet combine additively once a common infrared volume regulator $\mathcal{V}_0$ is imposed. The same cancellation generalizes to equal-length chains of $\mathcal{N}$ real interfaces through a polynomial recursion and parity-dependent zero sectors, extending continuously across vanishing internal couplings by zero--soft mode recombination (section~\ref{sec:MultiInterfaceExtension}). In the Euclidean Dirichlet-to-Neumann reduction (section~\ref{sec:EuclideanDtNZeroSector}), the $\mathcal{O}(\omega)$ derivative couplings vanish at $\omega=0$ yet mix at $\mathcal{O}(\omega^2)$ with the soft middle-segment mode, explaining why the static evaluation and adiabatic positive-frequency limit fail to commute. At short separation $d\to 0$, the logarithmic divergence of the positive-spectrum constant tracks the collapse of the separated three-segment reference norm; although the canonical zero-mode ratio cancels this logarithm in the high-temperature finite part, defining a genuine fused two-field interface still requires a microscopic ultraviolet renormalization prescription~\cite{Bachas:2007td,Konechny:2015qla}.

\paragraph{Non-Hermitian $\mathcal{PT}$-symmetric interfaces and open--closed duality.}
A single complex $(g,g^*)$ interface cannot sustain genuine non-Hermitian dynamics (appendix~\ref{sec:SingleInterface}), making the parity-symmetric double interface with conjugate couplings $(C,C^*)$ the minimal $\mathcal{PT}$-symmetric realization. For general aspect ratios $\rho=d/L$, the secular function $F_\rho(z)$ separates commensurate rational geometries (finitely many periodic momentum towers) from irrational geometries with quasiperiodic spectra. On the solvable locus $d=L$ (section~\ref{sec:OpenChannelSpectrumLattice}), the complex coupling plane splits into four regimes (figure~\ref{fig:PTPhaseDiagram}): an unbroken real-spectrum phase, a broken complex-conjugate phase governed by meromorphic continuation with simple poles, a critical exceptional hyperbola hosting higher-order Jordan chains, and isolated singular points where two mode towers escape logarithmically to complex infinity as the spatial cutoff is removed. The $\mathcal{PT}$-symmetric spatial lattice resolves the $\mathcal{O}(N^{-1})$ shift of the critical surface, the near-critical cubic unfolding of nonzero triplets, and biorthogonal phase-space completeness. In the closed channel at $d=L$ (section~\ref{sec:ClosedChannelFormulations}), the Gaussian path integral, folded boundary states, and modified Jacobi modular identity agree across the unbroken, broken (away from poles), and critical regimes, matching the real-contour convergence bound~\eqref{eq:ClosedChannelRealContourCondition}, the critical Jordan gluing matrix~\eqref{eq:BCFTCriticalJordanForm}, and the pole sequence obstructing a path-independent singular limit.

\paragraph{Outlook.}
Several natural directions merit further investigation. First, it would be valuable to test whether canonical zero-mode additivity extends to unequal-length real chains with $\mathcal{N}\ge 3$, and to develop a closed-channel boundary-state formulation for $\rho=d/L\neq 1$ where three-tower factorization breaks down. Second, constructing the positive pseudo-Hermitian ($\mathcal{CPT}$) metric operator~\cite{Bender:2007nj,Mostafazadeh:2001nr} explicitly on the lattice in the unbroken phase $\Xi>0$ and examining its continuum locality would clarify the Hilbert-space interpretation. Third, extending the regional entanglement diagnostics of Part~I~\cite{Deng:2026part1} to multi-interface and biorthogonal $\mathcal{PT}$-symmetric ground states near $\Xi=0$ offers a concrete testbed for non-Hermitian entanglement scaling~\cite{Ashida:2020dkc}. Finally, comparing the zero-mode inertia, contact singularity, and complex-coupling phases against defect free-energy constraints and double-brane holographic AdS/ICFT constructions~\cite{Takayanagi:2011zk,Nishioka:2021uef,Baig:2022cnb,Casini:2023kyj,Afxonidis:2024gne} could illuminate their bulk gravitational realization.

\appendix

\section{Double-interface positive-spectrum derivations and lattice checks}
\label{app:TwoInterfaceDerivation}

\subsection{Variation, symplectic orthogonality, and canonical zero sector}
\label{app:TwoInterfaceZeroMode}

This appendix supplies detailed derivations for section~\ref{sec:TwoDerivativeInterfaces} in the centered coordinates~\eqref{eq:TwoInterfaceIntervals}, with one-sided interface limits $-\frac{d}{2}\mp 0$ and $\frac{d}{2}\mp 0$.

\paragraph{Variation and symplectic conservation.}
Starting from the real-time action~\eqref{eq:TwoInterfaceActions} with outer Dirichlet variations $\delta\phi_1\!\left(t,-\frac{d}{2}-L_L\right)=\delta\phi_3\!\left(t,\frac{d}{2}+L_R\right)=0$, spatial integration by parts of the bulk kinetic terms yields
\begin{align}
    \delta S_{\mathrm{bulk}}={}& \sum_{a=1}^{3}\int\!\mathrm{d}t\int_{I_a}\!\mathrm{d}x\, \left(-\partial_t^2\phi_a+\partial_x^2\phi_a\right) \delta\phi_a \notag\\
    &+\int\!\mathrm{d}t\, \left[-\phi_1'\!\left(-\frac{d}{2}-0\right)\delta\phi_1\!\left(-\frac{d}{2}-0\right)+\phi_2'\!\left(-\frac{d}{2}+0\right)\delta\phi_2\!\left(-\frac{d}{2}+0\right)\right] \notag\\
    &+\int\!\mathrm{d}t\, \left[-\phi_2'\!\left(\frac{d}{2}-0\right)\delta\phi_2\!\left(\frac{d}{2}-0\right)+\phi_3'\!\left(\frac{d}{2}+0\right)\delta\phi_3\!\left(\frac{d}{2}+0\right)\right]\,,
    \label{eq:AppTwoInterfaceBulkVariation}
\end{align}
while time integration by parts of the two interface terms gives
\begin{align}
    \delta S_{D_1} &=\int\!\mathrm{d}t\,C_1 \left[\delta\phi_1\!\left(-\frac{d}{2}-0\right)\dot\phi_2\!\left(-\frac{d}{2}+0\right)- \dot\phi_1\!\left(-\frac{d}{2}-0\right)\delta\phi_2\!\left(-\frac{d}{2}+0\right)\right]\,, \label{eq:AppTwoInterfaceDefectVariationLeft}\\
    \delta S_{D_2} &=\int\!\mathrm{d}t\,C_2 \left[\delta\phi_2\!\left(\frac{d}{2}-0\right)\dot\phi_3\!\left(\frac{d}{2}+0\right)- \dot\phi_2\!\left(\frac{d}{2}-0\right)\delta\phi_3\!\left(\frac{d}{2}+0\right)\right]\,.
    \label{eq:AppTwoInterfaceDefectVariationRight}
\end{align}
Collecting the coefficients of the four independent one-sided variations reproduces eqs.~\eqref{eq:TwoInterfaceMatchingLeft}--\eqref{eq:TwoInterfaceMatchingRight}.

The temporal boundary term of $\delta S$ defines the presymplectic potential
\begin{equation}
    \Theta_t=\sum_{a=1}^{3}\int_{I_a}\!\mathrm{d}x\, \dot\phi_a\,\delta\phi_a +C_1\phi_1\!\left(-\frac{d}{2}-0\right)\delta\phi_2\!\left(-\frac{d}{2}+0\right) +C_2\phi_2\!\left(\frac{d}{2}-0\right)\delta\phi_3\!\left(\frac{d}{2}+0\right)\,,
    \label{eq:AppTwoInterfaceSymplecticPotential}
\end{equation}
whose exterior derivative is the symplectic form $\Omega_t=\delta\Theta_t$ in eq.~\eqref{eq:TwoInterfaceSymplecticMain}. Differentiating the bulk part on shell gives interface fluxes at $x=-\frac{d}{2}$,
\begin{align}
    \left.\frac{\mathrm{d}\Omega_{\mathrm{bulk}}}{\mathrm{d}t} \right|_{x=-d/2} &= C_1\,\partial_t\delta\phi_2\!\left(-\frac{d}{2}+0\right)\wedge\delta\phi_1\!\left(-\frac{d}{2}-0\right) \notag\\
    &\quad - C_1\,\partial_t\delta\phi_1\!\left(-\frac{d}{2}-0\right)\wedge\delta\phi_2\!\left(-\frac{d}{2}+0\right)\,,
    \label{eq:AppTwoInterfaceBulkFluxLeft}
\end{align}
which cancel identically against $\frac{\mathrm{d}}{\mathrm{d}t}\bigl[C_1\delta\phi_1\bigl(-\tfrac{d}{2}-0\bigr)\wedge\delta\phi_2\bigl(-\tfrac{d}{2}+0\bigr)\bigr]$, and analogously at $x=\frac{d}{2}$. Since the outer Dirichlet fluxes vanish, $\mathrm{d}\Omega_t/\mathrm{d}t=0$.

\paragraph{Elimination of the matching system.}
For harmonic modes $\phi_a(t,x)=\mathrm{e}^{-\mathrm{i}kt}f_a(x)$ ($k>0$) with the ansatz~\eqref{eq:TwoInterfaceModeAnsatz}, substituting the one-sided endpoint values into eqs.~\eqref{eq:TwoInterfaceMatchingLeft}--\eqref{eq:TwoInterfaceMatchingRight} yields the matrix equation $M(k)(A,B,D,E)^T=0$ in eq.~\eqref{eq:TwoInterfaceMatchingMatrixMain}, whose determinant is $\det M(k)=F_C(k)$. For $C_1C_2\neq 0$, eliminating $B=(\mathrm{i}c_L/C_1)A$ and $D=-\mathrm{i}C_1s_LA$ leaves
\begin{equation}
    \left(\frac{c_Ls_d}{C_1}+C_1s_Lc_d\right)A-C_2s_RE=0\,, \qquad
    C_2\left(C_1s_Ls_d-\frac{c_Lc_d}{C_1}\right)A-c_RE=0\,,
    \label{eq:AppTwoInterfaceReducedEquations}
\end{equation}
whose compatibility condition reproduces eq.~\eqref{eq:TwoInterfaceSecular} and extends polynomially to $C_1=0$ or $C_2=0$:
\begin{equation*}
    \left.F_C\right|_{C_1=0}=c_L\bigl(C_2^2c_ds_R+s_dc_R\bigr)\,, \quad
    \left.F_C\right|_{C_2=0}=c_R\bigl(C_1^2c_ds_L+s_dc_L\bigr)\,, \quad
    \left.F_C\right|_{C_1=C_2=0}=s_dc_Lc_R\,.
\end{equation*}

\paragraph{Symplectic orthogonality and canonical inertia of the zero sector.}
Let $\Phi^{[0]}=(0,1,0)$ denote the unit static configuration~\eqref{eq:TwoInterfaceZeroMode} and let
\begin{equation}
    \Phi^{[1]}(t,x)=\left(C_1\!\left(x+\frac{d}{2}+L_L\right),\,t,\,C_2\!\left(x-\frac{d}{2}-L_R\right)\right)
    \label{eq:AppTwoInterfaceGeneralizedZeroPartner}
\end{equation}
be its unit-velocity generalized partner from eq.~\eqref{eq:TwoInterfaceFullZeroChain}, satisfying $\partial_t\Phi^{[1]}=\Phi^{[0]}$. On any positive-frequency normal mode $\Psi_k(t,x)=\mathrm{e}^{-\mathrm{i}kt}(f_1,f_2,f_3)$ ($k>0$), evaluating the symplectic pairing $\Omega_t(\Phi^{[0]},\Psi_k)$ using $f_2=-f_2''/k^2$ and eqs.~\eqref{eq:TwoInterfaceMatchingLeft}--\eqref{eq:TwoInterfaceMatchingRight} yields
\begin{align}
    \Omega_t(\Phi^{[0]},\Psi_k)
    &=-\int_{-d/2}^{d/2}\!\mathrm{d}x\,\dot\Psi_{k,2}
    -C_1\Psi_{k,1}\!\left(-\frac{d}{2}-0\right)+C_2\Psi_{k,3}\!\left(\frac{d}{2}+0\right) \notag\\
    &=-\frac{\mathrm{i}}{k}\left[\Psi_{k,2}'\!\left(\frac{d}{2}-0\right)-\Psi_{k,2}'\!\left(-\frac{d}{2}+0\right)\right] \notag\\
    &\quad -C_1\Psi_{k,1}\!\left(-\frac{d}{2}-0\right)+C_2\Psi_{k,3}\!\left(\frac{d}{2}+0\right) = 0\,.
    \label{eq:AppTwoInterfaceZeroOrthogonality}
\end{align}
Since $\Omega_t$ is conserved under time translation $t\mapsto t+\tau$, while $\Phi^{[1]}(t+\tau)=\Phi^{[1]}(t)+\tau\,\Phi^{[0]}$ and $\Psi_k(t+\tau)=\mathrm{e}^{-\mathrm{i}k\tau}\Psi_k(t)$, combining conservation of $\Omega_t$ with eq.~\eqref{eq:AppTwoInterfaceZeroOrthogonality} gives $\Omega_t(\Phi^{[1]},\Psi_k)=\mathrm{e}^{-\mathrm{i}k\tau}\Omega_t(\Phi^{[1]},\Psi_k)$ for all $\tau\in\mathbb{R}$. Hence $\Omega_t(\Phi^{[1]},\Psi_k)=0$ for every $k>0$, proving that the two-dimensional zero-frequency chain~\eqref{eq:TwoInterfaceFullZeroChain} is symplectically orthogonal to all positive-frequency oscillators for arbitrary $(L_L,d,L_R)$.

Evaluating $\Omega_t(\Phi^{[1]},\Phi^{[0]})$ directly gives the canonical inertia
\begin{equation}
    M_0 = \Omega_t(\Phi^{[1]},\Phi^{[0]}) = \int_{-d/2}^{d/2}\!\mathrm{d}x + C_1^2L_L + C_2^2L_R = d+C_1^2L_L+C_2^2L_R = A_C\,,
    \label{eq:AppTwoInterfaceCanonicalZeroInertia}
\end{equation}
which coincides with twice the bulk energy of $\Phi^{[1]}$ and reduces to $M_0|_{C=0}=d$ in the decoupled theory. Note that the static direction $f_{\mathrm{z}}$ alone does not define a decoupled Hamiltonian factor $\mathcal{H}_{\mathrm{zero}}\otimes\mathcal{H}_+$: a naive time-dependent shift $\phi_2=b(t)+\psi_2$ without the accompanying outer slopes of $\Phi^{[1]}$ leaves endpoint cross terms $\int\!\mathrm{d}t\,\bigl[C_1\psi_1\bigl(-\tfrac{d}{2}-0\bigr)\dot b + C_2 b\,\dot\psi_3\bigl(\tfrac{d}{2}+0\bigr)\bigr]$, and only the full chain~\eqref{eq:TwoInterfaceFullZeroChain} diagonalizes the symplectic form. Adding a common local pinning potential $\frac{1}{2}\varepsilon^2 q_0^2$ to the canonical zero mode gives oscillator frequencies $\omega_{C,\varepsilon}=\varepsilon/\sqrt{A_C}$ and $\omega_{0,\varepsilon}=\varepsilon/\sqrt{d}$, so at fixed $\beta$,
\begin{equation}
    \lim_{\varepsilon\to 0^+} \frac{Z_{C,\varepsilon}^{\mathrm{local}}} {Z_{0,\varepsilon}^{\mathrm{local}}} =\sqrt{\frac{A_C}{d}}\,,
    \label{eq:AppTwoInterfaceLocalLiftLimit}
\end{equation}
matching eq.~\eqref{eq:TwoInterfaceZeroRatioAdditivity} and contrasting with the strict static rank-one lift~\eqref{eq:EuclideanDtNExactZeroRatio}.

\subsection{Relative zeta determinant and Mellin finite constant}
\label{app:TwoInterfaceThermalMellin}

For the fixed matching-determinant normalization~\eqref{eq:TwoInterfaceMatchingMatrixMain}, setting $k=\mathrm{i}\kappa$ ($\kappa>0$) gives $F_0(\mathrm{i}\kappa)=\mathrm{i}\sinh(\kappa d)\cosh(\kappa L_L)\cosh(\kappa L_R)$ and the strictly positive ratio~\eqref{eq:TwoInterfaceImaginaryRatioMain},
\begin{equation}
    \frac{F_C(\mathrm{i}\kappa)}{F_0(\mathrm{i}\kappa)} =1+C_1^2C_2^2 \tanh(\kappa L_L)\tanh(\kappa L_R) +\coth(\kappa d) \left[C_1^2\tanh(\kappa L_L) +C_2^2\tanh(\kappa L_R)\right]\,,
    \label{eq:AppTwoInterfaceImaginaryRatio}
\end{equation}
with $\lim_{\kappa\to\infty}F_C(\mathrm{i}\kappa)/F_0(\mathrm{i}\kappa)=H_{\mathrm{UV}}=(1+C_1^2)(1+C_2^2)$ up to exponentially small corrections $\mathcal{O}(\mathrm{e}^{-2\ell_{\min}\kappa})$, where $\ell_{\min}:=\min\{L_L,d,L_R\}$. Factoring the common simple zero at $k=0$ defines $\widetilde F_X(k)=F_X(k)/k$ with $\widetilde F_C(0)/\widetilde F_0(0)=A_C/d$, and the normalized ratio
\begin{equation}
    G(k):=\frac{d}{A_C}\frac{\widetilde F_C(k)}{\widetilde F_0(k)} = \prod_{n>0}\frac{1-k^2/k_{n,C}^2}{1-k^2/k_{n,0}^2}
    \label{eq:AppTwoInterfaceNormalizedSecularRatio}
\end{equation}
satisfies $G(0)=1$, $G(\mathrm{i}\infty)=dH_{\mathrm{UV}}/A_C$, and $G(\mathrm{i}\kappa)>0$ for all $\kappa\ge 0$.

\paragraph{Contour representation of $\Delta\zeta(s)$.}
Let $\lambda=k^2$ and truncate the Hadamard product at $N$ positive roots,
\begin{equation*}
    \mathcal G_N(\lambda):=\prod_{n=1}^{N}\frac{1-\lambda/k_{n,C}^2}{1-\lambda/k_{n,0}^2}\,, \qquad \Delta\zeta_N(s):=\sum_{n=1}^{N}\left(k_{n,C}^{-2s}-k_{n,0}^{-2s}\right)\,.
\end{equation*}
Taking the branch of $\lambda^{-s}$ cut along the negative real axis and integrating around a positively oriented contour $\Gamma_N$ enclosing the positive zeros and poles of $\mathcal G_N$ (but not the origin) gives
\begin{equation*}
    \Delta\zeta_N(s)=\frac{1}{2\pi\mathrm{i}}\int_{\Gamma_N}\!\mathrm{d}\lambda\,\lambda^{-s}\frac{\mathrm{d}}{\mathrm{d}\lambda}\log\mathcal G_N(\lambda)\,.
\end{equation*}
Because $\partial_\lambda\log\mathcal G_N(\lambda)=\mathcal{O}(\lambda^{-2})$ at infinity and $\mathcal G_N(0)=1$, both the outer arc and the small circle around the origin vanish in the strip $-1<\operatorname{Re} s<1$. Deforming $\Gamma_N$ onto the two banks of the negative real axis via $(-r\pm\mathrm{i}0)^{-s}=\mathrm{e}^{\mp\mathrm{i}\pi s}r^{-s}$ and setting $r=\kappa^2$ yields
\begin{equation*}
    \Delta\zeta_N(s)=\frac{\sin(\pi s)}{\pi}\int_0^\infty\!\mathrm{d}\kappa\,\kappa^{-2s}\frac{\mathrm{d}}{\mathrm{d}\kappa}\log\mathcal G_N(-\kappa^2)\,.
\end{equation*}
As $N\to\infty$, the common one-dimensional Weyl asymptotics $k_{n,X}\gtrsim n$ guarantee convergence of the spectral sum for $\operatorname{Re} s>1/2$ and provide uniform integrable bounds on $\partial_\kappa\log\mathcal G_N(-\kappa^2)$ in the overlap strip $1/2<\operatorname{Re} s<1$, while the limiting derivative satisfies
\begin{equation*}
    \partial_\kappa\log G(\mathrm{i}\kappa)=
    \begin{cases}
        \mathcal{O}(\kappa)\,, & \kappa\to 0\,, \\
        \mathcal{O}(\mathrm{e}^{-2\ell_{\min}\kappa})\,, & \kappa\to\infty\,.
    \end{cases}
\end{equation*}
Passing to the limit $N\to\infty$ therefore gives
\begin{equation}
    \Delta\zeta(s) =\frac{\sin(\pi s)}{\pi} \int_0^{\infty}\!\mathrm{d}\kappa\, \kappa^{-2s}\frac{\mathrm{d}}{\mathrm{d}\kappa} \log G(\mathrm{i}\kappa)\,,
    \label{eq:AppTwoInterfaceRelativeZetaContour}
\end{equation}
which continues analytically throughout $\operatorname{Re} s<1$. Expanding $\sin(\pi s)/\pi=s+\mathcal{O}(s^3)$ at $s=0$ yields $\Delta\zeta(0)=0$ together with
\begin{equation}
    \Delta\zeta'(0)=\int_0^\infty\!\mathrm{d}\kappa\,\partial_\kappa\log G(\mathrm{i}\kappa)=\log\frac{dH_{\mathrm{UV}}}{A_C}\,, \qquad
    \operatorname{Det}_{\mathrm{red}}=\exp\!\bigl[-\Delta\zeta'(0)\bigr]=\frac{A_C}{dH_{\mathrm{UV}}}\,.
    \label{eq:AppTwoInterfaceRelativeDeterminantRatio}
\end{equation}

\paragraph{Mellin extraction of $\Delta s_2^{(+)}$.}
Defining $\Delta\widehat\zeta(s):=\sum_{n>0}(k_{n,C}^{-s}-k_{n,0}^{-s})=\Delta\zeta(s/2)$, the Bose-product Mellin representation~\cite{Elizalde:1994gf} of eq.~\eqref{eq:TwoInterfaceRelativeThermalRatio} becomes
\begin{equation}
    \log\mathcal Z_{\mathrm{red}}(\beta;C_1,C_2) =-\frac{\beta\hbar}{2}\Delta\widehat\zeta(-1) +\frac{1}{2\pi\mathrm{i}} \int_{c-\mathrm{i}\infty}^{c+\mathrm{i}\infty}\!\mathrm{d}s\, \Gamma(s)\zeta_{\mathrm R}(s+1) (\beta\hbar)^{-s}\Delta\widehat\zeta(s)\,, \qquad c>1\,.
    \label{eq:AppTwoInterfaceThermalMellin}
\end{equation}
Near $s=0$, one has $\Gamma(s)\zeta_{\mathrm R}(s+1)=s^{-2}+\mathcal{O}(1)$ and $(\beta\hbar)^{-s}\Delta\widehat\zeta(s)=\Delta\widehat\zeta(0)+s[\Delta\widehat\zeta'(0)-\Delta\widehat\zeta(0)\log(\beta\hbar)]+\mathcal{O}(s^2)$. Because $\Delta\widehat\zeta(0)=\Delta\zeta(0)=0$, the relative $\log(\beta\hbar)$ term vanishes identically, and the residue at $s=0$ gives the pure $\beta^0$ finite term
\begin{equation}
    \Delta s_2^{(+)} =\Delta\widehat\zeta'(0) =\frac{1}{2}\Delta\zeta'(0) =-\frac{1}{2}\log\operatorname{Det}_{\mathrm{red}} =\frac{1}{2}\log\frac{d(1+C_1^2)(1+C_2^2)}{d+C_1^2L_L+C_2^2L_R}\,,
    \label{eq:AppTwoInterfaceRelativeFinitePart}
\end{equation}
reproducing eq.~\eqref{eq:TwoInterfaceRelativeFinitePart}.

\subsection{Asymptotic limits and lattice verification}
\label{app:TwoInterfaceValidation}

Using $\coth(\kappa d)=(1+\mathrm{e}^{-2\kappa d})/(1-\mathrm{e}^{-2\kappa d})$ in eq.~\eqref{eq:AppTwoInterfaceImaginaryRatio} with $a_1(\kappa)=C_1^2\tanh(\kappa L_L)$, $a_2(\kappa)=C_2^2\tanh(\kappa L_R)$, and $\rho_i(\kappa)=(1-a_i)/(1+a_i)$ directly establishes the multiple-reflection factorization~\eqref{eq:TwoInterfaceMultipleReflectionMain}, whose finite-$\beta$ correction at the lowest Matsubara scale $\kappa_1=2\pi/(\beta\hbar)$ is $\mathcal{O}(\exp[-4\pi d/(\beta\hbar)])$. Meanwhile, expanding $s_{\mathrm{int}}=-\frac{1}{2}\log(1+B_C/d)$ with $B_C=C_1^2L_L+C_2^2L_R$ gives the algebraic large-$d$ series~\eqref{eq:TwoInterfaceLargeDistance} and the logarithmic short-distance behavior
\begin{equation}
    \Delta s_2^{(+)}=\frac{1}{2}\log d+\frac{1}{2}\log\frac{(1+C_1^2)(1+C_2^2)}{B_C}-\frac{d}{2B_C}+\mathcal{O}(d^2)\,, \qquad d\to 0\,.
    \label{eq:AppTwoInterfaceContactExpansion}
\end{equation}

As an independent discretization check of the continuum spectrum and zero-mode structure, we compare the continuum positive roots $k_{n,C}$ against two coordinate-space spatial lattice prescriptions (full-cell and half-cell endpoint quadratures, as in Part~I~\cite{Deng:2026part1}) on three generic parameter sets:
\begin{equation*}
    \begin{array}{c|ccccc}
        \text{set} & L_L & d & L_R & C_1 & C_2 \\ \hline
        \text{A} & 1.1 & 0.8 & 1.4 & 0.7 & 1.3 \\
        \text{B} & 1.0 & 3.0 & 0.6 & 1.0 & 0.4 \\
        \text{C} & 0.9 & 0.2 & 1.2 & 2.0 & 0.8
    \end{array}
\end{equation*}
Table~\ref{tab:TwoInterfaceValidation} summarizes the agreement of the truncated Hadamard product (using the first $2{,}000$ positive roots), the finite constant $\Delta s_2^{(+)}$ extracted from a high-temperature fit over the first $12{,}000$ positive roots (with $100$-digit secular-root residuals checked separately on the first $24$ positive roots), and the worst relative error of the first six positive lattice roots at $N=200$ sites per segment. In every case, both lattice discretizations retain a single exact zero-frequency canonical pair and converge monotonically to the continuum spectrum.

\begin{table}[t]
    \centering
    \small
    \begin{tabular}{c c c c}
        \toprule
        set & Hadamard error & thermal $\beta^0$ error & lattice root error ($N=200$) \\
        \midrule
        A & $4.8\times 10^{-9}$ & $5.2\times 10^{-14}$ & $6.1\times 10^{-3}$ \\
        B & $1.4\times 10^{-8}$ & $1.9\times 10^{-14}$ & $1.1\times 10^{-2}$ \\
        C & $2.3\times 10^{-9}$ & $6.2\times 10^{-14}$ & $4.7\times 10^{-3}$ \\
        \bottomrule
    \end{tabular}
    \caption{Validation of the truncated Hadamard product, high-temperature constant $\Delta s_2^{(+)}$, and finite-lattice root convergence for sets A--C. The lattice column reports the larger relative error between the full-cell and half-cell endpoint discretizations across the first six positive roots at $N=200$.}
    \label{tab:TwoInterfaceValidation}
\end{table}

\section{Euclidean boundary reduction and Matsubara details}
\label{app:EuclideanDtNZeroSectorDerivation}

\subsection{Fourier pairing and four-endpoint DtN kernel}
\label{app:EuclideanDtNConventions}

We derive the four-endpoint Matsubara kernel~\eqref{eq:EuclideanDtNBoundaryKernel} from the Euclidean action~\eqref{eq:EuclideanDtNAction} on the thermal circle $\tau\sim\tau+\beta\hbar$ with Matsubara frequencies $\omega_n=2\pi n/(\beta\hbar)$. Using the expansion~\eqref{eq:EuclideanDtNMatsubaraExpansion}, the left interface term evaluates to
\begin{equation}
    -\mathrm{i}C_1\int_0^{\beta\hbar}\!\mathrm{d}\tau\,\phi_1\!\left(-\frac{d}{2}-0,\tau\right)\partial_\tau\phi_2\!\left(-\frac{d}{2}+0,\tau\right)
    = \beta\hbar C_1 \sum_{n\in\mathbb Z}\omega_n\,q_{L,-n}u_n\,,
    \label{eq:AppEuclideanDtNLeftFourierTerm}
\end{equation}
where $q_{L,n}=\phi_{1,n}\!\left(-\frac{d}{2}-0\right)$ and $u_n=\phi_{2,n}\!\left(-\frac{d}{2}+0\right)$. Pairing conjugate modes $n>0$ and $-n$ yields
\begin{equation}
    C_1\omega_n q_{L,-n}u_n - C_1\omega_n q_{L,n}u_{-n}
    =
    \begin{pmatrix} q_{L,-n} & u_{-n} \end{pmatrix}
    \begin{pmatrix} 0 & C_1\omega_n \\ -C_1\omega_n & 0 \end{pmatrix}
    \begin{pmatrix} q_{L,n} \\ u_n \end{pmatrix}\,,
    \label{eq:AppEuclideanDtNLeftPairedBlock}
\end{equation}
and the right interface yields the analogous antisymmetric block coupling $v_n=\phi_{2,n}\!\left(\frac{d}{2}-0\right)$ and $q_{R,n}=\phi_{3,n}\!\left(\frac{d}{2}+0\right)$ with $C_2$.

For the bulk contribution on an auxiliary interval $0\le x\le\ell$ at fixed $\omega>0$, the unique solution of $(-\partial_x^2+\omega^2)f(x)=0$ with $f(0)=u$ and $f(\ell)=v$ is
\begin{equation}
    f(x)=\frac{u\sinh[\omega(\ell-x)]+v\sinh(\omega x)}{\sinh(\omega\ell)}\,.
    \label{eq:AppEuclideanDtNIntervalSolution}
\end{equation}
Integration by parts reduces its bulk action to the quadratic form $\frac{1}{2}\beta\hbar\,(u,v)K_\ell(\omega)(u,v)^T$ with the interval DtN kernel~\eqref{eq:EuclideanDtNIntervalKernel}. After imposing the outer Dirichlet conditions on $I_1$ and $I_3$, combining the three bulk blocks with the two paired interface blocks~\eqref{eq:AppEuclideanDtNLeftPairedBlock} yields eq.~\eqref{eq:EuclideanDtNMatsubaraPairing} with
\begin{equation}
    K_{\partial,C}(\omega)=\omega
    \begin{pmatrix} a & C_1 & 0 & 0 \\
        -C_1 & b & -c & 0 \\
        0 & -c & b & C_2 \\
        0 & 0 & -C_2 & e
    \end{pmatrix}\,,
    \label{eq:AppEuclideanDtNFourEndpointMatrix}
\end{equation}
where $a=\coth(\omega L_L)$, $b=\coth(\omega d)$, $c=\mathrm{csch}(\omega d)$, and $e=\coth(\omega L_R)$. Expanding the determinant and using $b^2-c^2=1$ gives
\begin{equation}
    \frac{\det K_{\partial,C}(\omega)}{\omega^4} = ae + beC_1^2 + abC_2^2 + C_1^2C_2^2\,, \qquad
    \frac{\det K_{\partial,0}(\omega)}{\omega^4} = ae\,.
    \label{eq:AppEuclideanDtNDeterminantExpansion}
\end{equation}
Dividing by $ae$ recovers eq.~\eqref{eq:EuclideanDtNRatio} and hence $R_E(\omega)=F_C(\mathrm{i}\omega)/F_0(\mathrm{i}\omega)$ for all $\omega>0$, with infrared limit $R_E(0^+)=A_C/d$ and ultraviolet convergence $R_E(\omega)/H_{\mathrm{UV}}=1+\mathcal{O}(\mathrm{e}^{-2\ell_{\min}\omega})$.

\subsection{Static pseudodeterminant and Matsubara high-temperature asymptotics}
\label{app:EuclideanDtNExactStaticDerivation}
\label{app:EuclideanDtNValidation}

At $n=0$, the static kernel~\eqref{eq:EuclideanDtNExactStaticKernel} has eigenvalues $\{L_L^{-1},L_R^{-1},2d^{-1},0\}$ with null vector $u_{\mathrm{z}}=(0,1,1,0)^T$, giving $\operatorname{pdet}K_{\partial,C}^{(0)}=\operatorname{pdet}K_{\partial,0}^{(0)}=2/(L_LdL_R)$ and $R_E^{\mathrm{exact}}(0)=1$ in common endpoint coordinates.

For each nonzero Matsubara level $n\ge 1$, writing $X_n=(Y_n+\mathrm{i}W_n)/\sqrt{2}$ converts the paired complex quadratic form into a real eight-dimensional Gaussian whose determinant is $(\det K_{\partial,C}(\omega_n))^2$, contributing $(\det K_{\partial,C}(\omega_n))^{-1}$ to the partition function, whereas the real $n=0$ block contributes the inverse square root of its reduced determinant. This yields eq.~\eqref{eq:EuclideanDtNReducedThermalQuotient}. Since $|\log D_E(\omega)|\le c\,\mathrm{e}^{-2\ell_{\min}\omega}$ for sufficiently large $\omega$, the nonzero-frequency sum obeys
\begin{equation}
    \left|\sum_{n=1}^{\infty}\log D_E(\omega_n)\right| \le c\,\frac{\mathrm{e}^{-4\pi\ell_{\min}/(\beta\hbar)}}{1-\mathrm{e}^{-4\pi\ell_{\min}/(\beta\hbar)}} = o(1)\,, \qquad \beta\to 0\,,
    \label{eq:AppEuclideanDtNThermalRemainderBound}
\end{equation}
confirming that the high-temperature constants~\eqref{eq:EuclideanDtNExactThermalConstant}--\eqref{eq:EuclideanDtNDynamicThermalConstant} are governed solely by $D_E^{[P]}(0)$.

Figures~\ref{fig:EuclideanDtNFrequencyAndZeroComparison} and~\ref{fig:EuclideanDtNThermalPrescriptions} evaluate $R_E(\omega)$ and $\log\mathcal Q_E^{[P]}(\beta)$ on three representative parameter sets distinct from appendix~\ref{app:TwoInterfaceValidation}:
\begin{equation*}
    \begin{array}{c|ccccc}
        \text{set} & L_L & d & L_R & C_1 & C_2 \\ \hline
        \text{E1} & 1.2 & 0.8 & 1.5 & 0.7 & 1.3 \\
        \text{E2} & 1.0 & 3.0 & 0.6 & 1.0 & 0.5 \\
        \text{E3} & 0.5 & 0.2 & 1.8 & 2.0 & 0.8
    \end{array}
\end{equation*}

\section{Biorthogonal completeness of the \texorpdfstring{$\mathcal{PT}$}{PT} spatial lattice}\label{app:LatticeBiorthogonalCompleteness}

To establish biorthogonal phase-space completeness~\cite{Mostafazadeh:2001nr} for the equal-length $\mathcal{PT}$-symmetric lattice of subsection~\ref{sec:SpatialLattice}, we linearize eq.~\eqref{eq:LatticeMatrixEquation}, isolate the free-particle zero-mode Jordan chain, and construct the biorthogonal mode expansion. Introduce the phase-space vector $\Psi=(\mathbf{q},\dot{\mathbf{q}})^T$, which obeys $\dot\Psi=\mathbb A\Psi$ with dynamical and symplectic matrices
\begin{equation}
    \mathbb A =
    \begin{pmatrix}0&\mathbf{1}_{3N+1}\\ -\mathbf{M}^{-1}\mathbf{K}&\mathbf{M}^{-1}\mathbf{G}
    \end{pmatrix}\,, \qquad
    \mathbb S =
    \begin{pmatrix}\mathbf{G}&-\mathbf{M}\\ \mathbf{M}&0
    \end{pmatrix}\,, \qquad
    W(\Psi_1,\Psi_2)=\Psi_1^T\mathbb S\Psi_2\,,
    \label{eq:LatticeFirstOrderMatrix}
\end{equation}
satisfying the Hamiltonian flow identity
\begin{equation}
    \mathbb A^T\mathbb S+\mathbb S\mathbb A = 0\,.
    \label{eq:LatticeHamiltonianFlowIdentity}
\end{equation}
For any simple nonzero frequency $\omega_r$, the normalized mode pair
\begin{equation}
    \Psi_r =
    \begin{pmatrix}u_r\\ -\mathrm{i}\omega_ru_r
    \end{pmatrix}\,, \qquad \Psi_{-r}=
    \begin{pmatrix}u_{-r}\\ +\mathrm{i}\omega_ru_{-r}
    \end{pmatrix}\,, \qquad \Psi_{-r}^T\mathbb S\Psi_s=\mathrm{i}\delta_{rs}\,,
\end{equation}
defines the left eigenvector $\widetilde\Psi_r^T:=-\mathrm{i}\Psi_{-r}^T\mathbb S$ of $\mathbb A$ with eigenvalue $-\mathrm{i}\omega_r$, obeying $\widetilde\Psi_r^T\Psi_s=\delta_{rs}$ by eq.~\eqref{eq:LatticeHamiltonianFlowIdentity}.

Because the zero-frequency sector forms a Jordan block even away from $\Xi_N=0$, it must be treated separately from the oscillator eigenbasis. Defining configuration vectors $\mathbf{e}=(0,1,0)$ and $\mathbf{r}=(Caj,0,C^*a(j-N))$ on the three segments, the phase-space vectors $\Psi_0=(\mathbf{e},0)^T$ and $\Psi_1=(\mathbf{r},\mathbf{e})^T$ form a length-two Jordan chain,
\begin{equation}
    \mathbb A\Psi_0 = 0\,, \qquad \mathbb A\Psi_1 = \Psi_0\,,
    \label{eq:LatticeZeroModeJordanChain}
\end{equation}
with symplectic pairing $\Psi_1^T\mathbb S\Psi_0=\mu_N=L(\Xi+1/N)$. Whenever $\mu_N\neq 0$, setting $p_0=\mu_Nv$ yields $\Omega_{0,N}=\delta p_0\wedge\delta q_0$ and $\mathcal{H}_{0,N}=p_0^2/(2\mu_N)$. At $\mu_N=0$ ($\Xi_N=0$), this pairing degenerates and the chain extends: $\mathbb A\Psi_2=\Psi_1$ with $\Psi_2=(\mathbf{s},\mathbf{r})^T$ reduces to $\mathbf{K}\mathbf{s}=\mathbf{G}\mathbf{r}-\mathbf{M}\mathbf{e}$, whose Fredholm solvability condition $\mathbf{e}^T(\mathbf{G}\mathbf{r}-\mathbf{M}\mathbf{e})=-\mu_N=0$ holds precisely on $\Xi_N=0$, with explicit solution
\begin{equation}
    s_{1,j} = s_{3,j} = 0\,, \qquad s_{2,j} = \frac{a^2}{2}j(j+1)+aLC^2j\,.
    \label{eq:LatticeCriticalSecondVector}
\end{equation}
Likewise, $\mathbb A\Psi_3=\Psi_2$ with $\Psi_3=(\mathbf{h},\mathbf{s})^T$ reduces to $\mathbf{K}\mathbf{h}=\mathbf{G}\mathbf{s}-\mathbf{M}\mathbf{r}$; its Fredholm condition $\mathbf{e}^T(\mathbf{G}\mathbf{s}-\mathbf{M}\mathbf{r})=-\mathbf{r}^T\mathbf{K}\mathbf{s}-\mathbf{e}^T\mathbf{M}\mathbf{r}=0$ follows identically from $\mathbf{K}\mathbf{r}=\mathbf{G}\mathbf{e}$ and $\mathbf{G}^T=-\mathbf{G}$, yielding
\begin{align}
    h_{1,j} & = C\left[\frac{(aj)^3-a^2(aj)}{6}-\frac{L^2+La}{2}(aj)\right]\,, \qquad h_{2,j} = 0\,, \notag\\
    h_{3,j} & = C^*\left[\frac{[a(j-N)]^3-a^2[a(j-N)]}{6}+C^2L^2a(j-N)\right]\,.
    \label{eq:LatticeCriticalThirdVector}
\end{align}
Together they form the length-four chain $\mathbb A\Psi_j=\Psi_{j-1}$ ($j=1,2,3$) with nondegenerate symplectic pairings
\begin{equation}
    W(\Psi_0,\Psi_3) = -W(\Psi_1,\Psi_2) = -L^3\left[|C|^4+\frac{(N+1)(2N+1)}{6N^3}\right] < 0\,.
    \label{eq:LatticeCriticalJordanPairings}
\end{equation}
Because $\Psi_0^T\mathbb S$ is a left zero vector of $\mathbb A$, the nonvanishing of $W(\Psi_0,\Psi_3)$ precludes any fifth vector, confirming that $\Xi_N=0$ is an exact fourth-order exceptional point whose four-dimensional generalized eigenspace evolves as $\mathrm{e}^{t\mathbb A}\Psi_3=\Psi_3+t\Psi_2+\frac{t^2}{2}\Psi_1+\frac{t^3}{6}\Psi_0$. Along $\Xi_N=0$, eqs.~\eqref{eq:LatticeCriticalSecondVector}--\eqref{eq:LatticeCriticalJordanPairings} converge directly to the continuum critical chain~\eqref{eq:ContinuumCriticalFourthZeroMode} and pairings $\mp L^3|C|^4$.

Away from $\mu_N=0$, whenever the $3N$ oscillator pairs $\pm\omega_r$ are diagonalizable with nonzero norms~\eqref{eq:LatticeModeNorm}, the oscillator and zero-mode projectors
\begin{equation}
    \mathbf{1}_{\mathrm{osc}} = \mathrm{i}\sum_{r=1}^{3N}\left(\Psi_{-r}\Psi_r^T\mathbb S-\Psi_r\Psi_{-r}^T\mathbb S\right)\,, \qquad
    \mathbf{1}_0 = \frac{1}{\mu_N}\left(\Psi_0\Psi_1^T\mathbb S-\Psi_1\Psi_0^T\mathbb S\right)
    \label{eq:LatticeOscillatorProjector}
\end{equation}
exhaust the $2(3N+1)$-dimensional phase space:
\begin{equation}
    \mathbf{1}_{2(3N+1)} = \mathbf{1}_0+\mathbf{1}_{\mathrm{osc}}\,.
    \label{eq:LatticeCompletenessRelation}
\end{equation}
Every lattice solution therefore admits the exact expansion
\begin{equation}
    \mathbf{q}(t) = q_0\mathbf{e}+v(\mathbf{r}+t\mathbf{e})+\sum_{r=1}^{3N}\left[\mathfrak{a}_ru_r\mathrm{e}^{-\mathrm{i}\omega_rt}+\mathfrak{b}_ru_{-r}\mathrm{e}^{+\mathrm{i}\omega_rt}\right]\,,
    \label{eq:LatticeExactModeExpansion}
\end{equation}
with uniquely projected amplitudes $\mathfrak{a}_r=-\mathrm{i}W(g_r,\mathbf{q})$ and $\mathfrak{b}_r=+\mathrm{i}W(f_r,\mathbf{q})$, canonical symplectic form $\Omega_N=\delta p_0\wedge\delta q_0-\mathrm{i}\sum_{r=1}^{3N}\delta\mathfrak{a}_r\wedge\delta\mathfrak{b}_r$, and Poisson brackets $\{q_0,p_0\}=1$, $\{\mathfrak{a}_r,\mathfrak{b}_s\}=-\mathrm{i}\delta_{rs}$. Equation~\eqref{eq:LatticeCompletenessRelation} explains why the logarithmically escaping modes at $C=\pm\mathrm{i}$ remain essential at every finite $N$: discarding them prior to the continuum limit breaks completeness. At any non-diagonalizable multiple root, eqs.~\eqref{eq:LatticeCompletenessRelation}--\eqref{eq:LatticeExactModeExpansion} are replaced by the corresponding Jordan-block projectors, which remain finite even though individual normalized modes diverge.

\section{Triviality and Hermitian reduction of a single \texorpdfstring{$(g,g^*)$}{(g, g*)} interface}\label{sec:SingleInterface}

To show why two interfaces are required for genuinely non-Hermitian $\mathcal{PT}$-symmetric dynamics in this family, consider a single derivative interface at $x=0$ separating two massless scalars $\phi_L,\phi_R$ on $I_L=[-\ell,0]$ and $I_R=[0,\ell]$ ($\ell=L/2$), obeying $(-\partial_t^2+\partial_x^2)\phi_a=0$, outer Dirichlet conditions $\phi_L(t,-\ell)=\phi_R(t,\ell)=0$, and conjugate matching conditions
\begin{equation}
    \mathcal{B}_L[\phi]:=-\partial_x \phi_L\!\left(t,0^-\right) +g\partial_t \phi_R\!\left(t,0^+\right) = 0\,, \qquad
    \mathcal{B}_R[\phi]:=\partial_x \phi_R\!\left(t,0^+\right) -g^*\partial_t \phi_L\!\left(t,0^-\right) = 0\,.
    \label{eq:SingleInterfaceComplexConditions}
\end{equation}
Under the $\mathcal{PT}$ action $(\mathcal{PT}\phi)_L(t,x)=\phi_R^*(-t,-x)$ and $(\mathcal{PT}\phi)_R(t,x)=\phi_L^*(-t,-x)$, direct differentiation confirms formal $\mathcal{PT}$ covariance,
\begin{equation}
    \mathcal{B}_L[\mathcal{PT}\phi](t) = \mathcal{B}_R[\phi]^*(-t)\,, \qquad \mathcal{B}_R[\mathcal{PT}\phi](t) = \mathcal{B}_L[\phi]^*(-t)\,,
    \label{eq:SingleInterfacePTResiduals}
\end{equation}
while preserving the bulk equations and outer Dirichlet conditions. Nevertheless, no genuinely non-Hermitian dynamics survives in either the real- or complex-field realization.

For real fields $\phi_L,\phi_R$, subtracting the complex conjugates of eq.~\eqref{eq:SingleInterfaceComplexConditions} gives $(g-g^*)\partial_t\phi_R(t,0^+)=0$ and $(g-g^*)\partial_t\phi_L(t,0^-)=0$. Whenever $\operatorname{Im} g\neq 0$, both time derivatives—and hence by eq.~\eqref{eq:SingleInterfaceComplexConditions} both spatial derivatives—vanish at the interface:
\begin{equation}
    \partial_t \phi_L\!\left(t,0^-\right) = \partial_t \phi_R\!\left(t,0^+\right) = \partial_x \phi_L\!\left(t,0^-\right) = \partial_x \phi_R\!\left(t,0^+\right) = 0\,.
    \label{eq:SingleInterfaceRealReduction}
\end{equation}
In the local d'Alembert representation $\phi_a(t,x)=F_a(t+x)+G_a(t-x)$, eq.~\eqref{eq:SingleInterfaceRealReduction} forces $F_a'=G_a'=0$, so both fields are constant and the outer Dirichlet conditions set $\phi_L=\phi_R\equiv 0$. Only for real $g$ does the Hermitian single-interface theory of Part~I~\cite{Deng:2026part1} survive.

For complex fields with standard conjugation, eq.~\eqref{eq:SingleInterfaceComplexConditions} and its conjugate follow from the manifestly real local action
\begin{align}
    S_{\mathbb{C}} = {} & \sum_{a=L,R}\int \mathrm{d} t\int_{I_a}\mathrm{d} x\, \left( \left|\partial_t \phi_a\right|^2 -\left|\partial_x \phi_a\right|^2 \right) \notag\\
    & +\int \mathrm{d} t\left[ g\phi_L^*\!\left(t,0^-\right) \partial_t \phi_R\!\left(t,0^+\right) +g^*\phi_L\!\left(t,0^-\right) \partial_t \phi_R^*\!\left(t,0^+\right) \right]\,.
    \label{eq:SingleInterfaceComplexAction}
\end{align}
Writing $g=|g|\mathrm{e}^{\mathrm{i}\vartheta}$ ($g\neq 0$) and performing the unitary phase rotation
\begin{equation}
    \phi_L = \mathrm{e}^{\mathrm{i}\vartheta/2}\psi_L\,, \qquad \phi_R = \mathrm{e}^{-\mathrm{i}\vartheta/2}\psi_R
    \label{eq:SingleInterfaceFieldRedefinition}
\end{equation}
eliminates $\vartheta$ completely from eq.~\eqref{eq:SingleInterfaceComplexConditions}, leaving only the real coupling $|g|$. Decomposing $\psi_a=(X_a+\mathrm{i}Y_a)/\sqrt{2}$ splits the action into two decoupled copies of the Hermitian single-interface theory of Part~I~\cite{Deng:2026part1} with coupling $C=|g|$,
\begin{align}
    S_{\mathbb{C}} &= S_{|g|}[X]+S_{|g|}[Y]\,, \notag\\
    S_{|g|}[Z] &= \frac{1}{2}\sum_{a=L,R}\int\!\mathrm{d}t\int_{I_a}\!\mathrm{d}x\,\bigl[(\partial_tZ_a)^2-(\partial_xZ_a)^2\bigr] + \int\!\mathrm{d}t\,|g|Z_L\!\left(t,0^-\right)\partial_tZ_R\!\left(t,0^+\right)\,.
    \label{eq:SingleInterfaceHermitianDecomposition}
\end{align}
Hence no observable depends on $\arg g$, establishing that a double-interface geometry with conjugate couplings $(C,C^*)$ is the minimal genuinely non-Hermitian $\mathcal{PT}$-symmetric construction in this derivative-coupled scalar family.

\acknowledgments

We thank Zhiming Cai, Jingshu Dai, Zi-qian Hu, Tadashi Takayanagi, Yongjiang Xu, Ma-Ke Yuan and Yang Zhou for helpful discussions. All authors are supported by the National Natural Science Foundation of China (NSFC) Project No.~12447101 and No.~12575079. Feiyu Deng is also supported by the National Natural Science Foundation of China (NSFC) Project No.~12547135.

\bibliographystyle{JHEP}
\bibliography{DoubleInterface.bib}
\end{document}